\documentclass[a4paper,11pt]{article}
\pdfoutput=1 

\usepackage{jheppub} 

\usepackage{booktabs,multirow, quotes}

\usepackage[english]{babel}
\usepackage{amsthm,amsmath,amssymb,graphicx,xcolor,alltt}
\usepackage{framed}

\newcommand{\beq}{\begin{equation}}
\newcommand{\eeq}{\end{equation}}
\newcommand{\bea}{\begin{eqnarray}}
\newcommand{\ea}{\end{eqnarray}}

\newcommand{\lt}{\widetilde{\lambda}}
\newcommand{\Bt}{\widetilde{B}}
\newcommand{\bchi}{\boldsymbol{\chi}}

\newcommand{\bd}{\boldsymbol{\delta}}
\newcommand{\bn}{\mathbf{n}}
\newcommand{\bZ}{\mathbb{Z}}

\newcommand{\bpsi}{\boldsymbol{\psi}}

\usepackage{tikz}
\usetikzlibrary{arrows.meta,decorations.markings}

\theoremstyle{remark}
\newtheorem{remark}{Remark}[section]

\theoremstyle{theorem}

\makeatletter
\def\@fpheader{\ }
\makeatother

\title{Analytical Tensor RG studies for Nonlinear Sigma Model in Two Dimensions: First Steps}

\author{Giovanni Rizi,}
\author{Slava Rychkov}

\affiliation{Institut des Hautes \'Etudes Scientifiques, 91440 Bures-sur-Yvette, France}

\emailAdd{grizi@ihes.fr}
\emailAdd{slava@ihes.fr}

\abstract{We represent the partition function of $O(N)$-symmetric Nonlinear Sigma Model (NLSM) on the square 2D lattice as a tensor network made out of 4-leg tensors depending on variables on the unit sphere $S^{N-1}$. We then study how this tensor evolves under isotropic Renormalization Group (RG) transformations reducing the lattice by factor 2. We observe that preservation of the partition function under RG requires introducing extra variables. There is some freedom in how to do this, and the best would be to arrange that the extra couplings don't modify the RG flow of the couplings among the unit-sphere variables. We formalize this wish in terms of commutativity of a certain diagram, which involves the exact RG map and the truncated RG map with the extra variables set to zero. In this work we choose the extra variables by performing Fourier transform with respect to the difference of unit-sphere variables after the coarse-graining step. The resulting `Rule R' truncated RG map makes the diagram commutative for the Abelian case $N=2$. We argue that it remains approximately commutative also for the non-Abelian case $N\ge 3$. We then apply Rule R to analyze the RG flow of the effective inverse temperature $\beta_{\rm eff}$ for the non-Abelian case, in the low-temperature regime $\beta_{\rm eff}\gg 1$. We find that $\beta_{\rm eff}$ decreases at every RG step by $C (N-2)$, where $C=7/60$. The negative sign of the change and proportionality to $N-2$ are in agreement with Polyakov's classic one-loop result for the NLSM beta-function. However, our value of $C$ is about twice that of Polyakov. It would be interesting to resolve this discrepancy.
}

\begin{document} 
	
	\maketitle
	
	\flushbottom

\flushbottom

\section{Introduction}\label{sec:introduction}
Renormalization group (RG) methods play an extremely important role in
	understanding the phase diagram of quantum field theories. In theoretical
	physics, one often uses perturbative RG to get information about whether
	interaction strength of the model grows or decreases with energy. Two such
	famous predictions are the asymptotic freedom of the non-abelian Yang-Mills
	(YM) gauge theory in 4D {\cite{Gross:1973id, Politzer:1973fx}} and of the nonlinear sigma-model (NLSM) in
	2D {\cite{Polyakov:1975rr}}. These perturbative predictions give hope that the two theories
	in question have a well-defined continuum limit, but nonperturbative proof of
	this was for a long time out of reach. The main difficulty is easy to
	understand: nonperturbative proof requires carefully parametrizing and
	estimating the error of the perturbative calculation, following it along the
	RG flow, and showing that it does not overwhelm the perturbative conclusion.
	Very recently, OpenAI announced a construction of the continuum limit for both
	the NLSM {\cite{OAI:Exponential-decay-in-two-dimensional-classical-On-models-September-23-2026, OAI:The-canonical-massive-continuum-limit-of-the-two-dimensional-O3-model-October-4-2026}} and the YM {\cite{OpenAI:YM-informal-20261027}} problems. Rigorous RG,
	in the form going back to the work of Gawedzki-Kupiainen \cite{Gawedzki1985}, Balaban {\cite{Balaban:1985yy}}, and others, plays an important
	role in these constructions, but to our knowledge no human is claiming to
	understand them in detail yet.
	
	In the meantime, in this paper we would like to report the results of our
	related but independent investigation which started well before the OpenAI
	announcements. Namely, we would like to see to what extent the RG flow of the
	2D NLSM can be captured by the Tensor RG (TRG) methods. Recall that TRG starts
	by writing a lattice model partition function as a contraction of a tensor
	network built out of a tensor $A$ \cite{Levin:2006jai}.\footnote{Here by `Tensor RG' and its abbreviation TRG we mean any technique using tensors for recursively analyzing partition functions of lattice models, not limited to the original TRG algorithm from \cite{Levin:2006jai}.}  This tensor may be finite or
	infinite-dimensional, and for NLSM it will be infinite-dimensional, with the
	bond representing the field on the sphere $S^{N - 1}$ in the $N$-dimensional
	space. TRG flow consists in replacing a tensor network with another
	one, having a smaller number of tensors, but the same partition
	function. TRG was used with great success to analyze phase diagram and
	critical points of lattice models (see e.g.~{\cite{TEFR,Evenbly-Vidal,LoopTNR,Bal:2017mht,GILT,Delcamp:2020hzo,UedaBKT,Ueda-Oshikawa-Potts,Luo:2022eje,Akimenko,Ebel:2024nof,Ebel:2024svb,Lyu:2024lqh,Aizawa:2025lxi,Lyu:2026nyh}}. One of its advantages is
	numerical efficiency and transparency---all degrees of freedom and couplings
	of the model are packaged into a tensor, which is easy to manipulate
	numerically, while keeping track of the truncation error. TRG also
	proved useful in rigorous analysis, especially near the high and
	low-temperature fixed points {\cite{Kennedy:2021zyf,Kennedy:2022ldo,Ebel:2024jbz,Ebel:2025ezv}}.  Here its utility stems from the
	availability of a natural norm to estimate tensor contractions---the
	Hilbert-Schmidt norm.
	
	We hope that it should be possible to carry out rigorous TRG analysis
	for the NLSM at weak coupling. If so, such an analysis would offer an
	alternative route to proving continuum limit of NLSM. In this paper we will be
	making first modest steps towards this goal. Numerically, TRG flow for the NLSM was previously studied in \cite{Unmuth-Yockey:2014afa}.
	
We set up the problem in Section \ref{sec:setup} where we show how to transform the NLSM partition function into a tensor network, we explain which kind of terms we should keep in the action if we hope to capture one-loop renormalization of the temperature, and we reveal the issue of multiplication of unit-sphere variables after coarse-graining, and the need for truncation. In Section \ref{sec:remarks-on-the-triangular-structure-of-the-exact-rg-map} we provide a criterion for what constitutes a convenient truncation, in terms of making a certain diagram commutative. In Section \ref{sec:prescription} we introduce our `Rule R' which performs the Fourier transform with respect to differences of the coarse-grained tensor, before setting the Fourier variables to zero. We explain why this procedure is supposed to give more accurate results for the effective temperature renormalization, instead of e.g.~setting the differences themselves to zero. In Section \ref{sec:abelian-theory-n--2} we test Rule R for the Abelian case $N=2$, and in Section \ref{sec:non-abelian-theory-n-ge-3} we present the main results for the non-Abelian case $N\ge 3$. We conclude in Section \ref{sec:conclusions}. Appendices \ref{app:N2} and \ref{app:nonAb} provide technical details.

\section{Setup}\label{sec:setup}

We consider the classical $O(N)$ non-linear sigma model defined on the square $2d$ lattice, with a variable $\bn \in S^{N-1}$ for each site. For concreteness we work on a finite lattice of lengths $L_x$ and $L_y$ in the two directions with periodic boundary conditions. However let us remark here that the TRG approach we adopt is a local operation and it is insensitive to the global properties of the lattice. To represent the partition function of the model as a tensor network we rotate the lattice by $45^{\circ}$ and assign a tensor to every second square: 
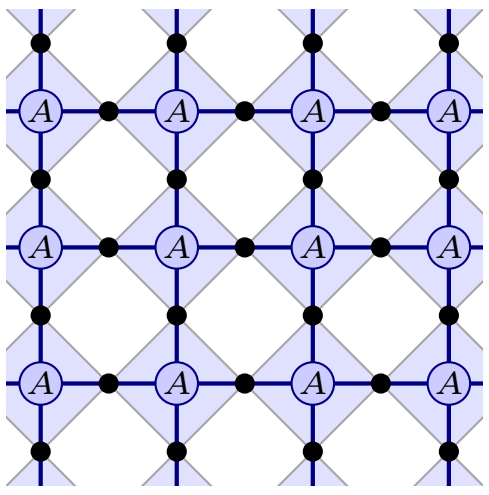
\begin{equation}
Z[A, L_x\times L_y] \;=\; \int\prod_{i} d\mu(\bn_i)\;
\begin{tikzpicture}[
    scale=0.45, baseline={([yshift=-.5ex]current bounding box.center)},
    isite/.style={circle,draw=black,fill=black,inner sep=1.2pt},
    tens/.style={circle,draw=blue!50!black,fill=blue!20,inner sep=0.4pt,font=\tiny},
    bond/.style={gray!70,thin},
    leg/.style={blue!50!black,line width=0.8pt},
    plaq/.style={fill=blue!12}
  ]
  \clip (0.5,0.5) rectangle (7.5,7.5);
  \foreach \x in {-1,1,...,9}
    \foreach \y in {-2,0,...,10}
      \fill[plaq] (\x-1,\y) -- (\x,\y+1) -- (\x+1,\y) -- (\x,\y-1) -- cycle;
  \foreach \c in {-12,-10,...,20} {
    \draw[bond] (-2,-2+\c) -- (12,12+\c);
    \draw[bond] (-2,2+\c)  -- (12,-12+\c);
  }
  \foreach \x in {-1,1,...,9}
    \foreach \y in {-2,0,...,10} {
      \draw[leg] (\x-1,\y) -- (\x+1,\y);
      \draw[leg] (\x,\y-1) -- (\x,\y+1);
    }
  \foreach \x in {0,...,8}
    \foreach \y in {0,...,8} {
      \pgfmathtruncatemacro{\parity}{mod(\x+\y,2)}
      \ifnum\parity=0 \node[isite] at (\x,\y) {}; \fi
    }
  \foreach \x in {-1,1,...,9}
    \foreach \y in {-2,0,...,10}
      \node[tens] at (\x,\y) {$A$};
\end{tikzpicture}\, .
\end{equation}
The tensor $A$ has four legs, each corresponding to a site variable of the original lattice,
\begin{equation}
    A(\bn_1, \bn_2, \bn_3, \bn_4)=\begin{tikzpicture}[
    scale=0.6, baseline=(A.base),
    site/.style={circle,draw=black,fill=white,inner sep=1.5pt},
    tens/.style={circle,draw=blue!50!black,fill=blue!20,inner sep=0.6pt,font=\small},
    bond/.style={gray!70,thin},
    leg/.style={blue!50!black,line width=0.9pt},
    plaq/.style={fill=blue!12}
  ]
  \fill[plaq] (-1,0) -- (0,1) -- (1,0) -- (0,-1) -- cycle;
  \draw[bond] (-1,0) -- (0,1) -- (1,0) -- (0,-1) -- cycle;
  \draw[leg] (-1,0) -- (1,0);
  \draw[leg] (0,-1) -- (0,1);
  \node[site] (n1) at (1,0)  {};  \node[right] at (n1) {$\bn_3$};
  \node[site] (n2) at (0,1)  {};  \node[above] at (n2) {$\bn_4$};
  \node[site] (n3) at (-1,0) {};  \node[left]  at (n3) {$\bn_1$};
  \node[site] (n4) at (0,-1) {};  \node[below] at (n4) {$\bn_2$};
  \node[tens] (A) at (0,0) {$A$};
\end{tikzpicture}\, ,\label{eq:Aorig}
\end{equation}
a leg shared between two tensor is contracted and the corresponding vector $\bn$ is integrated over using the sphere measure $d\mu(\bn)$. This type of tensors can only accommodate nearest-neighbor and next-to-nearest neighbors interactions, and the tensor network reproduces the partition function of the original model with these interactions on the rotated lattice.

We will write tensor $A$ in the form
\begin{equation}
	A(\bn_1, \bn_2, \bn_3, \bn_4)= e^{-S_A(\bn_1, \bn_2, \bn_3, \bn_4)}\,, \label{eq:expS}
\end{equation}
where $S_A(\bn_1, \bn_2, \bn_3, \bn_4)$ will be a smooth function of four vectors $\bn_i$ on the sphere. We will call $A$ ``elementary tensor'' or ``initial tensor''. TRG transformation will be applied to it.

In most tensor network constructions, tensors depend on 4 discrete indices, while our tensor depends on continuous variables. We could discretize our tensor by expanding it in an orthonormal basis of $L^2(S^{N-1})$ on each leg. Continuous and discrete representations are equivalent, and in this paper we find it convenient to work in the continuous representation. The important thing is that our tensor, although infinite-dimensional, has a finite Hilbert-Schmidt norm, which in continuous notation means simply that
\begin{equation}
\int \prod_{i=1}^4 d\mu(\bn_i) |A(\bn_1, \bn_2, \bn_3, \bn_4)|^2 <\infty
\end{equation}
For such infinite-dimensional tensors the partition function on a finite lattice is finite \cite[Prop.~2.3]{Kennedy:2022ldo}.

Which action $S_A(\bn_1, \bn_2, \bn_3, \bn_4)$ shall we pick? If we pick
\begin{equation}
S_A(\bn_1, \bn_2, \bn_3, \bn_4)= \beta(\bn_1\cdot \bn_2+\bn_2\cdot\bn_3+\bn_3\cdot\bn_4+\bn_4\cdot\bn_1),
\label{eq:ONclass}
\end{equation}
contraction of a square network of above tensors gives the partition function on the rotated lattice of the classical $O(N)$ model with only nearest-neighbor (NN) interactions at temperature $T=1/\beta$. 
But that's not the action we will choose.

Our choice of the action will be motivated by (1) having good $N=2$ limit; (2) a sufficiently general form preserved by RG, which in particular will necessitate (3) including subleading terms. (1) means that we wish that for $N=2$ the action should become a function of $(\phi_i-\phi_j)^2$ where $\bn_i=e^{i\phi_i}$. Thus we introduce, for general $N$, the variable
\beq
\theta_{ij}= [\arccos (\bn_i\cdot \bn_j)]^2
\eeq
which is the angle between two vectors squared. Note that it is analytic in $1-\bn_i\cdot \bn_j$. Then 
we write
\begin{equation}
    S_A(\bn_1, \bn_2, \bn_3, \bn_4)=\beta \sum_{i,j}B_{ij}\theta_{ij}\, .\label{eq:ans0}
\end{equation}
By construction for $N=2$ the tensor is exactly Gaussian. Taking $B_{12}=B_{23}=B_{34}=B_{41}=1$ and all other components zero, this would be exactly the first order term in $\theta_{ij}$ of \eqref{eq:ONclass}. However, as we will see, that special form of the tensor is not preserved under RG, which generates a further next-to-nearest neighbor (NNN) coupling compatible with the $D_4$ symmetry of the square\footnote{The group $D_4$ is generated by a $\bZ_2$ reflection $\sigma_x: \bn_1\leftrightarrow \bn_3$ and a $\bZ_4$ rotation $r:(\bn_1, \bn_2, \bn_3, \bn_4)\mapsto (\bn_4, \bn_1, \bn_2, \bn_3)$. The interaction generated by RG couples vectors on opposite sides of the tensor. It is easy to see that the most general $D_4$ invariant coupling matrix $B_{ij}$ has only two independent components that are parametrized to the NN and NNN couplings.}. Therefore to be consistent we have to take $B_{ab}\sim O(1)$, eventually imposing the $D_4$ symmetry - Point (2) above.

To motivate point (3) above, let us explain our goal in more detail, and then discuss how TRG can be used to achieve it. We want to study the RG flow of the theory and make contact with the well-known result that 2D $O(N)$ non-linear sigma models are asymptotically free (and gapped) for $N>2$ \cite{Polyakov:1975rr}. To do so we need to track the RG evolution of the couplings $B_{ab}$ and of the inverse temperature $\beta$ in the low temperature/weak coupling limit $\beta \gg 1$. In this regime the leading contribution to the partition function comes from the region in field space where the action deviates by $O(1)$ from its maximal value, this is the "typical region" $\theta_{ij}\sim O(\beta^{-1})$. Effects coming from configurations outside this region are exponentially suppressed in the large $\beta$ limit. In our computations in the following sections we will be interested in finding approximate expressions for the tensors within the typical region. The RG evolution we are most interested in tracking is the renormalization of the inverse temperature, which for large $\beta \gg 1$ is expected to decrease by a constant shift at every RG step: $\beta \to \beta - O(1)$ for $N>2$. Such a shift would modify the action $S$ by terms $O(\beta^{-1})$ within the typical region. In order to have a consistent RG we then have to include fourth-order terms in the action, which are of the same order. Therefore we are led to complicate our initial ansatz \eqref{eq:ans0} to the following action:
\begin{equation}
S_A(\bn_1, \bn_2, \bn_3, \bn_4)= \beta \sum_{i,j}B_{ij}\theta_{ij}+ \beta \sum_{i,j,k,l}\lambda_{ijkl}\theta_{ij} \theta_{kl}\,,
	\label{eq:S}
\end{equation}
where $B_{ij}\sim O(1)$, $\lambda_{ijkl}\sim O(1)$. The matrices $B$ and $\lambda$ are taken to have the symmetries of expressions they multiply (e.g.~$B_{ij}=B_{ji}$), and to vanish whenever the expressions they multiply vanish i.e.~if $i=j$ or $k=l$. The $D_4$ symmetry can again be imposed to reduce the number of independent components of $B_{ij}$ and $\lambda_{ijkl}$ that need to be kept. By the above discussion, we expect the RG at leading order in the low temperature expansion to renormalize all the couplings in \eqref{eq:S}.

Let us now discuss how to approach this goal using TRG. As already mentioned, TRG flow consists in replacing the tensor $A$ with a new one such that the new network has less tensors than the initial one but the same partition function. The basic TRG transformation, which we will call coarse-graining (CG) below, constructs the new tensor by simply contracting an array of tensors $A$. We will mainly consider a $2\times 2$ array of tensors, which is the minimal one that preserves the symmetries of the square lattice. The CG tensor, called $T$, is thus defined by:
\begin{equation}\label{eq:TCG}
\int\prod_{i=1}^{4} d\mu(\mathbf{m}_i)\;
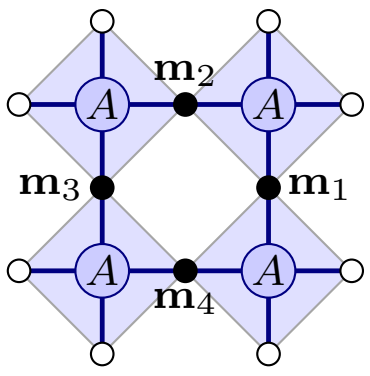
\begin{tikzpicture}[
    scale=0.55, baseline={([yshift=-.5ex]current bounding box.center)},
    site/.style={circle,draw=black,fill=white,inner sep=1.5pt},
    isite/.style={circle,draw=black,fill=black,inner sep=1.5pt},
    tens/.style={circle,draw=blue!50!black,fill=blue!20,inner sep=0.6pt,font=\scriptsize},
    bond/.style={gray!70,thin},
    leg/.style={blue!50!black,line width=0.9pt},
    plaq/.style={fill=blue!12}
  ]
  \foreach \x/\y in {-1/-1,1/-1,-1/1,1/1} {
    \fill[plaq] (\x-1,\y) -- (\x,\y+1) -- (\x+1,\y) -- (\x,\y-1) -- cycle;
    \draw[bond] (\x-1,\y) -- (\x,\y+1) -- (\x+1,\y) -- (\x,\y-1) -- cycle;
  }
  \foreach \x/\y in {-1/-1,1/-1,-1/1,1/1} {
    \draw[leg] (\x-1,\y) -- (\x+1,\y);
    \draw[leg] (\x,\y-1) -- (\x,\y+1);
  }
  \foreach \p in {(2,1),(2,-1),(1,2),(-1,2),(-2,1),(-2,-1),(1,-2),(-1,-2)}
    \node[site] at \p {};
  \node[isite,label={[font=\scriptsize,inner sep=1pt]right:$\mathbf{m}_1$}] at (1,0) {};
  \node[isite,label={[font=\scriptsize,inner sep=1pt]above:$\mathbf{m}_2$}] at (0,1) {};
  \node[isite,label={[font=\scriptsize,inner sep=1pt]left:$\mathbf{m}_3$}]  at (-1,0) {};
  \node[isite,label={[font=\scriptsize,inner sep=1pt]below:$\mathbf{m}_4$}] at (0,-1) {};
  \foreach \x/\y in {-1/-1,1/-1,-1/1,1/1}
    \node[tens] at (\x,\y) {$A$};
\end{tikzpicture}
\;=:\;
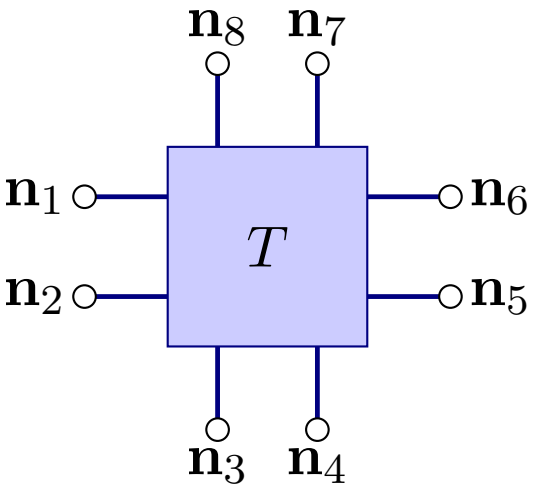
\begin{tikzpicture}[
    scale=0.55, baseline={([yshift=-.5ex]current bounding box.center)},
    site/.style={circle,draw=black,fill=white,inner sep=1.5pt},
    leg/.style={blue!50!black,line width=0.9pt}
  ]
  \foreach \s in {-0.6,0.6} {
    \draw[leg] (1.2,\s) -- (2.2,\s);   \draw[leg] (-1.2,\s) -- (-2.2,\s);
    \draw[leg] (\s,1.2) -- (\s,2.2);   \draw[leg] (\s,-1.2) -- (\s,-2.2);
  }
  \draw[blue!50!black,fill=blue!20] (-1.2,-1.2) rectangle (1.2,1.2);
  \node at (0,0) {$T$};
  \node[site,label={[inner sep=1pt]right:$\bn_6$}]  at (2.2,0.6)   {};
  \node[site,label={[inner sep=1pt]right:$\bn_5$}] at (2.2,-0.6)  {};
  \node[site,label={[inner sep=1pt]above:$\bn_8$}]  at (-0.6,2.2)  {};
  \node[site,label={[inner sep=1pt]above:$\bn_7$}] at (0.6,2.2)   {};
  \node[site,label={[inner sep=1pt]left:$\bn_2$}]   at (-2.2,-0.6) {};
  \node[site,label={[inner sep=1pt]left:$\bn_1$}]  at (-2.2,0.6)  {};
  \node[site,label={[inner sep=1pt]below:$\bn_4$}]  at (0.6,-2.2)  {};
  \node[site,label={[inner sep=1pt]below:$\bn_3$}] at (-0.6,-2.2) {};
\end{tikzpicture}\, .
\end{equation}
The CG tensor $T$ has more legs than the original one but the partition function is unchanged,
\begin{equation}
    Z(A, L_x\times L_y)= Z(T, L_x/n_x\times L_y/n_y)\, .
\end{equation}
That tensor $T$ has more legs than $A$ represents an issue that we need to address. We would like to represent the RG transformation as a flow in the coupling space, but for this we need to write the CG tensor in the form \eqref{eq:expS}, \eqref{eq:S}. That's obviously impossible for a tensor which has more legs. In other words there is no simple way of comparing $A$ and $T$ since they have a different number of legs (hence act on different spaces). Since our goal is precisely to track the evolution of $\beta$ we need to `truncate' $T$ to a new $4$-leg tensor $A'$, which can be compared with the initial one. We do not expect that this truncation can be done exactly, i.e.~preserving the partition function, but hopefully it can be done approximately to a good accuracy. Actually, in the next section we will introduce a more useful criterion for singling out the truncation, namely that it makes a certain diagram commutative.

So our RG map $\mathcal{R}:A\mapsto A'$ will be made of two steps, first a CG step $A\mapsto T$ and then a truncation $T\mapsto A'$. This truncation will be given by Rule R stated in Section \ref{sec:prescription}.

\begin{remark}\label{rem:disent}It is known that viable TRG transformations contain in addition to CG step another type of steps known as disentangling (sometimes also referred to as entanglement filtering) \cite{TEFR,Evenbly-Vidal}. In this paper we will not discuss disentangling, focusing instead on resolving the above-mentioned issue of constructing an approximate truncation. However in the future it will be important to also include disentangling into the discussion. For realization of disentangling in previous rigorous TRG studies see \cite{Kennedy:2021zyf,Kennedy:2022ldo,Ebel:2024jbz,Ebel:2025ezv}.
	\end{remark}

{\bf Tensor normalization convention:} The action in \eqref{eq:S} has no constant term, which amounts to a normalization choice of the tensor. After a TRG step, a constant term in the action will typically be generated. This constant term contributes to the free energy of the original lattice model, but is unimportant for the flow of the couplings, which is our main interest here. We will always drop such constant terms from the actions. Equivalently, we will drop a multiplicative constant from our tensors. We will remind the reader that we are doing this by saying `up to a constant'.

\section{Remarks on the triangular structure of the exact RG map}\label{sec:remarks-on-the-triangular-structure-of-the-exact-rg-map} 

In this section we will give some general remarks about what constitutes a good
RG map and a good choice of coordinates to describe it. This will be very helpful for understanding Section \ref{sec:prescription}. Suppose we have an exact (i.e.~preserving the partition function
exactly) TRG map $\mathcal{R}_{\rm ex}$,
\begin{equation}
	\label{eq:Rex} \mathcal{R}_{\rm ex} : \mathbb{A}=
	e^{- S_{\mathbb{A}} (\mathbf{n}, X)} \mapsto \mathbb{A}' = e^{-
		S'_{\mathbb{A}} (\mathbf{n}, X)}
\end{equation}
As we learned in the previous section, an exact RG map cannot act just on a
tensor depending on the four NLSM variables $\mathbf{n}_i \in S^{N - 1}$. We
necessarily need extra variables, indicated by $X$ in \eqref{eq:Rex}. There
are many different ways to introduce them and, as we will see, some are better
than others. We write the action $S_{\mathbb{A}} (\mathbf{n}, X)$ in
\eqref{eq:Rex} as
\begin{equation}
	S_{\mathbb{A}} (\mathbf{n}, X) = S_{\mathbb{A}, 0} (\mathbf{n}) +
	S_{\mathbb{A}, 1} (\mathbf{n}, X)
\end{equation}
where $S_{\mathbb{A}, 0} (\mathbf{n}) = S_{\mathbb{A}} (\mathbf{n}, X = 0)$ is
what we get by setting the extra variables to zero, i.e.~these are couplings
just between $\mathbf{n}_i$'s, and $S_{\mathbb{A}, 1} (\mathbf{n}, X)$ is the
rest of the action. Note that $S_{\mathbb{A}, 0} (\mathbf{n})$ depends on how
$X$ are chosen; we will see an example in the next section.

Let us denote by $\mathcal{E}$ the truncation map
\begin{equation}
	\mathcal{E}: \mathbb{A}= e^{- S_{\mathbb{A}} (\mathbf{n}, X)} \mapsto A =
	e^{- S_A (\mathbf{n})}, \quad S_A (\mathbf{n}) = S_{\mathbb{A}, 0}
	(\mathbf{n}),
\end{equation}
which truncates the tensor $\mathbb{A}$ to its part which only depends on
$\mathbf{n}$'s. Just like $S_{\mathbb{A}, 0} (\mathbf{n})$, this map also depends on how $X$ variables are chosen.

In this setup, we are interested to find a map:
\begin{equation}
	\mathcal{R}: A = e^{- S_A (\mathbf{n})} \mapsto A' = e^{- S'_A (\mathbf{n})},
\end{equation}
such that the following diagram commutes:
\begin{equation}\label{eq:diagramcomm}
	\begin{tikzpicture}[>=stealth, baseline={([yshift=-0.5ex]current bounding box.center)}]
		\node (C1) at (0,1.6) {$\mathbb{A}=e^{-S_{\mathbb{A}} (\mathbf{n}, X)}$};
		\node (C2) at (5,1.6) {$\mathbb{A}'=e^{-S'_{\mathbb{A}} (\mathbf{n}, X)}$};
		\node (D1) at (0,0) {$A= e^{- S_A (\mathbf{n})}$};
		\node (D2) at (5,0) {$A'= e^{- S'_{A} (\mathbf{n})}$};
		\draw[->,thick] (C1) -- node[above]{$\mathcal{R}_{\rm ex}$} node[below,font=\scriptsize]{} (C2);
		\draw[->,thick] (D1) -- node[above]{$\mathcal{R}$} node[below,font=\scriptsize]{} (D2);
		\draw[->,thick] (C1) -- node[left]{$\mathcal{E}$} (D1);
		\draw[->,thick] (C2) -- node[right]{$\mathcal{E}$} (D2);
	\end{tikzpicture}
\end{equation}

It is not a priori clear that such a map $\mathcal{R}$ should exist, for any choice of
variables $X$. However, we will see in the next section that it does exist in
some restricted sense, and for one particular choice of $X$. We say ``in restricted sense'' because the diagram will only be approximately commutative, and only in the $\beta\gg1$ limit, to the first subleading order in $\beta$.

Commutativity of the diagram \eqref{eq:diagramcomm} can also be formulated as
follows. Let us view $\mathcal{R}_{\rm ex}$ as a map
of a coupling space to itself, couplings being encoded in the action
$S_{\mathbb{A}} (\mathbf{n}, X)$. The coupling space is in principle
infinite-dimensional, and it involves two types of couplings:
\begin{enumerate}
	\item[$G_0$]: Couplings which involve only $\mathbf{n}$'s;
	\item[$G_1$]: Couplings which involve $X$'s (i.e.~couplings among $X$'s, and among
	$X$'s and $\mathbf{n}$'s).
\end{enumerate}
The existence of the map $\mathcal{R}$ means that the map
$\mathcal{R}_{\rm ex}$ has triangular structure in the
space of couplings:
\begin{equation}
	G_0' = G_0' (G_0) ; \quad G'_1 = G_1' (G_0, G_1)
\end{equation}
In other words, we can compute renormalization of the couplings $G_0$
involving only $\mathbf{n}$'s without knowing anything about other couplings.

In our problem, we expect that there is one most important coupling, called
$\beta$ in Section~\ref{sec:setup}. We expect that this is the only marginal, or
rather marginally relevant, coupling in the problem. This coupling belongs to
the $G_0$ group. So, if the choice of the variables $X$ is such that the map
$\mathcal{R}$ exists, we can study the RG flow of $\beta$ without knowing
anything about $G_1$ couplings. That's clearly a big advantage, so we will
try to choose $X$ variables so that this is true.

Now, what is the relation to the discussion of the previous section, with its two steps (CG followed by truncation)?
Let us start with a tensor $\mathbb{A}=A$, i.e.~with $X$ fields set to zero, and act on it with the CG map, which is an example of $\mathcal{R}_{\rm ex}$. The resulting $T$ is almost $\mathbb{A}'$ in \eqref{eq:diagramcomm}; to make it look like $\mathbb{A}'$ we have to change variables from $\bn_1,\ldots,\bn_8$ to $\bn_1,\ldots,\bn_4$ and some choice of $X$ variables. Once we do it, truncation will be the $\mathcal{E}$ map, i.e.~setting $X$ to zero. 

The previous paragraph defines some $\mathcal{R}$ for whatever choice of $X$ variables. But we still have to go back and check what happens if we started with $X\ne 0$. Would the diagram commute? This is a nontrivial check, and we expect that it may work only for some very special choices of $X$. Let us see.

\section{Truncation rule}\label{sec:prescription}

In Section \ref{sec:setup} we talked about the RG map $\mathcal{R}:A\mapsto A'$ made out of two steps: CG followed by truncation.
In Section \ref{sec:remarks-on-the-triangular-structure-of-the-exact-rg-map} we established correspondence of this picture with diagram \eqref{eq:diagramcomm}. The challenge is to choose variables $X$ so that the diagram becomes commutative.

In this section we will introduce a truncation rule, which is equivalent to a choice of variables $X$. We will give a heuristic justification why it will make the diagram (approximately) commutative. More checks will be done in the following sections.

After a $2\times 2$ CG step each side of the tensor $T$ has two vectors per side. Let us change variables on side 1 from $\bn_1,\bn_2$ to
\begin{equation}\label{eq:changevar}
	\bpsi_1= \frac{\bn_1+\bn_2}{|\bn_1+\bn_2|}\, ,\quad  \bd_1= \arccos(\bn_{1}\cdot \bn_{2}) \frac{\bn_{1}-\bn_{2}}{|\bn_{1}-\bn_{2}|}\,,
\end{equation}
where the prefactor in $\bd_1$ is chosen so that $|\bd_1|$ is a measure of the distance between the two vectors on the sphere. The change of variables is well defined except on a set of measure zero. The new variables $\bpsi_1,\bd_1$ have the property:
\beq
\bpsi_1\in S^{N-1},\quad \bd_1\cdot \bpsi_1 = 0
\eeq
Thus $\bd_1$ lives in an $(N-1)$-dimensional plane which we can identify with the tangent space $T_{\bpsi_1}S^{N-1}$. The integration measure is expressed in these coordinates as 
\begin{equation}
	d\mu(\bn_{1})d\mu(\bn_{2})= d\mu(\bpsi_1)d^{N-1}\bd_1\, J(\bd_1)\, ,\qquad J(\bd_1)= \left(\frac{\sin|\bd_1|}{|\bd_1|}\right)^{N-2}\, .
\end{equation}
We have to use this transformed measure so that the tensor contraction is preserved.

We do the described change of variables separately on each side of the tensor $T$, calling the resulting variables $\bpsi_i,\bd_i$, $i=1,\ldots,4$. We fix the sign convention for $\bd$'s so that 
\beq
\bd_2\propto \bn_3-\bn_4,\ \bd_3\propto \bn_6-\bn_5,\ \bd_4\propto \bn_8-\bn_7.
\eeq  
The described change of variables of course preserves the partition function. The $O(N)$ invariance is still manifest after the change of variables, with $\bpsi,\bd$ transforming as vectors under $O(N)$. 

The 4 variables $\bpsi_i$ living on the sphere are the same kind of variables as the original $\bn_i$. On the other hand $\bd$'s are an example of the $X$ variables. When we write the CG tensor $T$ as a function of $\bpsi,\bd$ we are representing it as $\mathbb{A}'$. Then we could truncate by putting $\bd$ to zero. However the just described procedure would not make the diagram commutative. Let us first describe an alternative procedure which works, and then explain.

What we need to do first is to write $T$ as a function of $\bpsi,\bd$, and then do the Fourier transform in $\bd$. We define this Fourier transform as:
\begin{equation}
	\widehat{T}(\bpsi,\bchi)= \int \left[\prod_{i}d^{N-1}\bd_iJ(\bd_i)^{1/2}e^{i \zeta_i \bchi_i\cdot \bd_i}\right]T(\bpsi, \bd)\,.
	\label{eq:CGfourier}
\end{equation}
We stress that we are only Fourier-transforming $\bd$ variables. The Fourier dual variables are tangent vectors $\bchi_i\in T_{\bpsi_i}S^{N-1}$. We choose sign factors $\zeta_{i}=1$ for $i=1,2$ (west and south sides of $T$) and $\zeta_{i}=-1$ for $i=3,4$ (east and north sides of $T$). These signs are chosen in a way that there are no minus signs when contracting the Fourier variables $\bchi$, i.e.~two $\widehat T$ tensors are contracted as
\beq
\int d\mu(\bpsi_1) \frac{d^{N-1}\bchi_1}{(2\pi)^{N-1}}\widehat{T}(\bpsi_1,\bchi_1,\ldots) \widehat{T}(\ldots,\bpsi_1,\bchi_1,\ldots)\,.
\eeq
Replacing $T$ with $\widehat{T}$ still preserves the partition function, as integrating over $\bchi_i$ only identifies the corresponding $\bd_i$ variables. 

The above Fourier transform is therefore a change variables which replaces one kind of $X$ variables ($\bd$'s) with another kind ($\bchi$'s).

Our truncation rule, which we call Rule R, is formulated in terms of these dual variables, setting them to zero:
\begin{equation}\label{eq:ruleReq}
	\text{Rule R\ }:A'(\bpsi)= \widehat{T}(\bpsi,0)\, ,
\end{equation}
We stress that this procedure gives a different answer than what setting $\bd$ to zero would give. This illustrates that the RG map depends on the choice of $X$ variables. We can also write Rule R equivalently as
\begin{equation}\label{eq:ruleR}
	\text{Rule R (equivalent)\ }:A'(\bpsi)= \int \prod_{i=1}^4d^{N-1}\bd_i\, J(\bd_i)^{1/2}\, T(\bpsi, \bd)\, .
\end{equation}

Rule R does not preserve the partition function exactly, i.e.~it does introduce a truncation error. However as we will see it makes the diagram \eqref{eq:diagramcomm} approximately commutative, and this will allow us to track the flow of the couplings between $\bn$ variables. 

To understand Rule R, and in particular why it is better to choose the $\bchi$'s as $X$ variables and not the $\bd$'s, let us look at the structure of the couplings. For our argument we assume that all our tensors are invariant under the reflections $\sigma_x$ and $\sigma_y$ across the $x$ and $y$ axes. These act by
\begin{equation}
	\begin{split}
		& \sigma_x: \begin{cases}(\bpsi_1,\bpsi_2,\bpsi_3,\bpsi_4)\mapsto(\bpsi_3,\bpsi_2,\bpsi_1,\bpsi_4)\, , \\(\bd_1,\bd_2,\bd_3,\bd_4)\mapsto(\bd_3,-\bd_2,\bd_1,-\bd_4)\, , \end{cases}\\ & \sigma_y: \begin{cases}(\bpsi_1,\bpsi_2,\bpsi_3,\bpsi_4)\mapsto(\bpsi_1,\bpsi_4,\bpsi_3,\bpsi_2)\, ,\\(\bd_1,\bd_2,\bd_3,\bd_4)\mapsto(-\bd_1,\bd_4,-\bd_3,\bd_2)\,.\end{cases}
	\end{split}\label{eq:sxsy}
\end{equation}
on the $\bpsi$, $\bd$ variables, while on the $\bchi$ variables we have
\begin{equation}
\begin{split}
    & \sigma_x: (\bchi_1,\bchi_2,\bchi_3,\bchi_4)\mapsto(-\bchi_3,-\bchi_2,-\bchi_1,-\bchi_4)\, ,\\ & \sigma_y: (\bchi_1,\bchi_2,\bchi_3,\bchi_4)\mapsto(-\bchi_1,-\bchi_4,-\bchi_3,-\bchi_2)\,,
\end{split}
\end{equation}
where the extra minus signs are due to $\zeta_3=\zeta_4=-1$ in \eqref{eq:CGfourier}. It is clear that $\sigma_x$ and $\sigma_y$ generate a $\mathbb{Z}_2\times \mathbb{Z}_2$ subgroup of the $D_4$ symmetry mentioned in the previous section.

Before applying Rule R, we will compute the the CG tensor $T$ using \eqref{eq:TCG}. For $\beta\gg 1$ the form of the resulting tensor is fixed by $O(N)$ symmetry:
\begin{equation}
    T(\bn)= e^{-S_T(\bn)},\quad S_T(\bn)=\beta \sum_{r,s}\Bt_{rs}\theta_{rs}+ \beta \sum_{r,s,t,u}\lt_{rstu}\theta_{rs}\theta_{tu} + O(\beta^{-2})
\end{equation}
up to a constant.\footnote{To be more precise, $O(N)$ symmetry tells us that the tensor can only depend on invariants. We then choose to write it using the quantities $\theta_{rs}$ as the original tensor $A$. Changing the basic invariant (e.g.~using $\bn_{r}\cdot \bn_{s}-1$) would just redefine the quartic and higher order couplings.} When we write $O(\beta^{-2})$ we mean ``$O(\beta^{-2})$ within the typical region'', i.e.~when $\theta_{rs}=O(\beta^{-1})$. 

The quadratic coupling matrix $\Bt$ and the quartic coupling tensor $\lt$ are determined by the couplings $B$ and $\lambda$ of the original tensor $A$ \eqref{eq:expS},\eqref{eq:S} (see Appendix \ref{app:nonAb}). $\Bt$ contains both an $O(1)$ and an $O(\beta^{-1})$ contributions, while $\lt$ is $O(1)$. 

Let's focus on the leading order couplings (in the typical region, where $\bd\sim O(\beta^{-1/2})$ ) between the $\bpsi$ and $\bd$ variables appearing in a single tensor $T$, these are linear combinations of the scalar products $\bpsi_i\cdot \bd_j \sim O(\beta^{-1})$ with $i\neq j$ (recall that for $i=j$ this scalar product vanishes). Imposing invariance under $\sigma_x$ and $\sigma_y$ we see that couplings between horizontal and vertical variables vanish. (For example, $\bd_1\cdot \bpsi_3$ is odd under $\sigma_y$.) Furthermore, we have equalities between couplings mapped to each other by symmetries. (E.g.~$\bd_2\cdot \bpsi_1$ is mapped by $\sigma_y$ to $\bd_4\cdot \bpsi_1$ and so should have equal couplings.)
Imposing both $\sigma_x,\sigma_y$ allows only the following structure:
\begin{equation}\label{eq:linCST}
    S_T\supset \beta \left[a_1(\bd_2+\bd_4)(\bpsi_1-\bpsi_3)- a_2(\bd_1+\bd_3)(\bpsi_2-\bpsi_4)\right]\sim O(1)\, ,
\end{equation}
for some constants $a_1$ and $a_2$ of $O(1)$. 
(The 90$^\circ$ rotation in $D_4$ further imposes $a_1=a_2$, but our argument below will not use this constraint.)

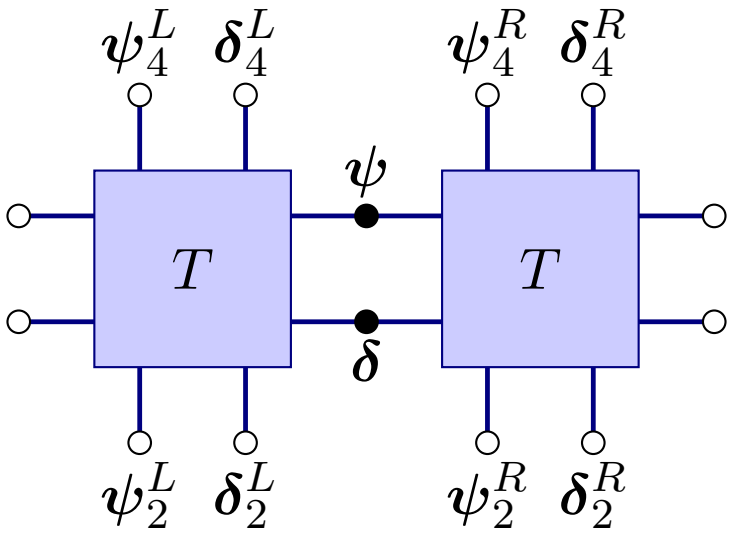
\begin{figure}[ht]
\centering
\begin{tikzpicture}[
    scale=0.5,
    site/.style={circle,draw=black,fill=white,inner sep=1.5pt},
    isite/.style={circle,draw=black,fill=black,inner sep=1.5pt},
    leg/.style={blue!50!black,line width=0.9pt},
    box/.style={draw=blue!50!black,fill=blue!20}
  ]
  \foreach \s in {-0.7,0.7} {
    \draw[leg] (-4.6,\s) -- (4.6,\s);                         
    \draw[leg] (-2.3+\s,-2.3) -- (-2.3+\s,2.3);               
    \draw[leg] ( 2.3+\s,-2.3) -- ( 2.3+\s,2.3);               
  }
  \draw[box] (-3.6,-1.3) rectangle (-1.0,1.3);
  \draw[box] ( 1.0,-1.3) rectangle ( 3.6,1.3);
  \node at (-2.3,0) {$T$};
  \node at ( 2.3,0) {$T$};
  \node[isite,label={[inner sep=1pt]above:$\bpsi$}] at (0, 0.7) {};
  \node[isite,label={[inner sep=1pt]below:$\bd$}] at (0,-0.7) {};
  \node[site,label={[inner sep=1pt]left:$\,$}]  at (-4.6, 0.7) {};   
  \node[site,label={[inner sep=1pt]left:$\,$}]  at (-4.6,-0.7) {};   
  \node[site,label={[inner sep=1pt]above:$\bpsi^{L}_4$}] at (-3.0, 2.3) {};   
  \node[site,label={[inner sep=1pt]above:$\bd^{L}_4$}] at (-1.6, 2.3) {};   
  \node[site,label={[inner sep=1pt]below:$\bpsi^{L}_2$}] at (-3.0,-2.3) {};   
  \node[site,label={[inner sep=1pt]below:$\bd^{L}_2$}] at (-1.6,-2.3) {};   
  \node[site,label={[inner sep=1pt]above:$\bpsi^{R}_4$}]     at ( 1.6, 2.3) {}; 
  \node[site,label={[inner sep=1pt]above:$\bd^{R}_4$}]  at ( 3.0, 2.3) {}; 
  \node[site,label={[inner sep=1pt]right:$\,$}]  at ( 4.6, 0.7) {}; 
  \node[site,label={[inner sep=1pt]right:$\,$}]  at ( 4.6,-0.7) {}; 
  \node[site,label={[inner sep=1pt]below:$\bpsi^{R}_{2}$}]  at ( 1.6,-2.3) {}; 
  \node[site,label={[inner sep=1pt]below:$\bd^{R}_2$}]  at ( 3.0,-2.3) {}; 
\end{tikzpicture}
\caption{Contraction of CG tensors. In the partition function all legs are contracted.}
\label{fig:contTCG}
\end{figure}

Now we consider how these couplings appear in the partition function. For this it is enough to look at the basic building block represented in Fig.~\ref{fig:contTCG}. 
Given \eqref{eq:linCST} the leading order couplings involving $\bd$ that enter in the partition function are ($\bd$ is $\bd_1$ for the tensor on the right and $\bd_3$ for the tensor on the left)
\begin{equation}\label{eq:deltac}
    -\beta a_2\bd \cdot(\bpsi^{R}_2- \bpsi^{R}_4 +\bpsi^{L}_2- \bpsi^{L}_4)\, .
\end{equation}
We see that $\bd$ couples to what looks like the lattice discretization of a first derivative of $\bpsi$ in the $y$ direction. Clearly this coupling structure holds for every horizontal $\bd$ variable, which then couples to a first derivative of the $\bpsi$ variables. For a vertical $\bd$ variable the coupling structure is the same swapping $a_2$ with $a_1$ and vertical $\bpsi$ variables with horizontal ones, with the linear combination of $\bpsi$ variables giving a first derivative in the $x$ direction. 

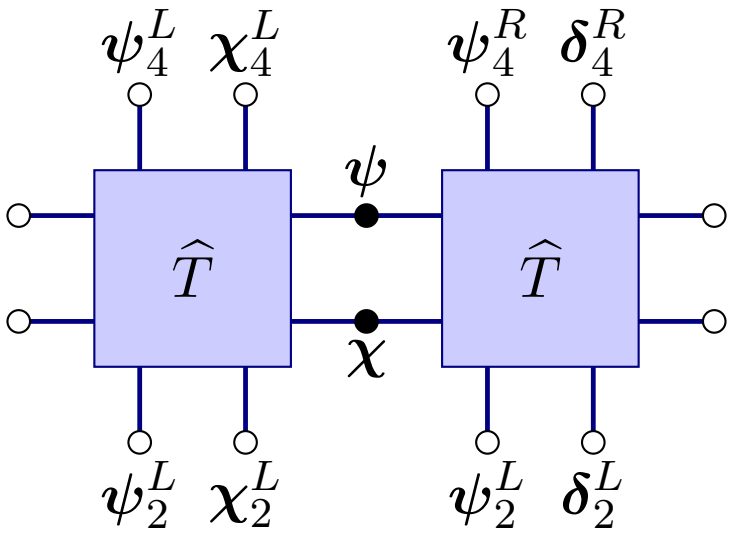
\begin{figure}[ht]
\centering
\begin{tikzpicture}[
    scale=0.5,
    site/.style={circle,draw=black,fill=white,inner sep=1.5pt},
    isite/.style={circle,draw=black,fill=black,inner sep=1.5pt},
    leg/.style={blue!50!black,line width=0.9pt},
    box/.style={draw=blue!50!black,fill=blue!20}
  ]
  \foreach \s in {-0.7,0.7} {
    \draw[leg] (-4.6,\s) -- (4.6,\s);                         
    \draw[leg] (-2.3+\s,-2.3) -- (-2.3+\s,2.3);               
    \draw[leg] ( 2.3+\s,-2.3) -- ( 2.3+\s,2.3);               
  }
  \draw[box] (-3.6,-1.3) rectangle (-1.0,1.3);
  \draw[box] ( 1.0,-1.3) rectangle ( 3.6,1.3);
  \node at (-2.3,0) {$\widehat{T}$};
  \node at ( 2.3,0) {$\widehat{T}$};
  \node[isite,label={[inner sep=1pt]above:$\bpsi$}] at (0, 0.7) {};
  \node[isite,label={[inner sep=1pt]below:$\bchi$}] at (0,-0.7) {};
  \node[site,label={[inner sep=1pt]left:$\,$}]  at (-4.6, 0.7) {};   
  \node[site,label={[inner sep=1pt]left:$\,$}]  at (-4.6,-0.7) {};   
  \node[site,label={[inner sep=1pt]above:$\bpsi_4^{L}$}] at (-3.0, 2.3) {};   
  \node[site,label={[inner sep=1pt]above:$\bchi^{L}_4$}] at (-1.6, 2.3) {};   
  \node[site,label={[inner sep=1pt]below:$\bpsi_2^{L}$}] at (-3.0,-2.3) {};   
  \node[site,label={[inner sep=1pt]below:$\bchi^{L}_2$}] at (-1.6,-2.3) {};   
  \node[site,label={[inner sep=1pt]above:$\bpsi^{R}_4$}]     at ( 1.6, 2.3) {}; 
  \node[site,label={[inner sep=1pt]above:$\bd^{R}_{4}$}]  at ( 3.0, 2.3) {}; 
  \node[site,label={[inner sep=1pt]right:$\,$}]  at ( 4.6, 0.7) {}; 
  \node[site,label={[inner sep=1pt]right:$\,$}]  at ( 4.6,-0.7) {}; 
  \node[site,label={[inner sep=1pt]below:$\bpsi^{L}_{2}$}]  at ( 1.6,-2.3) {}; 
  \node[site,label={[inner sep=1pt]below:$\bd^{L}_{2}$}]  at ( 3.0,-2.3) {}; 
\end{tikzpicture}
\caption{Contraction of $\widehat{T}$ tensors. In the partition function all legs are contracted.}
\label{fig:contThat}
\end{figure}

Now let us repeat this calculation in the Fourier transformed tensor. In the action of $\widehat{T}$ the leading order couplings between the $\bpsi$ and $\bchi$ variables have the form\footnote{Terms with odd powers of $\bchi$ are imaginary since $\widehat{T}(\bpsi, \bchi)^{*}= \widehat{T}(\bpsi, -\bchi)$.}
\begin{equation}\label{eq:Sthatlinear}
    S_{\widehat{T}}\supset i\left[\widehat{a}_1(\bchi_2-\bchi_4)(\bpsi_1-\bpsi_3)- \widehat{a}_2(\bchi_1-\bchi_3)(\bpsi_2-\bpsi_4)\right]\sim O(1)\, , 
\end{equation}
where $\widehat{a}_1=\widehat{a}_2$ (both of $O(1)$) would be imposed by the $90^\circ$ rotation. The lack of an explicit $\beta$ is because in the typical region $\bchi\sim O(\beta^{1/2})$. Now the basic contraction in the partition function is the one in Fig.~\ref{fig:contThat}.
and the leading order couplings involving $\bchi$ are
\begin{equation}\label{eq:chicoup}
    -i\widehat{a}_2\bchi \cdot(\bpsi^{R}_2- \bpsi^{R}_4 -\bpsi^{L}_2+\bpsi^{L}_4)\, . 
\end{equation}
The quantity in brackets differs only by signs from the one in \eqref{eq:deltac}, but this is enough to turn the linear combination of the $\bpsi$ variables into a lattice discretization of a \emph{second} derivative. 

Now let us connect this to the discussion of Section \ref{sec:remarks-on-the-triangular-structure-of-the-exact-rg-map}. We are comparing two choices of $X$ variables, the $\bd$'s or the $\bchi$'s, and to determine the best one we have to consider how well the corresponding maps make the diagram \eqref{eq:diagramcomm} commutative when we apply the RG map again without truncating away the $X$ variables. We now argue that the discussion above suggests that $\bchi$ is the best choice. For this we imagine what would happen if we repeated the computation with the variables $X$ turned on from the start. We see that the contractions in Fig.~\ref{fig:contTCG} and Fig.~\ref{fig:contThat}, with their couplings \eqref{eq:deltac} \eqref{eq:chicoup}, precisely determine the discrepancy between the two paths from $\mathbb{A}$ (corresponding to $e^{-S_{T}(\bpsi, \bd)}$ for $X=\bd$ and to $e^{-S_{\widehat{T}}(\bpsi, \bchi)}$ for $X=\bchi$) to $A'= e^{-S'(\bpsi)}$. Indeed as we follow the path 
\begin{equation}
    \mathbb{A} \xrightarrow[]{\mathcal{R_{\rm ex}}} \mathbb{A}' \xrightarrow[]{\mathcal{E}} A'
\end{equation}
in \eqref{eq:diagramcomm} the chosen variable $X$ is kept and integrated over, the other path instead starts by setting $X$ to zero and the corresponding couplings are ignored. With $X=\bd$ as we follow the first path and apply $\mathcal{R}_{\rm ex}$ the $\bd$ are integrated over and, because of their coupling to first derivatives, renormalize the stiffness of the $\bpsi$ variables (i.e.~the leading kinetic term) already by $O(1)$ terms. These terms are missed if instead we follow the other path and apply $\mathcal{E}$ first. On the other hand choosing $X=\bchi$, since these couple to second derivatives, even if we keep them and contract them they will not renormalize the the leading kinetic term at $O(1)$. The conclusion therefore is that with $X=\bd$ the commutativity of \eqref{eq:diagramcomm} fails already at $O(1)$, while it can be pushed to subleading order choosing $X=\bchi$. 

It has to be kept in mind that the above argument has two aspects which make it incomplete. First we only looked at quadratic terms in the tensor, the $O(1)$ couplings. For $N=2$ these give the full picture and, as we will see, the commutativity holds up to exponentially small corrections, if we set the quartic couplings to zero, which is consistent for $N=2$.
For $N>2$ instead we have terms of $O(\beta^{-1})$ (coming from both the subleading part of the quadratic couplings $\Bt$ and the quartic ones) which were not taken into account in this argument. The expectation is therefore that commutativity holds up to $O(\beta^{-1})$ terms for $N>2$. The second issue is that we only looked at the first iteration of $\mathcal{R}_{\rm ex}$ while in principle we want commutativity to hold after any number of steps (i.e.~any number of $X$ variables is allowed in $\mathbb{A}$), we will show that for $N=2$ commutativity holds in this stronger form up to exponentially small terms. We postpone a more detailed discussion of commutativity for the non-Abelian case to Section \ref{sec:nonAbdisc}.

\section{Abelian theory ($N = 2$)}\label{sec:abelian-theory-n--2}

Above we presented an argument that Rule R can capture the flow of the $G_0$ couplings exactly at $O(1)$. In this section we want to explicitly show this, when the target is $S^1$ and the theory is substantially simpler. With $\bn_i= e^{i\phi_i}$ we have $\theta_{ij}=(\phi_i-\phi_j)^2$. So our initial action $S$ becomes
\begin{equation}
    S(\phi_1, \phi_2, \phi_3, \phi_4)=\beta \sum_{ij}B_{ij}(\phi_i-\phi_j)^2+ \beta \sum_{ijkl}\lambda_{ijkl}(\phi_i-\phi_j)^2(\phi_k-\phi_l)^2\, ,
\end{equation}
i.e.~quadratic in the angle differences with quartic corrections. Note the shift symmetry in all variables, which is just how the continuous part of $O(2)$ symmetry looks in the angular variables. We will be working at large $\beta$, i.e.~in the low temperature regime. In this regime the angle differences are typically small, and the fact that the angles take value on the compact manifold (a circle) can be ignored up to exponentially suppressed effects. We will therefore work with non-compact real variables $\phi_i$. 

We will also set the quartic couplings $\lambda_{ijkl}$ to zero, so that the action is quadratic. Since the integration measure is flat for $N=2$, the quartic couplings will not be generated within the described approximations by the quadratic ones, so setting them to zero is consistent. Therefore all computations for $N=2$ become rather straightforward as they reduce to simple Gaussian integrals built contracting tensors with action
\begin{align}
      &S(\phi_1, \phi_2, \phi_3, \phi_4)=\beta \sum_{ij}B_{ij}(\phi_i-\phi_j)^2\nonumber
      \\&= \beta \left[(\phi_1-\phi_2)^2+(\phi_2-\phi_3)^2+ (\phi_3-\phi_4)^2+ (\phi_4-\phi_1)^2\right]+ \beta c\left[(\phi_1-\phi_3)^2+(\phi_2-\phi_4)^2\right]\, \label{eq:2nd}\\
    & \equiv \beta(1+c) \left[(\phi_1-\phi_3)^2+(\phi_2-\phi_4)^2\right] + \beta (\phi_1-\phi_2+\phi_3-\phi_4)^2,
    \label{eq:3rd}
\end{align}
where in \eqref{eq:2nd} we picked a particular $D_4$ symmetric parametrization of $B_{ab}$:
\beq
	B_{12}=B_{23}=B_{34}=B_{41}=\frac 1 2,\quad B_{13}=B_{24}=\frac c2.
\eeq 
(The first of these is a normalization choice.) Eq.~\eqref{eq:3rd} is just a more compact rewrite, whose existence follows from the fact that the 3d representation of $D_4$ acting on the angle differences splits into the 2d irrep spanned by $\phi_1-\phi_3,\phi_2-\phi_4$ and the 1d irrep spanned by $\phi_1-\phi_2+\phi_3-\phi_4$.

As mentioned, the continuous part of the $O(2)$ symmetry acts shifting all angles simultaneously, $\phi_a\mapsto \phi_a+\alpha$, while the $\bZ_2$ part flips their sign. 

The quadratic form \eqref{eq:3rd} is positive semidefinite for $c>-1$ and $\beta>0$, with a single zero eigenvalue due to the shift symmetry.

\subsection{RG map from Rule R}\label{sec:ruleRN2}

The CG tensor $T$ is immediate to compute from \eqref{eq:TCG}, and the new variables $\bpsi, \bd$ for $N=2$ become, with $\bpsi=e^{i\psi}$ and $\bd = \delta$: 
\begin{equation}
    \psi_1= \frac{\phi_1+\phi_2}{2}\, , \qquad \delta_1=\phi_1-\phi_2\, .
\end{equation}
Notice that $\delta$ is neutral under the shift symmetry. The CG tensor in terms of these variables is, up to a constant, $ T(\psi, \delta)= e^{-S_T(\psi, \delta)}$ with 
\begin{align}
     &S_T(\psi, \delta)=\beta \frac{(1+c)(3+c)}{2+c}\left[(\psi_1-\psi_3)^2+ (\psi_2-\psi_4)^2\right]+\beta\frac{4(1+c)}{3+c}(\psi_1-\psi_2+\psi_3-\psi_4)^2 \nonumber \\ 
     & + \beta \frac{2(1+c)}{2+c}\left[(\delta_1+\delta_3)(\psi_2-\psi_4)-(\delta_2+\delta_4)(\psi_1-\psi_3)\right]
     \label{eq:STCGN2}
     \\ & +\beta \frac{c+1}{c+2}\left[(\delta_1+\delta_3)^2+(\delta_2+\delta_4)^2\right]+\beta\frac{c+3}{8}(\delta_1+\delta_2-\delta_3-\delta_4)^2 +\beta\frac{c+1}{8}(\delta_1-\delta_2-\delta_3+\delta_4)^2\,\nonumber .
\end{align}
A few comments are in order. The first line in $S_T$, the purely $\psi$ part, has the same functional form of \eqref{eq:3rd}; this is guaranteed by the $D_4$ and shift symmetries. The last two lines of \eqref{eq:STCGN2} contain the purely $\delta$ part, one easily check that the corresponding quadratic form is positive definite for $c>-1$, which means that the $\delta$ variables are massive and can be safely integrated over. The three independent couplings corresponds again to the decomposition of the $D_4$ representation, now 4-dimensional due to the absence of the shift symmetry, into irreps. Finally the $\psi-\delta$ couplings in the second line of \eqref{eq:STCGN2} have precisely the structure \eqref{eq:linCST} discussed in the previous section, namely $\delta$ couples to first derivatives of $\psi$ when contracting. 

The computation of the Fourier transformed tensor is equally straightforward. We find up to a constant, $\widehat{T}(\psi, \chi)= e^{-S_{\widehat{T}}(\psi, \chi)}$ with 
\begin{equation}\label{eq:SThatN2}
\begin{split}
     S_{\widehat{T}}(\psi, \chi)&=\beta (1+c)\left[(\psi_1-\psi_3)^2+ (\psi_2-\psi_4)^2\right]+\beta\frac{4(1+c)}{3+c}(\psi_1-\psi_2+\psi_3-\psi_4)^2 \\ & - \frac{i}{2}\left[(\chi_1-\chi_3)(\psi_2-\psi_4)-(\chi_2-\chi_4)(\psi_1-\psi_3)\right]\\ & +\frac{c+2}{16\beta(c+1)}\left[(\chi_1-\chi_3)^2+(\chi_2-\chi_4)^2\right]+\frac{1}{8\beta(c+3)}(\chi_1+\chi_2+\chi_3+\chi_4)^2\\&+\frac{1}{8\beta(c+1)}(\chi_1-\chi_2+\chi_3-\chi_4)^2\, .
\end{split}
\end{equation}
Notice also that the $\psi-\chi$ couplings are of the form discussed in the previous section, which imply that $\chi$ couples to discretized second derivatives of $\psi$, when contracting the tensors.

To extract the renormalized couplings using Rule R \eqref{eq:ruleReq} we just need to look at the first line of \eqref{eq:SThatN2} which has the exact same form of \eqref{eq:3rd} with parameters $\beta'$ and $c'$
\begin{equation}\label{eq:RGN2}
        \beta'= \frac{4\beta(c+1)}{c+3}\, , \qquad c'= \frac{c-1}{4}\, .
\end{equation}
We emphasize that this map is an approximation to the full RG map. But as we will see now, it has some very nice physically expected features.

To analyze the RG flow pattern and the fixed point structure, it's convenient to change to the variables\footnote{The action in this parametrization is
	$
		S(\phi_1, \phi_2, \phi_3, \phi_4)=\beta_{\rm eff}\left[(\phi_1-\phi_3)^2+(\phi_2-\phi_4)^2\right] + \beta_{\rm eff}(1-g) (\phi_1-\phi_2+\phi_3-\phi_4)^2
$.}
\begin{equation}
	\beta_{\rm eff} = \beta (1+c) \, , \qquad g= \frac{c}{c+1}\, .
\end{equation}
The constraints $\beta>0$, $c>-1$ translate into $\beta_{\rm eff}>0, g <1$. Quantity $\beta_{\rm eff}$ is the true effective temperature. To see this one expands the action in the smooth-$\phi$ approximation, and sees that the two-derivative quadratic term is proportional to $\beta_{\rm eff}$.

Thus we expect that  $\beta_{\rm eff}$ should not renormalize in the considered Abelian case. And indeed, the RG map in these variables take the form
\begin{equation}
	 \beta_{\rm eff}'= \beta_{\rm eff},\quad g'=f(g) =\frac{2}{3-2g} -1\,.
\end{equation}
In other words  $\beta_{\rm eff}$ does not renormalize, while $g$ transforms in a  $\beta_{\rm eff}$-independent way. The transformation of $g$ has a fixed point
\beq
g_*=-1/2,\quad f(g_*)=g_*\,.
\eeq
This corresponds to $c_*=-1/3>-1$, i.e.~within the region of parameters where all the Gaussian integrals converge.

Therefore, our RG map has a fixed line parametrized by  $\beta_{\rm eff}>0$. This is the correct IR behavior of the discussed model at low temperatures, namely below the BKT transition temperature: the theory flows to the compact boson CFT \cite{Berezinskii:1972, Kosterlitz:1973xp, PhysRevB.16.1217}, which has an exactly marginal deformation. 

Furthermore, let us look at the linearized RG map around the fixed point. We have
\beq
f(g_*+\epsilon) \approx g_*+f'(g_*) \epsilon,\quad f'(g_*)=1/4\,.\label{eq:lambda}
\eeq
The eigenvalues $\lambda$ of the RG map linearized around a fixed point give the scaling dimensions $\Delta$ of the deformations perturbing the fixed point in the form $\lambda = a^{d-\Delta}$ where $a$ is the rescaling factor of the lattice for a single RG step, and $d$ is the number of spatial dimensions, so $a=2$, $d=2$ for us. Since from \eqref{eq:lambda} we have $\lambda=1/4=2^{-2}$, we read off the scaling dimension $\Delta=4$. This matches exactly the dimension of the leading irrelevant deformation $(\partial^2 \phi)^2$ of the free scalar CFT!

These results show that Rule R works well. This is undoubtedly related to $\chi$'s coupled to discretized second derivatives when CG tensors are contracted, which suggests that the diagram \eqref{eq:diagramcomm} does indeed commute. We discuss this more precisely in the next section.

\subsection{Iterating CG steps for $N=2$}
\label{sec:N2ex}
To understand better why Rule R is successful, let us do the exact computation: iterate the CG step in terms of the $\widehat{T}$ tensors without truncating, i.e.~preserving the partition function. We will then compare the outcome with that of Rule R. In other words we want to explicitly check to what extent the choice $X=\chi$ makes \eqref{eq:diagramcomm} commutative. 

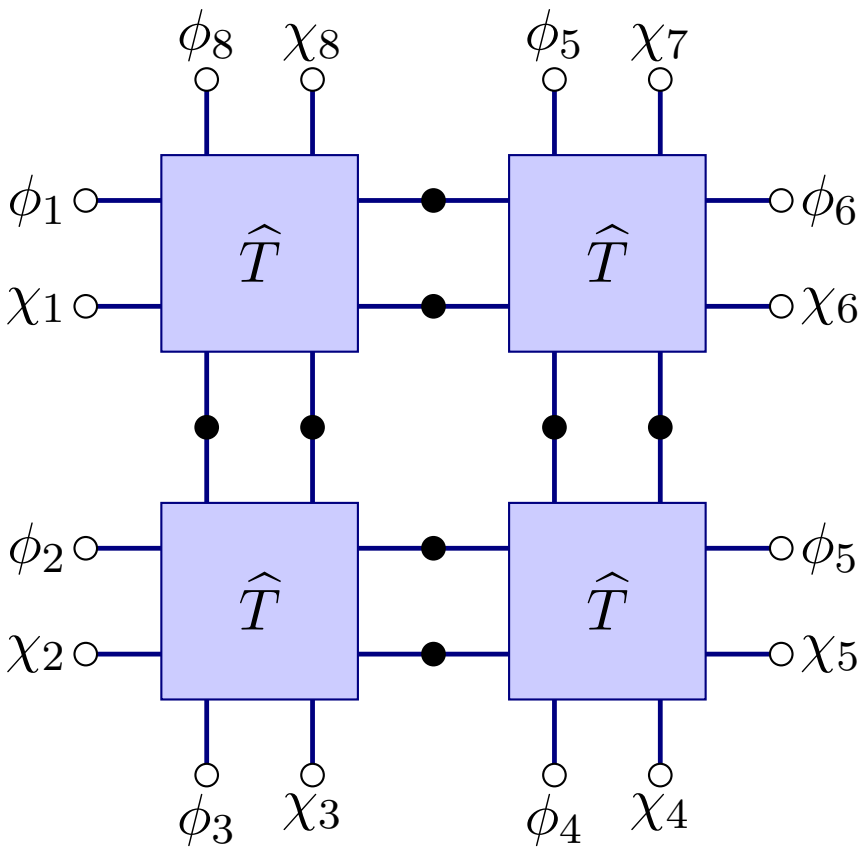
\begin{figure}[ht]
\centering
\begin{tikzpicture}[
    scale=0.5, baseline={([yshift=-.5ex]current bounding box.center)},
    site/.style={circle,draw=black,fill=white,inner sep=1.5pt},
    isite/.style={circle,draw=black,fill=black,inner sep=1.5pt},
    leg/.style={blue!50!black,line width=0.9pt},
    box/.style={draw=blue!50!black,fill=blue!20}
  ]
  \foreach \y in {-3.0,-1.6,1.6,3.0}
    \draw[leg] (-4.6,\y) -- (4.6,\y);
  \foreach \x in {-3.0,-1.6,1.6,3.0}
    \draw[leg] (\x,-4.6) -- (\x,4.6);
  \foreach \cx/\cy in {-2.3/2.3, 2.3/2.3, -2.3/-2.3, 2.3/-2.3} {
    \draw[box] (\cx-1.3,\cy-1.3) rectangle (\cx+1.3,\cy+1.3);
    \node at (\cx,\cy) {$\widehat{T}$};
  }
  \node[isite,label={[inner sep=1pt]above:$\,$}] at (0, 3.0) {};  
  \node[isite,label={[inner sep=1pt]below:$\,$}] at (0, 1.6) {};  
  \node[isite,label={[inner sep=1pt]above:$\,$}] at (0,-1.6) {};  
  \node[isite,label={[inner sep=1pt]below:$\,$}] at (0,-3.0) {};  
  \node[isite,label={[inner sep=1pt]left:$\,$}]  at (-3.0,0) {};  
  \node[isite,label={[inner sep=1pt]right:$\,$}] at (-1.6,0) {};  
  \node[isite,label={[inner sep=1pt]left:$\,$}]  at ( 1.6,0) {};  
  \node[isite,label={[inner sep=1pt]right:$\,$}] at ( 3.0,0) {};  
  \node[site,label={[inner sep=1pt]right:$\chi_5$}]     at ( 4.6,-3.0) {};  
  \node[site,label={[inner sep=1pt]right:$\phi_5$}]     at ( 4.6,-1.6) {};
  \node[site,label={[inner sep=1pt]right:$\chi_6$}]     at ( 4.6, 1.6) {};
  \node[site,label={[inner sep=1pt]right:$\phi_6$}]     at ( 4.6, 3.0) {};
  \node[site,label={[inner sep=1pt]above:$\chi_7$}]     at ( 3.0, 4.6) {};  
  \node[site,label={[inner sep=1pt]above:$\phi_5$}]     at ( 1.6, 4.6) {};
  \node[site,label={[inner sep=1pt]above:$\chi_8$}]     at (-1.6, 4.6) {};
  \node[site,label={[inner sep=1pt]above:$\phi_8$}]     at (-3.0, 4.6) {};
  \node[site,label={[inner sep=1pt]left:$\phi_1$}]      at (-4.6, 3.0) {};  
  \node[site,label={[inner sep=1pt]left:$\chi_1$}]   at (-4.6, 1.6) {};
  \node[site,label={[inner sep=1pt]left:$\phi_{2}$}]   at (-4.6,-1.6) {};
  \node[site,label={[inner sep=1pt]left:$\chi_{2}$}]   at (-4.6,-3.0) {};
  \node[site,label={[inner sep=1pt]below:$\phi_3$}]  at (-3.0,-4.6) {};  
  \node[site,label={[inner sep=1pt]below:$\chi_{3}$}]  at (-1.6,-4.6) {};
  \node[site,label={[inner sep=1pt]below:$\phi_4$}]  at ( 1.6,-4.6) {};
  \node[site,label={[inner sep=1pt]below:$\chi_{4}$}]  at ( 3.0,-4.6) {};
\end{tikzpicture}
\caption{Contraction for the second CG step.}
\label{fig:fourThat}
\end{figure}

\begin{figure}
	\centering
	\scalebox{0.8}{%
		\begin{tikzpicture}[
			scale=0.5, baseline={([yshift=-.5ex]current bounding box.center)},
			site/.style={circle,draw=black,fill=white,inner sep=1.5pt},
			leg/.style={blue!50!black,line width=0.9pt},
			box/.style={draw=blue!50!black,fill=blue!20},
			leglab/.style={fill=white,inner sep=0.8pt,font=\footnotesize}
			]
			\foreach \dx/\dy/\tx/\ty in {-1/0/0/1, 0/-1/-1/0, 1/0/0/1, 0/1/-1/0} {
				\draw[leg] ({1.8*\dx+1.35*\tx},{1.8*\dy+1.35*\ty}) -- ({4.7*\dx+1.35*\tx},{4.7*\dy+1.35*\ty}); 
				\foreach \o in {0.45,-0.45,-1.35}
				\draw[leg] ({1.8*\dx+\o*\tx},{1.8*\dy+\o*\ty}) -- ({3.1*\dx+\o*\tx},{3.1*\dy+\o*\ty})
				-- ({3.8*\dx-0.45*\tx},{3.8*\dy-0.45*\ty});                                 
				\draw[leg] ({3.8*\dx-0.45*\tx},{3.8*\dy-0.45*\ty}) -- ({4.7*\dx-0.45*\tx},{4.7*\dy-0.45*\ty}); 
			}
			\draw[box] (-1.8,-1.8) rectangle (1.8,1.8);
			\node at (0,0) {$\widehat{T}_n$};
			\node[leglab] at (-2.45, 0.45) {$\rho_1$};
			\node[leglab] at (-2.45,-0.45) {$\vec{x}_1$};
			\node[leglab] at (-2.45,-1.35) {$\vec{x}_1'$};
			\node[leglab] at (-0.45,-2.45) {$\rho_2$};
			\node[leglab] at ( 0.45,-2.45) {$\vec{x}_2$};
			\node[leglab] at ( 1.35,-2.45) {$\vec{x}_2'$};
			\node[leglab] at ( 2.45, 0.45) {$\rho_3$};
			\node[leglab] at ( 2.45,-0.45) {$\vec{x}_3$};
			\node[leglab] at ( 2.45,-1.35) {$\vec{x}_3'$};
			\node[leglab] at (-0.45, 2.45) {$\rho_4$};
			\node[leglab] at ( 0.45, 2.45) {$\vec{x}_4$};
			\node[leglab] at ( 1.35, 2.45) {$\vec{x}_4'$};
			\node[site,label={[inner sep=1pt]left:$\psi_1$}]      at (-4.7, 1.35) {};  
			\node[site,label={[inner sep=1pt]left:$\vec{X}_1$}]   at (-4.7,-0.45) {};
			\node[site,label={[inner sep=1pt]below:$\psi_2$}]     at (-1.35,-4.7) {};  
			\node[site,label={[inner sep=1pt]below:$\vec{X}_2$}]  at ( 0.45,-4.7) {};
			\node[site,label={[inner sep=1pt]right:$\psi_3$}]     at ( 4.7, 1.35) {};  
			\node[site,label={[inner sep=1pt]right:$\vec{X}_3$}]  at ( 4.7,-0.45) {};
			\node[site,label={[inner sep=1pt]above:$\psi_4$}]     at (-1.35, 4.7) {};  
			\node[site,label={[inner sep=1pt]above:$\vec{X}_4$}]  at ( 0.45, 4.7) {};
	\end{tikzpicture}}=   $\int \left[\prod_{i=1}^4d\delta_i e^{i \zeta_i \rho_i \delta_i}\right]$\scalebox{0.75}{%
		\begin{tikzpicture}[
			scale=0.5, baseline={([yshift=-.5ex]current bounding box.center)},
			site/.style={circle,draw=black,fill=white,inner sep=1.5pt},
			isite/.style={circle,draw=black,fill=black,inner sep=1.5pt},
			leg/.style={blue!50!black,line width=0.9pt},
			Xleg/.style={blue!50!black,line width=1pt},
			box/.style={draw=blue!50!black,fill=blue!20}
			]
			\foreach \y in {4.0,-1.6} \draw[leg]  (-5.4,\y) -- (5.4,\y);   
			\foreach \y in {1.6,-4.0} \draw[Xleg] (-5.4,\y) -- (5.4,\y);   
			\foreach \x in {-4.0,1.6} \draw[leg]  (\x,-5.4) -- (\x,5.4);   
			\foreach \x in {-1.6,4.0} \draw[Xleg] (\x,-5.4) -- (\x,5.4);   
			\foreach \cx/\cy in {-2.8/2.8, 2.8/2.8, -2.8/-2.8, 2.8/-2.8} {
				\draw[box] (\cx-1.6,\cy-1.6) rectangle (\cx+1.6,\cy+1.6);
				\node at (\cx,\cy) {$\widehat{T}_{n-1}$};
			}
			\node[isite,label={[inner sep=1pt]above:$\,$}] at (0, 4.0) {};   
			\node[isite,label={[inner sep=1pt]above:$\,$}] at (0, 1.6) {};   
			\node[isite,label={[inner sep=1pt]above:$\,$}] at (0,-1.6) {};   
			\node[isite,label={[inner sep=1pt]above:$\,$}] at (0,-4.0) {};   
			\node[isite,label={[inner sep=1pt]right:$\,$}] at (-4.0,0) {};   
			\node[isite,label={[inner sep=1pt]right:$\,$}] at (-1.6,0) {};   
			\node[isite,label={[inner sep=1pt]right:$\,$}] at ( 1.6,0) {};   
			\node[isite,label={[inner sep=1pt]right:$\,$}] at ( 4.0,0) {};   
			\node[site,label={[inner sep=1pt]left:$\psi_1+\tfrac{1}{2}\delta_1$}]  at (-5.4, 4.0) {};
			\node[site,label={[inner sep=1pt]left:$\vec{x}_1$}]        at (-5.4, 1.6) {};
			\node[site,label={[inner sep=1pt]left:$\psi_1-\tfrac{1}{2}\delta_1$}]  at (-5.4,-1.6) {};
			\node[site,label={[inner sep=1pt]left:$\vec{x}_1'$}]       at (-5.4,-4.0) {};
			\node[site,label={[inner sep=1pt]below:$\psi_2+\tfrac{1}{2}\delta_2$}] at (-4.0,-5.4) {};
			\node[site,label={[inner sep=1pt]below:$\vec{x}_2'$}]       at (-1.6,-5.4) {};
			\node[site,label={[inner sep=1pt]below:$\psi_2-\tfrac{1}{2}\delta_2$}] at ( 1.6,-5.4) {};
			\node[site,label={[inner sep=1pt]below:$\vec{x}_2$}]      at ( 4.0,-5.4) {};
			\node[site,label={[inner sep=1pt]right:$\psi_3+\tfrac{1}{2}\delta_3$}] at ( 5.4, 4.0) {};
			\node[site,label={[inner sep=1pt]right:$\vec{x}_3$}]       at ( 5.4, 1.6) {};
			\node[site,label={[inner sep=1pt]right:$\psi_3-\tfrac{1}{2}\delta_3$}] at ( 5.4,-1.6) {};
			\node[site,label={[inner sep=1pt]right:$\vec{x}_3'$}]      at ( 5.4,-4.0) {};
			\node[site,label={[inner sep=1pt]above:$\psi_4+\tfrac{1}{2}\delta_4$}] at (-4.0, 5.4) {};
			\node[site,label={[inner sep=1pt]above:$\vec{x}_4'$}]       at (-1.6, 5.4) {};
			\node[site,label={[inner sep=1pt]above:$\psi_4-\tfrac{1}{2}\delta_4$}] at ( 1.6, 5.4) {};
			\node[site,label={[inner sep=1pt]above:$\vec{x}_4$}]      at ( 4.0, 5.4) {};
	\end{tikzpicture}}\, .
	\caption{The $n$-th coarse-graining step.}
	\label{fig:iter}
\end{figure}
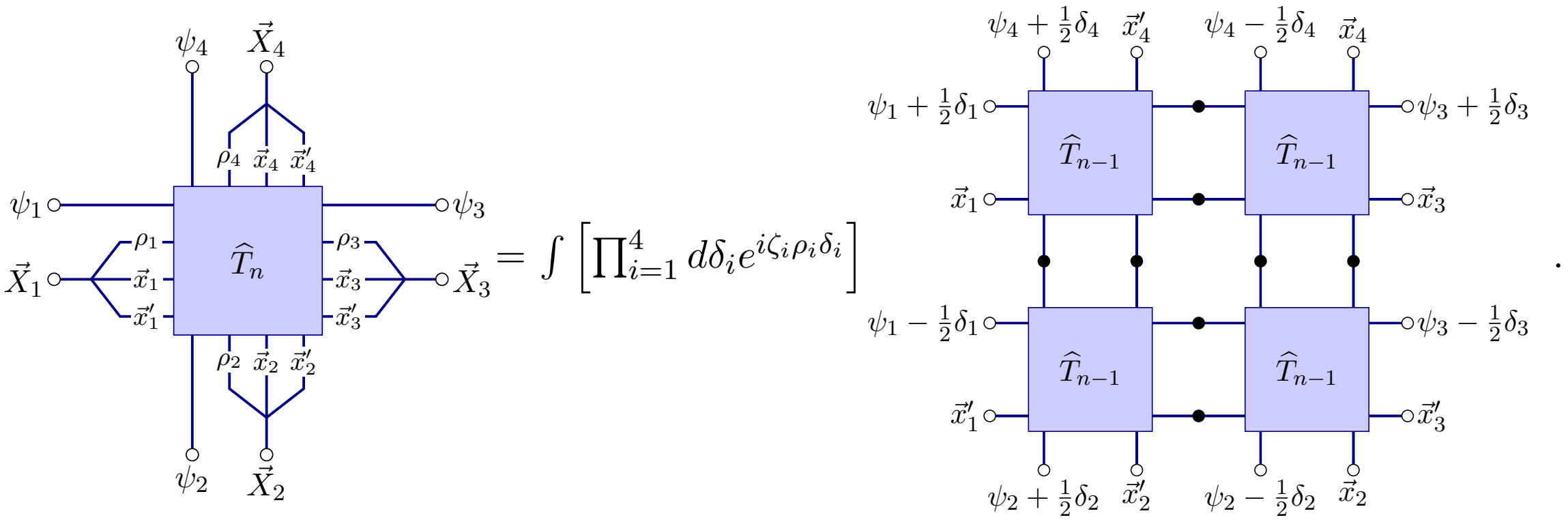

The first step is contract four copies of $\hat T$. See Fig.~\ref{fig:fourThat} for naming conventions.
This depends on 8 $\phi$'s and 8 $\chi$'s. We set the $\chi$'s aside while we change from $\phi$'s to half-sums $\psi$ and differences $\delta$, as before. We finally Fourier transform the differences to replace them with new variables called $\rho$. This gives a tensor denoted $\widehat{T}_2$ that depends on 4 $\psi$'s and $4+8$ Fourier variables $(\rho, \chi)$. Clearly the procedure can be iterated, at each step the partition function is preserved and after $n$ steps we have a tensor $\widehat{T}_n$ which depends on $4$ variables $\psi$ and the total of $4\times (2^{n}-1)$ Fourier variables collectively denoted $X$. We group these into $4$ vectors $\vec{X}_i$, one per side $i$, each with $2^{n}-1$ components. In the notation of Section \ref{sec:remarks-on-the-triangular-structure-of-the-exact-rg-map} this procedure defines the map $\mathcal{R}_{\rm ex}$.
The iterative procedure is described by the contraction in Fig.~\ref{fig:iter}; notice that the $X$ variables of $\widehat{T}_n$ are constructed out of those of $\widehat{T}_{n-1}$ as 
\beq
\vec{X}_i= (\rho_i, \vec{x}_i, \vec{x}'_i)\,.\label{eq:Xconstr}
\eeq 

To write down the general form of $\widehat{T}_n$ we need to keep track of the $D_4$ symmetry action across an inductive step; we do so defining recursively the operation
\begin{equation}
    P_n(\rho, \vec{x}, \vec{x}')= (\rho, P_{n-1}\vec{x}', P_{n-1}\vec{x})\, ,
\end{equation}
with $P_1=1$. Note that this definition implies $P_n^2= 1$ for any $n$. This operation is needed because reflecting the tensor across the $x$ or $y$ axes also swaps the position of the legs on the side of the tensor perpendicular to the reflection axis. The $D_4$ symmetry then acts as follows. The reflection $\sigma_x$ and the counterclockwise $90^{\circ}$ rotation act as:
\begin{equation}
\begin{split}
    & \sigma_x:(\vec{X}_1,\vec{X}_2,\vec{X}_3,\vec{X}_4)\mapsto -(\vec{X}_3,P_n\vec{X}_2,\vec{X}_1,P_n\vec{X}_4)\\ &   r:(\vec{X}_1,\vec{X}_2,\vec{X}_3,\vec{X}_4)\mapsto (\vec{X}_4,P_n\vec{X}_1,\vec{X}_2,P_n\vec{X}_3)\, ,
\end{split}
\end{equation}
the action on the $\psi_i$ variables being the natural geometric one. The action of the other reflection follows from $\sigma_y= r^2\sigma_x$. 

In these variables, up to a constant, we have $\widehat{T}_n=e^{-S_n(\psi, X)}$ where $S_n$ is a quadratic action which can be written in the form:
\begin{equation}\label{eq:Sthatn}
    \begin{split}
        S_n(\psi, X)&= \beta_n(1+c_n)\left[(\psi_1-\psi_3)^2+(\psi_2-\psi_4)^2\right] + \beta_n(\psi_1-\psi_2+\psi_3-\psi_4)^2\\ &+i\left[\vec{\mu}_n\cdot (\vec{X}_1-\vec{X}_3)\right](\psi_2-\psi_4)-i\left[\vec{\mu}_n\cdot (\vec{X}_2-\vec{X}_4)\right](\psi_1-\psi_3)\\ &+ i \left[
        \vec{\nu}_n\cdot(\vec{X}_1-\vec{X}_3+\vec{X}_2-\vec{X}_4)\right](\psi_1-\psi_2+\psi_3-\psi_4) + \Sigma_n(X)\, .
    \end{split}
\end{equation}
Here we parametrized the $\psi\psi$ terms with couplings $\beta_n$ and $c_n$, and $\psi X$ terms with two vectors of couplings $\vec{\mu}_n$ and $\vec{\nu}_n$ with $(2^{n}-1)$ components each. All the $XX$ terms are in $\Sigma_n(X)$. Eq.~\eqref{eq:SThatN2} is the $n=1$ case of this equation.

The $D_4$ symmetry, in particular the reflection $\sigma_x$, imposes $P_n\vec{\mu}_n= \vec{\mu}_n$ and $P_n\vec{\nu}_n=- \vec{\nu}_n$. For $n=1$, since $P_1=1$, we have $\nu_1=0$ and the $\nu$ coupling term drops out. This explains why there was no such term in \eqref{eq:SThatN2}. If we only impose $\sigma_x$ and $\sigma_y$ we would have the same structures with more independent coefficients. 

One may notice that \eqref{eq:Sthatn} is not actually the most general action compatible with $D_4$ symmetry, indeed there is a further coupling structure we can add
\begin{equation}
    i \vec{\alpha}_n\cdot (\vec{X}_1+\vec{X}_3)(\psi_1-\psi_3)+ i \vec{\alpha}_n\cdot (\vec{X}_2+\vec{X}_4)(\psi_2-\psi_4)\,, \qquad P_n \vec{\alpha}_n=-\vec{\alpha}_n\, . 
\end{equation}
However the explicit computation of the iterative step shows that it is consistent to set $\vec{\alpha}=0$, as it will not be generated. This can be traced back to the Gaussian structure of the elementary tensor and how it behaves under non-constant shifts of the angles.

The structure of $\psi\psi$ and $\psi X$ terms is almost (i.e.~up to the coupling $\vec{\alpha}$) entirely determined by the $D_4$ symmetry. It is important to notice that this coupling structure, in particular the fact that opposite side variables (e.g. $X_1$ and $X_3$) couple to either second derivatives (the combination $\psi_1-\psi_2+\psi_3-\psi_4)$ or to first derivatives with opposite signs, follows from symmetry. This structure is analogous to that in \eqref{eq:Sthatlinear} and implies that, in the partition function, the $X$ variables only couple to discretized second derivatives of the $\psi$'s. We do not even need the full $D_4$ group for this property to be true, the reflections across the $x$ and $y$ axes, $\sigma_x$ and $\sigma_y$, are already enough, together with shift symmetry. 

We call $[(\beta_n, c_n);\, (\vec{\mu}_n, \vec{\nu}_n);\, \Sigma_n(X)]$ the couplings of $\widehat{T}_n$. The next step is to compute the couplings of $\widehat{T}_n$ in terms of those of $\widehat{T}_{n-1}$. This is done by evaluating the integrals in Fig.~\ref{fig:iter}, see Appendix \ref{app:N2}. The answer turns out be instructive as it has the desired triangular pattern:
\begin{itemize}
    \item Couplings $\beta_n$ and $c_n$ depend only on $\beta_{n-1}$ and $c_{n-1}$ but not on the other couplings. Moreover this dependence is given by the same equation \eqref{eq:RGN2} which follows from Rule R, i.e.
    \begin{equation}\label{eq:betancn}
        \beta_n=\frac{4\beta_{n-1}(c_{n-1}+1)}{c_{n-1}+3}\, , \qquad c_n=\frac{c_{n-1}-1}{4}\, .
    \end{equation}
    Solving the recursion relation explicitly, we obtain, in terms of the initial $\beta, c$,
    \begin{equation}
    \beta_n= \frac{3}{2}\beta(1+c) \frac{1}{1+2^{-2n-1}(1+3c)}\, , \qquad c_n= -\frac{1}{3}+ \frac{1}{2^{2n}}\left(c+\frac{1}{3}\right)\, . 
\end{equation}
    \item Couplings $\vec{\mu}_n$ and $\vec{\nu}_n$ depend on $c_{n-1},\vec{\mu}_{n-1}$, $\vec{\nu}_{n-1}$ but not on the other couplings. Recalling how the $X$ variables of $\widehat{T}_n$ are constructed, Eq.~\eqref{eq:Xconstr}, we get
    \begin{equation}\label{eq:munnun}
    \begin{split}
        & \vec{\mu}_n= \left(\frac{1}{2}, \frac{1}{2}  \vec{\mu}_{n-1},\frac{1}{2}  \vec{\mu}_{n-1}\right)\\
        & \vec{\nu}_n= \left(0, \frac{\vec{\mu}_{n-1}+\vec{\nu}_{n-1}(c_{n-1}+1)}{c_{n-1}+3},\frac{-\vec{\mu}_{n-1}+\vec{\nu}_{n-1}(c_{n-1}+1)}{c_{n-1}+3}\right)\, .
    \end{split}
    \end{equation}
   We see that the only inhomogeneous nonzero term in the RHS is the $\mu$ coupling of the newborn $\rho_i$ variables, $1/2$. All other $\mu$ and $\nu$ couplings are generated from the previous step couplings multiplying them by factors $<1$. So, the coupling generated after $l$ steps will be $O(\kappa^l)$ with $\kappa<1$. After many steps, there will be a hierarchy of couplings, with the coupling of the newborn $\rho_i$ variables the largest, and an exponentially decreasing tail of other couplings
\item The part $\Sigma_n(X)$ depends on $\Sigma_{n-1}(X)$ as well as on all the other couplings of the tensor at the previous step. It can be computed explicitly but we will not need its expression. 
\end{itemize}

Let us now make contact with the general picture of Section \ref{sec:remarks-on-the-triangular-structure-of-the-exact-rg-map}. We can identify the infinite dimensional space of couplings $G$ with the space of tensors $\widehat{T}(\psi, X)= e^{-S_{\widehat{T}}(\psi, X)}$ where is $S_{\widehat{T}}(\psi, X)$ as in \eqref{eq:Sthatn} with any number of $X$ variables. On $G$ the map $\mathcal{R}_{\rm ex}$ acts by $\widehat{T}_n\mapsto \widehat{T}_{n+1}$ while the truncation $\mathcal{E}$ simply sets $X$ to zero. In this way the space of couplings $G_0$ is identified with the space of tensors $\widehat{T}(\psi, 0)$ and contains the couplings $(\beta, c)$, while $G_1$ contains the $\vec{\mu}$, $\vec{\nu}$ couplings as well as all the $XX$ couplings in $\Sigma(X)$. The Rule R map \eqref{eq:RGN2} acts on $G_0$ and implements $\mathcal{R}$ 
\begin{equation}
		\mathcal{R}:\,G_0\rightarrow G_0\, ,\quad
		(\beta, c)\mapsto \left(\frac{4\beta(c+1)}{c+3},\frac{c-1}{4}\right)\, .
\end{equation}
The result above shows that choosing $\chi$ as our $X$ variables the map $\mathcal{R}_{\rm ex}:\,G\rightarrow G$ acts on the couplings by 
\begin{equation}
\begin{split}
    \mathcal{R}_{\rm ex}:(\beta, c, \vec{\mu}, \vec{\nu}, \Sigma(X))\mapsto \left(\frac{4\beta(c+1)}{c+3},\frac{c-1}{4}, \vec{\mu}', \vec{\nu}', \Sigma'(X)\right)
\end{split}
\end{equation}
with $ \vec{\mu}', \vec{\nu}'$ as in \eqref{eq:munnun} and where $\Sigma(X)$ denotes all the couplings involving only $X$ variables. This immediately implies that the diagram \eqref{eq:diagramcomm} commutes exactly within the approximations that we made, i.e.~up to the exponentially small corrections that we neglected relaxing the constraint on the limited range of the angles. In words this means that Rule R is ideal in the sense that keeping the $X$ variables does not modify the renormalization of the $G_0$ couplings.

This result also explains the nice features of the RG map \eqref{eq:RGN2}. Using Rule R we are describing exactly the flow in $G_0$, i.e.~of $\beta$ and $c$, among the infinitely many generated by the exact iterating procedure. This means that, because of the triangular structure, the full fixed point equations restricted to $\beta$ and $c$ coincide precisely with those we studied in Section \ref{sec:ruleRN2}, and solving them is equivalent to solve the full, exact equations. This explains why we get the exact conformal dimensions for the two lightest (and $D_4$ invariant) operators namely the kinetic term $(\partial_x \phi)^2+ (\partial_y \phi)^2$ and the $4$-derivative\footnote{In principle there is another $4$-derivative operator $(\partial_x^2 \phi)^2+ (\partial_y^2 \phi)^2$, but this cannot be constructed with the $4$ angles $\phi_i$ of a single elementary tensor. Since $(\partial_x^2 \phi)^2+ (\partial_y^2 \phi)^2$ clearly has the same conformal dimension of $(\partial_x \partial_y \phi)^2$ the eigenvalue of the RG map would be the same also for a linear combination of the two.} one $(\partial_x \partial_y \phi)^2$.

\begin{remark}\label{rem:conv}
On can ask what will happen with the tensor after infinitely many steps, does it converge? We believe that the couplings of the tensor do converge. For example the coupling $\mu_n$ can be seen to converge, after reordering, to an infinite vector
\beq
(1/2,1/4,1/4,1/8,1/8,1/8,1/8,\ldots)\,.
\eeq
A more subtle question is whether the tensor itself converges in an appropriate norm. The norm which is appropriate is the Hilbert-Schmidt norm (with respect to the same Hilbert space structure on the tensor legs which is used to contract the tensors). We believe that the tensor itself will not converge in this norm, and that the limiting tensor is not Hilbert-Schmidt. This issue goes beyond the scope of this paper. We only note that it's closely related to the disentangling mentioned in Remark \ref{rem:disent}. See also \cite{EbelRychkov} for related work.
	\end{remark}

\section{Non-Abelian theory ($N \ge 3$)}\label{sec:non-abelian-theory-n-ge-3}

In this section we apply our Rule R to the non-Abelian case with $N>2$. Most of the computational details are collected in Appendix \ref{app:nonAb}. The full explicit results can also be found in the associated {\tt Mathematica} notebook. Our goal is to understand how well Rule R makes \eqref{eq:diagramcomm} commutative.

\subsection{General remarks}

For $N>2$ the theory is interacting and we can no longer drop the quartic couplings.  The elementary action in \eqref{eq:S} has quadratic couplings $B_{ij}= B_{ji}$ and quartic ones $\lambda_{ijkl}=\lambda_{jikl}=\lambda_{ijlk}= \lambda_{klij}$. The coarse-grained tensor $T= e^{-S_{T}}$ defined in \eqref{eq:TCG} has the form 
\begin{equation}
   S_T(\bn)=\beta \sum_{r,s}\Bt_{rs}\theta_{rs}+\beta \sum_{r,s,t,u}\lt_{rstu}\theta_{rs}\theta_{tu}+ O(\beta^{-2})\, , 
\end{equation}
where the couplings $\Bt_{rs}$ and $\lt_{rstu}$ are determined by the $B, \lambda$ of the elementary tensor. (Here we use conventions from App.~\ref{app:CG} for index labeling; $r,s,t,u$ label external indices.) To compute their expression explicitly one has to introduce coordinates for the internal and external vectors $\bn$ and take into account the factors coming from the measures $d\mu(\bn)$ of the internal ones. To the order needed the computation can be reduced to computing expectation values in a Gaussian measure determined by $B, \lambda$ and the particular contraction structure (which could be more general than the $2\times 2$ one assumed in this work). We give all the details and the results in Appendix \ref{app:CG}. The Fourier transformed tensor $\widehat{T}(\bpsi, \bchi)= e^{-S_{\widehat{T}}}$ can be computed in a similar way. We have  
\begin{equation}
    S_{\widehat{T}}(\bpsi, \bchi)= \beta \sum_{rs}\widehat{B}_{rs}\Theta_{rs} + \beta \sum_{rstu}\widehat{\lambda}_{rstu}\Theta_{rs}\Theta_{tu}\, ,
\end{equation}
with the notation
\begin{equation}
    \Theta_{ij}= \arccos(\bpsi_i\cdot \bpsi_j)^2 \,, \quad \Theta_{i+4, j}=\Theta_{j, i+4}=-2\bchi_i\cdot \bpsi_j\, , \quad \Theta_{i+4, j+4}=-2\bchi_i\cdot \bchi_j\, , 
\end{equation}
so that $\Theta_{i,i}=\Theta_{i,i+4}=\Theta_{i+4,i}=0$. The couplings $\widehat{B}$ and $\widehat{\lambda}$ are computed in terms of $\Bt$ and $\lt$. To do so we change variables using \eqref{eq:changevar} and introduce coordinates for all $\bpsi, \bd$ and $\bchi$ variables, then the computation boils down again (to the order needed) to expectation values in a Gaussian measure determined by $\Bt$ and $\lt$. The computation and its results are reported in Appendix \ref{app:FT}. Neither the computation of the CG tensor or the Fourier transformed one relies on the $D_4$ symmetry. The explicit formulas in the Appendix are \eqref{eq:BtAppB}, \eqref{eq:ltAppB} and \eqref{eq:Blambda}, \eqref{eq:hatlambda} and they reproduce the results of the Abelian case. An interesting structure of the results is that, at the order we are working, the quadratic couplings only generate a particular type of quartic ones. More precisely if we set $\lambda=0$ in the elementary tensor both $S_{T}$ and $S_{\widehat{T}}$ have quartic terms with the property of vanishing on configurations where all the external variables lie in the same $2$-dimensional plane (e.g. in the CG tensor these ``planar configurations'' correspond to taking all the vectors $\bn_{r}$ on the a great circle $S^{1}\subset S^{N-1}$). This can be argued to be a consequence of the fact that at $N=2$ no quartic coupling is generated (but also the way that $N$ enters explicitly in the computation is important, see Appendix \ref{app:nonAb} for more details). As a consequence it would be consistent restrict the quartic couplings of the elementary tensor to only those that vanish on planar configurations. This will play a role below.

\subsection{RG map with Rule R}

We now apply our Rule R to compute the RG map at leading order in the low temperature expansion and comment on the result. In this computation we will restrict to $D_4$ invariant tensors. The elementary tensor \eqref{eq:S} has $2$ quadratic couplings chosen as $B_{i,i+1}=1/2$, $B_{i,i+2}=c/2$ and $6$ quartic ones that parametrize $\lambda_{ijkl}$ as
\begin{equation}
\begin{split}
       &\lambda_{i,i+1,i,i+1}=\frac{h_1}{4},\qquad
 \lambda_{i,i+1,i+1,i+2}=\frac{h_2}{8},\qquad
 \lambda_{i,i+1,i+2,i+3}=\frac{h_3}{8},\\
&\lambda_{i,i+2,i,i+2}=\frac{h_4}{4},\qquad
 \lambda_{1324}=\frac{h_5}{8},\qquad
 \lambda_{i,i+1,j,j+2}=\frac{h_6}{8}\quad(\text{all } i,j)\, .
\end{split}
\end{equation}
(other components of $\lambda_{ijkl}$ are obtained by symmetry under the interchanges of $ij$, $kl$ and $ij$ with $kl$).
Let us also note that, in terms of $h_1,\dots ,h_6$, the couplings that correspond to combinations that vanish on planar configurations are
\begin{equation}\label{eq:planarq}
    (h_1,\ldots ,h_6)= t_1(-2,2,0,-2,0,2)+ t_2(-1,2,-2,0,4,0)\, ,
\end{equation} 
for any $t_1$ and $t_2$. As we said, at the order we are working, we can consistently restrict to only the $t_1$ and $t_2$ couplings, not all $(h_1,\ldots ,h_6)$ are necessary. On the couplings $\Bt$ and $\lt$ of the CG tensor the $D_4$ symmetry imposes
\begin{equation}
    \Bt_{rs}=\Bt_{r+2,s+2}= \Bt_{9-r,9-s}\, ,\quad \lt_{rstu}= \lt_{r+2,s+2,t+2, u+2}= \lt_{9-r,9-s,9-s,9-u}\, , 
\end{equation}
which, together with the symmetry properties $\Bt_{rs}=\Bt_{sr}$, $\lt_{rstu}=\lt_{srtu}=\lt_{rsut}=\lt_{turs}$, leave $6$ independent components in $\Bt$ and $65$ in $\lt$ (which become $32$ if we restrict to quartic couplings that vanish on planar configurations). The same counting applies to the couplings $\widehat{B}$ and $\widehat{\lambda}$ of the Fourier transformed tensor. 

We now apply Rule R, that is set $\bchi$ to zero and focus on the purely $\bpsi$ part. A the quadratic level it has only two independent components, which can be taken to be $\widehat{B}_{12}$ and $\widehat{B}_{13}$.

Comparing with the elementary tensor the renormalized couplings are 
\begin{equation}
    \beta'=2 \beta \widehat{B}_{12}\, , \qquad c'= \frac{\widehat{B}_{13}}{\widehat{B}_{12}}\, ,
\end{equation}
while the renormalized quartics are given by
\begin{equation}
\begin{split}
       &\widehat{\lambda}_{i,i+1,i,i+1}=\frac{h'_1}{4},\qquad
 \widehat{\lambda}_{i,i+1,i+1,i+2}=\frac{h'_2}{8},\qquad
 \widehat{\lambda}_{i,i+1,i+2,i+3}=\frac{h'_3}{8},\\
&\widehat{\lambda}_{i,i+2,i,i+2}=\frac{h'_4}{4},\qquad
 \widehat{\lambda}_{1324}=\frac{h'_5}{8},\qquad
 \widehat{\lambda}_{i,i+1,j,j+2}=\frac{h'_6}{8}\quad(\text{all } i,j)\, .
\end{split}
\end{equation}
The renormalized quadratic couplings are, explicitly,
\begin{equation}
    \begin{split}
        \beta'&=\frac{4\beta (c+1)}{c+3}
+\frac{1}{12(c+1)(c+3)^3}
\Biggl\{
(2-N)\bigl(c^4+14c^3+57c^2+85c+47\bigr)
\\
&\qquad
+3(N+1)\Bigl[
  \bigl(c^4+11c^3+33c^2+51c+32\bigr)
  (2h_1+2h_2+h_3)
\\
&\hspace{7em}
  +4(3c+7)(2h_4+h_5+2h_6)
  +16(h_2-h_6)
\Bigr]
\\
&\qquad
+12\bigl(3c^3+15c^2+35c+35\bigr)
   \bigl[(N-1)h_6-h_2-h_3\bigr]
+72(c+3)(h_3-h_5)
\Biggr\}\, , \\ & c'= \frac{c-1}{4}
+ \frac{1}{384\,\beta(1+c)^2(3+c)}
\Bigl\{
    (N-2)(22+32c+13c^2-2c^3-c^4)
\\
&\quad - 12(1+N)(-4+12c+21c^2+10c^3+c^4)\,h_1
\\
&\quad - 12\bigl[6+20c+15c^2+6c^3+c^4
                 +N(4+12c+21c^2+10c^3+c^4)\bigr]\,h_2
\\
&\quad - 6\bigl[-12-12c-3c^2+2c^3+c^4
                +N(-4+12c+21c^2+10c^3+c^4)\bigr]\,h_3
\\
&\quad + 24(1+c)(7+3c)(1+N)\,h_4
\\
&\quad + 12\bigl[1-10c-3c^2+N(7+10c+3c^2)\bigr]\,h_5
\\
&\quad + 48\bigl[5+3c+3c^2+c^3+N(6+7c-c^3)\bigr]\,h_6
\Bigr\}.
    \end{split}
\end{equation}
See the associated {\tt Mathematica} notebook for the explicit expression of $(h_1', \ldots ,h_6')$. 

The RG equations simplify considerably if we start with an elementary tensor with quartics given in terms of $t_1$ and $t_2$ as in \eqref{eq:planarq}. As mentioned we can consistently restrict to such couplings. Introducing also the effective inverse temperature $\beta_{\rm eff}= \beta(1+c)$ and the coupling $g= c/(c-1)$, the RG equations in the reduced space of couplings $(\beta_{\rm eff},g,t_1,t_2)$ have the form:
\begin{equation}
    \begin{split}
    	\beta_{\rm eff}'
    	&= \beta_{\rm eff}
    	+ \frac{N-2}{96(1-g)(3-2g)}
    	\Bigl[24(-1+24t_{1}+14t_{2}) \\
    	&\qquad {}+ g(34-1296t_{1}-864t_{2})
    	+ g^{2}(-17+912t_{1}+720t_{2})- 4g^{3}(-1+48t_{1}+48t_{2})\Bigr], \\[4pt]
    	g'
    	&= \frac{2}{3-2g}-1
    	+ \frac{N-2}{24\beta_{\rm eff}(3-2g)^{3}}
    	\Bigl[2(11+24t_{1}+72t_{2}) \\
    	&\qquad {}- g(56+96t_{2})
    	+ g^{2}(49-432t_{1}-432t_{2})- 4g^{3}\bigl(5-g+48(g-3)(t_{1}+t_{2})\bigr)\Bigr],
    	\\
        t_{1}'
&= \frac{1}{96(2g-3)}
   \Bigl[6-72t_{1}-48t_{2}
         + g\bigl(g-7+48(2-g)(t_{1}+t_{2})\bigr)\Bigr], \\[4pt]
t_{2}'
&= \frac{1}{768(g-1)(2g-3)}
   \Bigl[33-144t_{1}+48t_{2}
         + g(-91+336t_{1}+144t_{2}) \\
&\qquad {}+ 4g^{2}\bigl(14-g+48(g-2)(t_{1}+t_{2})\bigr)\Bigr],
    \end{split}
\end{equation}
For $N=2$, the first two equations reduce to the results of the previous section (while as mentioned the couplings $t_1,t_2$ multiply the terms which are identically zero for planar configurations, hence always for $N=2$). 

\begin{figure}[t]
  \centering
  \begin{tikzpicture}[
    x=.94cm, y=.89cm,
    >=Stealth,
    rg arrow/.style={
      postaction={decorate},
      decoration={
        markings,
        mark=at position #1 with {\arrow{Stealth}}
      }
    },
    trajectory/.style={
      draw=teal!65!black,
      line width=.9pt,
      dash pattern=on 3.2pt off 2pt
    },
    attracting/.style={
      draw=blue!43!black,
      line width=1.65pt
    },
    declare function={rgcurve(\x)=1.65+2.6/\x;}
  ]

    \draw[->] (0,0) -- (10.95,0) node[right] {$\beta_{\rm eff}$};
    \draw[->] (0,0) -- (0,5.55);
    \node[] at (-1.4,5) {$(g,h_1,\ldots,h_6)$};

    \foreach \initial/\joinat/\offset in {
      10.3/6.4/2.45,
       7.9/4.2/2.80,
       9.5/5.6/-1.45,
       6.7/3.2/-1.54
    }{
      \draw[trajectory,rg arrow=.40]
        plot[domain=\initial:\joinat,samples=60,variable=\x]
        (\x,{rgcurve(\x)
             +(\offset)*((\x-\joinat)/(\initial-\joinat))^2});
    }

    \draw[attracting,rg arrow=.55]
      plot[domain=10.6:1.05,samples=100,variable=\x]
      (\x,{rgcurve(\x)});

    \draw[attracting] (.65,-.70) -- (1.45,-.70);
    \node[anchor=west] at (1.55,-.70) {Attracting RG curve};

    \draw[trajectory] (5.70,-.70) -- (6.50,-.70);
    \node[anchor=west] at (6.60,-.70) {RG trajectories};
  \end{tikzpicture}
  \caption{Schematic RG flow for $N>2$ and $\beta_{\rm eff}\gg 1$.
    The vertical axis collectively represents the other couplings.
    Nearby trajectories approach the solid curve, corresponding to the functions $g(\beta_{\rm eff})), t_1(\beta_{\rm eff}), t_2(\beta_{\rm eff})$ and follow it toward
    smaller $\beta_{\rm eff}$.}
  \label{fig:rg-flow}
\end{figure}
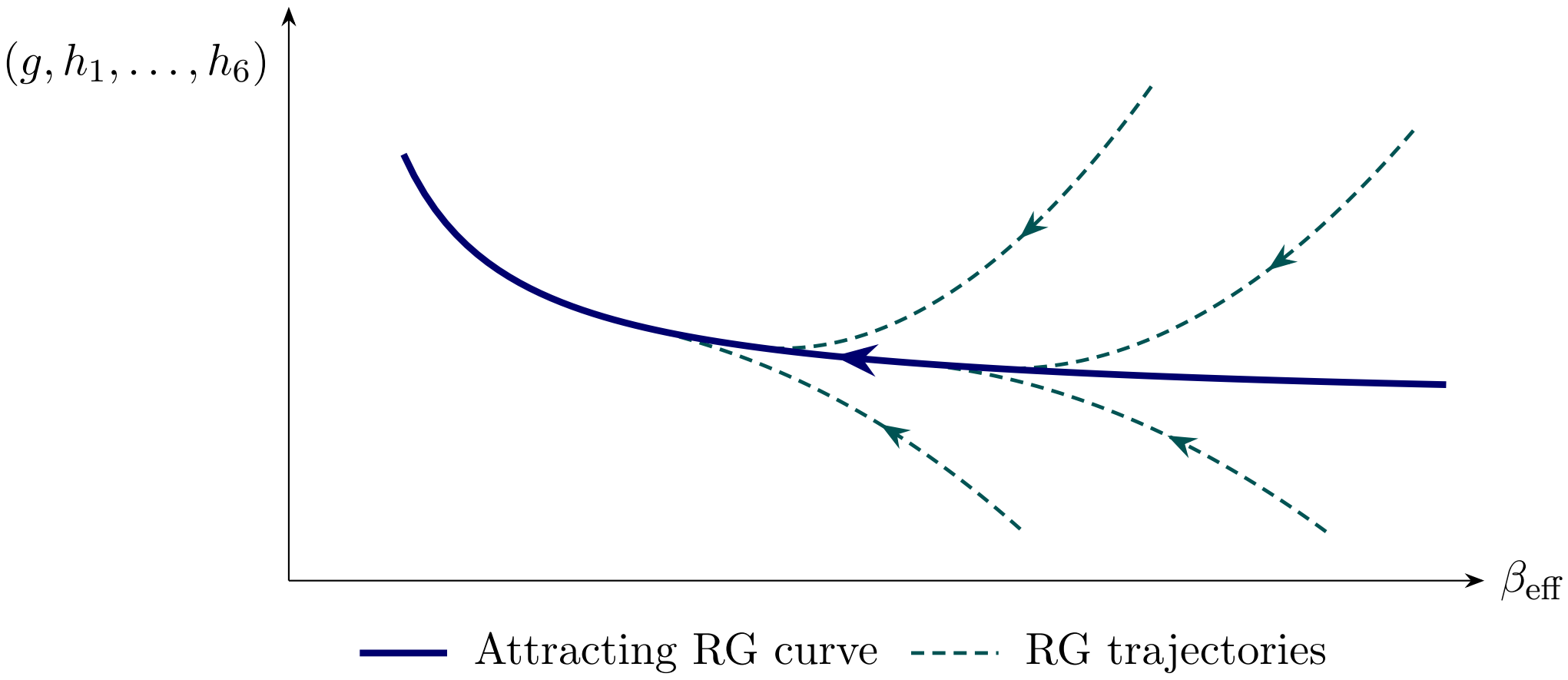

Now let us discuss the geometry of this flow. In the limit of many RG steps we expect that starting from any point in the space $(\beta_{\rm eff}, g, t_1, t_2)$ the flows converges to a curve $(\beta_{\rm eff}, g(\beta_{\rm eff})), t_1(\beta_{\rm eff}), t_2(\beta_{\rm eff}))$, see Fig.~\ref{fig:rg-flow}. The functions $g(\beta_{\rm eff}), t_1(\beta_{\rm eff})$ and $t_2(\beta_{\rm eff})$ are determined solving 
\begin{equation}
    g'(\beta_{\rm eff})= g(\beta'_{\rm eff})\, , t_1'(\beta_{\rm eff})=t_1(\beta'_{\rm eff})\, , t_2'(\beta_{\rm eff})= t_2(\beta'_{\rm eff})
\end{equation}
and to the order we are working these functions are, explicitly,
\begin{equation}
\begin{split}
    &g(\beta_{\rm eff})= -\frac{1}{2}+ \frac{N-2}{\beta_{\rm eff}}\frac{173}{2880}+ O(\beta_{\text{eff}}^{-2}) \, , \\ & t_1(\beta_{\rm eff})= -\frac{7}{240}+ O(\beta_{\text{eff}}^{-1}),\quad t_2(\beta_{\rm eff})= \frac{1}{45}+ O(\beta_{\text{eff}}^{-1})\, .
\end{split}
\end{equation}
Let us point out that, even if we do not impose the restriction \eqref{eq:planarq} on the elementary tensor we find that it is imposed automatically on the RG trajectory, i.e.~ the $h$ couplings are attracted to the curve
\begin{equation}
     (h_1(\beta_{\rm eff}),..,h_6(\beta_{\rm eff}))= t_{1}(\beta_{\rm eff})(-2,2,0,-2,0,2)+t_{2}(\beta_{\rm eff})(-1,2,-2,0,4,0)\, .
\end{equation}
(In particular this implies that even if we were to include quartic couplings for the $N=2$ theory, these would be set to zero at the fixed point.)
On this RG trajectory the evolution of $\beta_{\rm eff}$ is 
\begin{equation}\label{eq:bflow}
    \beta_{\rm eff}'= \beta_{\rm eff} - \Delta \beta_{\rm eff},\quad\Delta \beta_{\rm eff}= \frac{7}{60}(N-2)\approx 0.1167(N-2)\, .
\end{equation}

This equation is our main result. We see that our Rule R predicts that the effective temperature grows for $N>2$ at every RG step by $O(1)$, matching qualitatively the known asymptotically free behavior.

Let us do the quantitative comparison. We match our tensor network partition function representation with the continuum action 
\begin{equation}
    S_{\rm NLSM}= \frac{1}{2f}\int d^2x\, \partial_{\mu}\bn\cdot \partial^{\mu}\bn\,.
\end{equation}
Let $a$ be the lattice spacing (the distance between the opposite legs of the elementary tensor). We have, for a smoothly varying field:
\begin{equation}
	\begin{split}
		&\theta_{12}+ \theta_{23}+ \theta_{34}+\theta_{41}= a^2 \partial_{\mu}\bn\cdot \partial^{\mu}\bn+ O(a^4)\\ & \theta_{13}+\theta_{24}= a^2 \partial_{\mu}\bn\cdot \partial^{\mu}\bn+ O(a^4)\, .
	\end{split}
\end{equation} 
Therefore, the matching corresponds to
\begin{equation}
	\beta_{\rm eff}=\beta(1+c)=\frac{1}{2f}\,.
\end{equation}
The one-loop RG evolution of the coupling $f$ is \cite{Polyakov:1975rr}
\begin{equation}
    \frac{1}{f(\Lambda')}= \frac{1}{f(\Lambda)}- \frac{N-2}{2\pi}\log\left(\frac{\Lambda}{\Lambda'}\right)\, ,
\end{equation}
which predicts for the change of RG scale by factor 2
\beq
(\Delta \beta_{\rm eff})_{\rm exact}= \frac{N-2}{4\pi}\log(2)\approx 0.0551(N-2)
\eeq
In comparison, our result \eqref{eq:bflow} predicts a shift which is about factor 2 larger. The origin for this discrepancy and possible ways to resolve it will be discussed below.

Linearizing around the RG trajectory we can compute anomalous dimensions and establish that the curve $(\beta_{\rm eff}, g(\beta_{\rm eff})), t_1(\beta_{\rm eff}), t_2(\beta_{\rm eff}))$ is attractive. There is one anomalous dimension for each of the couplings $g$ and $h_1,\ldots ,h_6$, at $O(1)$ we find only integer dimensions: there are three operators of dimension $4$, two of dimension $6$ and one of dimension $8$. The degeneracies at $O(1)$ are lifted by the $O(\beta^{-1})$ corrections and we find
\begin{equation}
\begin{split}
    &\Delta_1= 4+ \frac{N-2}{\beta_{\rm eff}}\frac{167+2\sqrt{5199}}{5760\ln 2}\, , \quad \Delta_2= 4+\frac{N-2}{\beta_{\rm eff}}\frac{167-2\sqrt{5199}}{5760\ln 2}\, ,\\ & \Delta_3=\Delta_4= 4+ \frac{N-2}{\beta_{\rm eff}}\frac{173}{5760\ln 2}\, , \quad \Delta_5= 6- \frac{N-2}{\beta_{\rm eff}}\frac{581}{5760\ln 2}\, ,\\ & \Delta_6= 6 - \frac{N-2}{\beta_{\rm eff}}\frac{173}{5760\ln 2}\, , \quad \Delta_7= 8-\frac{N-2}{\beta_{\rm eff}}\frac{519}{5760\ln 2}\, .
\end{split}
\end{equation}
The numerical coefficients of the $O(\beta^{-1})$ corrections are on the same footing as the $7/60$ discussed above and are not expected to match exact anomalous dimensions at this order. It is clear that for $\beta_{\rm eff}$ large enough all the dimensions are larger than $2$ and the RG is attracted to the curve parametrized by effective inverse temperature.

\subsection{Discussion of the discrepancy}\label{sec:nonAbdisc}

Let us analyze the commutativity of \eqref{eq:diagramcomm} in more detail and identify what terms Rule R misses. The computation to perform starts with $\mathbb{A}=\widehat{T}(\bpsi, \bchi)$, with a single copy of the $\bchi$ variables, and amounts to compare the outcome of the two paths in the diagram \eqref{eq:diagramcomm}, due to the discrepancies at $O(\beta^{-1})$ the two outcomes will be different:
\begin{equation}
	\begin{tikzpicture}[>=stealth, baseline={([yshift=-0.5ex]current bounding box.center)}]
		\node (C1) at (0,1.6) {$\mathbb{A}=e^{-S_{\mathbb{A}} (\bpsi, \bchi)}$};
		\node (C2) at (7,1.6) {$\mathbb{A}'=e^{-S'_{\mathbb{A}} (\bpsi, X)}$};
		\node (D1) at (0,0) {$A= e^{- S_A (\bpsi)}$};
		\node (Dex) at (7,0) {$e^{- S'_{\mathbb{A}} (\bpsi,0)}$};
        \node[anchor=east] (neq) at ([xshift=2pt, yshift=-2pt]Dex.west) {$\,$};
		\node[anchor=east] (D2)  at ([xshift=2pt]neq.west) {$A'= e^{- S'_{A} (\bpsi)}\neq$};
		\draw[->,thick] (C1) -- node[above]{$\mathcal{R}_{\rm ex}$} (C2);
		\draw[->,thick] (D1) -- node[above]{$\mathcal{R}$} (D2);
		\draw[->,thick] (C1) -- node[left]{$\bchi=0$} (D1);
		\draw[->,thick] (C2) -- node[right]{$X=0$} (Dex);
	\end{tikzpicture}
\end{equation}
where $X$ contains three copies of the $\bchi$ variables, $\mathcal{R}$ is the Rule R map and $\mathcal{R}_{\rm ex}$ contracts four copies of $\widehat{T}$ and applies the Fourier transform in the usual way. The exact computation is described by the integral
\begin{equation}
e^{-S'_{\mathbb{A}}(\bpsi, 0)} \;=\; \int \left[\prod_{i}d^{N-1}\bd_i\, J(\bd_i)^{1/2}\right]\scalebox{0.75}
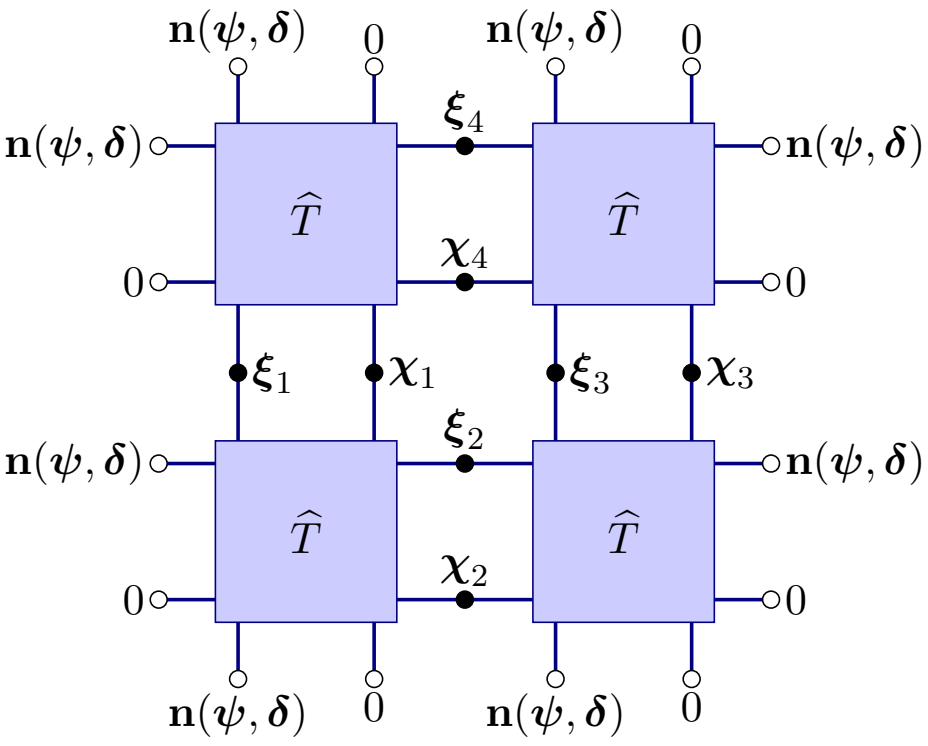
{%
\begin{tikzpicture}[
    scale=0.5, baseline={([yshift=-.5ex]current bounding box.center)},
    site/.style={circle,draw=black,fill=white,inner sep=1.5pt},
    isite/.style={circle,draw=black,fill=black,inner sep=1.5pt},
    leg/.style={blue!50!black,line width=0.9pt},
    box/.style={draw=blue!50!black,fill=blue!20}
  ]
  \foreach \y in {4.0,-1.6} \draw[leg] (-5.4,\y) -- (5.4,\y);   
  \foreach \y in {1.6,-4.0} \draw[leg] (-5.4,\y) -- (5.4,\y);   
  \foreach \x in {-4.0,1.6} \draw[leg] (\x,-5.4) -- (\x,5.4);   
  \foreach \x in {-1.6,4.0} \draw[leg] (\x,-5.4) -- (\x,5.4);   
  \foreach \cx/\cy in {-2.8/2.8, 2.8/2.8, -2.8/-2.8, 2.8/-2.8} {
    \draw[box] (\cx-1.6,\cy-1.6) rectangle (\cx+1.6,\cy+1.6);
    \node at (\cx,\cy) {$\widehat{T}$};
  }
  \node[isite,label={[inner sep=1pt]above:$\boldsymbol{\xi}_4$}] at (0, 4.0) {};  
  \node[isite,label={[inner sep=1pt]above:$\bchi_4$}]            at (0, 1.6) {};  
  \node[isite,label={[inner sep=1pt]above:$\boldsymbol{\xi}_2$}] at (0,-1.6) {};  
  \node[isite,label={[inner sep=1pt]above:$\bchi_2$}]            at (0,-4.0) {};  
  \node[isite,label={[inner sep=1pt]right:$\boldsymbol{\xi}_1$}] at (-4.0,0) {};  
  \node[isite,label={[inner sep=1pt]right:$\bchi_1$}]            at (-1.6,0) {};  
  \node[isite,label={[inner sep=1pt]right:$\boldsymbol{\xi}_3$}] at ( 1.6,0) {};  
  \node[isite,label={[inner sep=1pt]right:$\bchi_3$}]            at ( 4.0,0) {};  
  \node[site,label={[inner sep=1pt]left:$\bn(\bpsi,\bd)$}]  at (-5.4, 4.0) {};
  \node[site,label={[inner sep=1pt]left:$0$}]               at (-5.4, 1.6) {};
  \node[site,label={[inner sep=1pt]left:$\bn(\bpsi,\bd)$}]  at (-5.4,-1.6) {};
  \node[site,label={[inner sep=1pt]left:$0$}]               at (-5.4,-4.0) {};
  \node[site,label={[inner sep=1pt]below:$\bn(\bpsi,\bd)$}] at (-4.0,-5.4) {};
  \node[site,label={[inner sep=1pt]below:$0$}]              at (-1.6,-5.4) {};
  \node[site,label={[inner sep=1pt]below:$\bn(\bpsi,\bd)$}] at ( 1.6,-5.4) {};
  \node[site,label={[inner sep=1pt]below:$0$}]              at ( 4.0,-5.4) {};
  \node[site,label={[inner sep=1pt]right:$\bn(\bpsi,\bd)$}] at ( 5.4, 4.0) {};
  \node[site,label={[inner sep=1pt]right:$0$}]              at ( 5.4, 1.6) {};
  \node[site,label={[inner sep=1pt]right:$\bn(\bpsi,\bd)$}] at ( 5.4,-1.6) {};
  \node[site,label={[inner sep=1pt]right:$0$}]              at ( 5.4,-4.0) {};
  \node[site,label={[inner sep=1pt]above:$\bn(\bpsi,\bd)$}] at (-4.0, 5.4) {};
  \node[site,label={[inner sep=1pt]above:$0$}]              at (-1.6, 5.4) {};
  \node[site,label={[inner sep=1pt]above:$\bn(\bpsi,\bd)$}] at ( 1.6, 5.4) {};
  \node[site,label={[inner sep=1pt]above:$0$}]              at ( 4.0, 5.4) {};
\end{tikzpicture}}\, ,
\end{equation}
while the other path of the diagram computes
\begin{equation}
e^{-S_{A}'(\bpsi)} \;=\; \int \left[\prod_{i}d^{N-1}\bd_i\, J(\bd_i)^{1/2}\right]\scalebox{0.75}
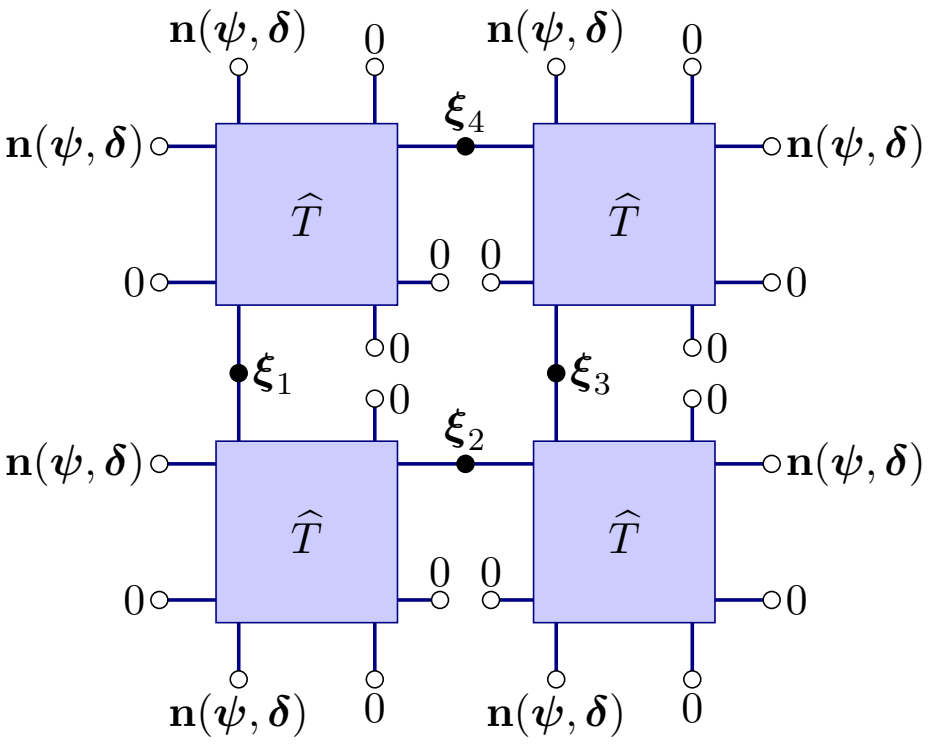
{%
\begin{tikzpicture}[
    scale=0.5, baseline={([yshift=-.5ex]current bounding box.center)},
    site/.style={circle,draw=black,fill=white,inner sep=1.5pt},
    isite/.style={circle,draw=black,fill=black,inner sep=1.5pt},
    leg/.style={blue!50!black,line width=0.9pt},
    box/.style={draw=blue!50!black,fill=blue!20}
  ]
  \foreach \y in {4.0,-1.6} \draw[leg] (-5.4,\y) -- (5.4,\y);   
  \foreach \x in {-4.0,1.6} \draw[leg] (\x,-5.4) -- (\x,5.4);   
  \foreach \y in {1.6,-4.0} {
    \draw[leg] (-5.4,\y) -- (-0.45,\y);
    \draw[leg] ( 0.45,\y) -- ( 5.4,\y);
  }
  \foreach \x in {-1.6,4.0} {
    \draw[leg] (\x,-5.4) -- (\x,-0.45);
    \draw[leg] (\x, 0.45) -- (\x, 5.4);
  }
  \foreach \cx/\cy in {-2.8/2.8, 2.8/2.8, -2.8/-2.8, 2.8/-2.8} {
    \draw[box] (\cx-1.6,\cy-1.6) rectangle (\cx+1.6,\cy+1.6);
    \node at (\cx,\cy) {$\widehat{T}$};
  }
  \node[isite,label={[inner sep=1pt]above:$\boldsymbol{\xi}_4$}] at (0, 4.0) {};  
  \node[isite,label={[inner sep=1pt]above:$\boldsymbol{\xi}_2$}] at (0,-1.6) {};  
  \node[isite,label={[inner sep=1pt]right:$\boldsymbol{\xi}_1$}] at (-4.0,0) {};  
  \node[isite,label={[inner sep=1pt]right:$\boldsymbol{\xi}_3$}] at ( 1.6,0) {};  
  \foreach \y in {1.6,-4.0} {
    \node[site,label={[inner sep=1pt]above:$0$}] at (-0.45,\y) {};
    \node[site,label={[inner sep=1pt]above:$0$}] at ( 0.45,\y) {};
  }
  \foreach \x in {-1.6,4.0} {
    \node[site,label={[inner sep=1pt]right:$0$}] at (\x, 0.45) {};
    \node[site,label={[inner sep=1pt]right:$0$}] at (\x,-0.45) {};
  }
  \node[site,label={[inner sep=1pt]left:$\bn(\bpsi,\bd)$}]  at (-5.4, 4.0) {};
  \node[site,label={[inner sep=1pt]left:$0$}]               at (-5.4, 1.6) {};
  \node[site,label={[inner sep=1pt]left:$\bn(\bpsi,\bd)$}]  at (-5.4,-1.6) {};
  \node[site,label={[inner sep=1pt]left:$0$}]               at (-5.4,-4.0) {};
  \node[site,label={[inner sep=1pt]below:$\bn(\bpsi,\bd)$}] at (-4.0,-5.4) {};
  \node[site,label={[inner sep=1pt]below:$0$}]              at (-1.6,-5.4) {};
  \node[site,label={[inner sep=1pt]below:$\bn(\bpsi,\bd)$}] at ( 1.6,-5.4) {};
  \node[site,label={[inner sep=1pt]below:$0$}]              at ( 4.0,-5.4) {};
  \node[site,label={[inner sep=1pt]right:$\bn(\bpsi,\bd)$}] at ( 5.4, 4.0) {};
  \node[site,label={[inner sep=1pt]right:$0$}]              at ( 5.4, 1.6) {};
  \node[site,label={[inner sep=1pt]right:$\bn(\bpsi,\bd)$}] at ( 5.4,-1.6) {};
  \node[site,label={[inner sep=1pt]right:$0$}]              at ( 5.4,-4.0) {};
  \node[site,label={[inner sep=1pt]above:$\bn(\bpsi,\bd)$}] at (-4.0, 5.4) {};
  \node[site,label={[inner sep=1pt]above:$0$}]              at (-1.6, 5.4) {};
  \node[site,label={[inner sep=1pt]above:$\bn(\bpsi,\bd)$}] at ( 1.6, 5.4) {};
  \node[site,label={[inner sep=1pt]above:$0$}]              at ( 4.0, 5.4) {};
\end{tikzpicture}}\, .
\end{equation}
The reason of the discrepancy can be understood without performing the explicit computation. The difference between the two paths is that along the $\mathcal{R}_{\rm ex}$ arrow we integrate over both the kept $\bchi$ variables and the variables that are already in Rule R (i.e. the differences $\bd$ and the internal vectors $\mathbf{\xi}$). Therefore the discrepancy between the two integrals can be traced to what the integral over $\bchi$ does to the product of four $\widehat{T}$'s. The integrand, factoring out all terms that do not depend on $\bchi_i$, has the form of a Gaussian with an $O(1)$ exponent (in the typical region) times a polynomial whose non-constant terms are both quadratic and quartic and are $O(\beta^{-1})$. To the order needed the integral can be solved writing $\bchi= \bar \bchi+ \widehat{\bchi}$ with $\bar \bchi(\bpsi,\bd, \mathbf{\xi})$ the saddle point of the $O(1)$ exponent. Because of the symmetry argument presented in Section \ref{sec:prescription} we know that in the $O(1)$ exponent the contracted $\bchi$ variables couple to certain combinations (i.e. discretized second derivatives) of the other variables, so $\bar \bchi$ is linear in these combinations. The integral over $\widehat{\bchi}$ is done by Wick contractions (with a covariance determined by the $O(1)$ exponent), and the result of the integral over $\bchi$ has a form similar to the integrand, namely a Gaussian with $O(1)$ exponent, let's call it $E$, times a polynomial with non-constant terms of $O(\beta^{-1})$ denoted $P$. $E$ is just the exponent of the integrand evaluated at $\bar \bchi$, so it depends on the remaining variables only via second derivatives, while $P$ comes from both using Wick contractions and evaluating at $\bar \bchi$. Both $E$ and $P$ depend on $\bpsi,\bd$ and $\mathbf{\xi}$ and the result has to be integrated in $\mathbf{\xi},\bd$. At this point the integrand for the exact contraction has the form 
\begin{equation}
    e^{-E_0(\bpsi, \bd, \mathbf{\xi}) - E(\bpsi, \bd, \mathbf{\xi})}(1- P_0(\bpsi, \bd, \mathbf{\xi})-P(\bpsi, \bd, \mathbf{\xi}))
\end{equation}
where $E_0\sim O(1)$ and $P_0\sim O(\beta^{-1})$ give the integrand for Rule R. To do these integrals we proceed as follows: we shift the integration variables by the saddle point of $E_0$ which gives $ \bar{\mathbf{\xi}},\bar\bd$. This is equivalent to shifting by the full saddle point of $E_0+E$ because of 1) the symmetry argument of Section \ref{sec:prescription} which implies that $E= E(\bar \bchi)$ depends on $\bpsi,\bd,\mathbf{\xi}$ via discretized second derivatives 2) the saddle point configuration $\bar{\mathbf{\xi}},\bar\bd$ has, roughly speaking, vanishing second derivatives hence $\bar \bchi$ evaluated at the saddle $\bar{\mathbf{\xi}},\bar\bd$ vanishes. Then $E( \bpsi, \bar \bd, \bar{\mathbf{\xi}})=0$ and, since $E$ is quadratic in $\bar \bchi$ also the gradient of $E$ vanishes at the same configuration. Another way to think about this is that, at $O(1)$, the computation is analogous to the $N-1$ copies of the $N=2$ one and we established this vanishing explicitly for this case in Appendix \ref{app:N2}. The fact that $\bar \bchi(\bar \bd, \bar{\mathbf{\xi}})=0$ also implies that the difference between the two computations at $O(\beta^{-1})$ is only \emph{quadratic} in the $\bpsi$. Indeed the quartic terms in the difference $P-P_0$ all contain at least one $\bar \bchi$, and since quartic terms in $\bpsi$ come from evaluating all quartic terms at $\bar{\mathbf{\xi}},\bar\bd$ the discrepancy vanishes. This confirms that at $O(1)$ the two computations agree and the map commutes, and we conclude that in the typical region the discrepancy is $O(\beta^{-1})$ and only quadratic in the $\bpsi$ variables. We can further refine this by demanding that that any discrepancy vanishes as we set $N=2$, which implies that
\begin{equation}
    S'_{\mathbb{A}}(\bpsi, 0)- S'_{A}(\bpsi)\sim O(1)(N-2)\bpsi^2\sim O(\beta^{-1})\, .
\end{equation}

In summary, the above discussion explains why we found $O(1)$ discrepancy in the coefficient $C$ of $\Delta\beta_{\rm eff}$. It also suggests a path to reducing the disagreement. A simple improvable approach that fits in our general framework of Section \ref{sec:remarks-on-the-triangular-structure-of-the-exact-rg-map} is to keep, together with the $\bpsi$, also a fixed number of $\bchi$ variables at each step. We expect that as we keep more and more variables, even if the non-commutativity stays of $O(\beta^{-1})$ the $O(1)$ coefficient that determines it gets smaller and smaller. We leave this for future work.

\section{Conclusions}\label{sec:conclusions}

The renormalization group flow in NLSM is very simple to compute
perturbatively, but is complicated to implement nonperturbatively with
controled errors. New ideas are welcome, and TRG is just such an idea, which
has been shown to work in other situations (see the Introduction), so it's
natural to ask how it performs in this one. In this paper we presented some
partial results.

Our line of thought was as follows. The naive idea would be to describe the
interaction as a tensor depending on 4 fields living on the sphere. But this
does not work, because TRG generates couplings to other degrees of freedom in
the coarse-graining step. The question then becomes how to parametrize these
degrees of freedom. This better be done in a way so that the couplings between
the new degrees of freedom and the fields on the sphere do not perturb much
the couplings among fields on the sphere, i.e.~that they are irrelevant. Pursuing this
idea, which we formalized in terms of (approximate) commutativity
of a diagram involving the exact RG map and the truncated RG map, we
introduced `Rule R' supposed to capture approximately the running of the
inverse temperature $\beta$. Indeed we showed that for $N = 2$ (Abelian case)
Rule~R works perfectly, recovering a line of fixed points and an exact value
for the first subleading exponent. We then repeated the computation in the
non-Abelian case $N > 2$. Here the results of Rule~R were more mixed. On the
other hand we found a constant, negative, shift to $\beta$ for a
single RG step changing the scale by factor 2. The sign of the shift and the
fact that it is proportional to $N - 2$ are in agreement with Polyakov's
one-loop computation. These are positive outcomes. On the negative side, the
prefactor $7 / 60$ in our formula is factor 2 larger than Polyakov's $\log 2 /
(4 \pi)$.

This discrepancy stems from approximate nature of our scheme, see Section \ref{sec:nonAbdisc} where we also suggested ways to reducing it. If this problem is resolved, then one can move to
other aspects. For example, one can introduce disentangling into the scheme
(in this paper we did not discuss disentangling at all, see Remark \ref{rem:disent}). Furthermore, one can
invent some norm for irrelevant terms in the action which would control the
size of corrections to the running of $\beta$ (see Remark \ref{rem:conv}). These are problems for the
future.

\section*{Acknowledgements}

We thank Nikolay Ebel and Christophe Garban for discussions. SR is partially supported by the Simons
Collaboration on the Probabilistic Paths to Quantum Field Theory (award
SFI-MPS-PP-00012621-16). 

\section*{AI use statement}

This project has started long before the advent of the powerful generative AI models and most of our results have been obtained by ``old style'' {\tt Mathematica} computations. In recent months we have checked and cleaned up those computations using currently available models. We also used them to generate the figures. The text is human written.

\appendix

\section{Details for $N = 2$ exact CG computation}\label{app:N2}
In this Appendix we detail computations summarized in Section \ref{sec:N2ex}. Namely we compute the ``couplings'' $[(\beta_n, c_n);\, (\vec{\mu}_n, \vec{\nu}_n);\, S_n(X)]$ of $\widehat{T}_n$ in terms of those of $\widehat{T}_{n-1}$. We will also discuss some generalizations. 

The computation is this figure: (it's Fig.~\ref{fig:iter} with the contracted variables named)
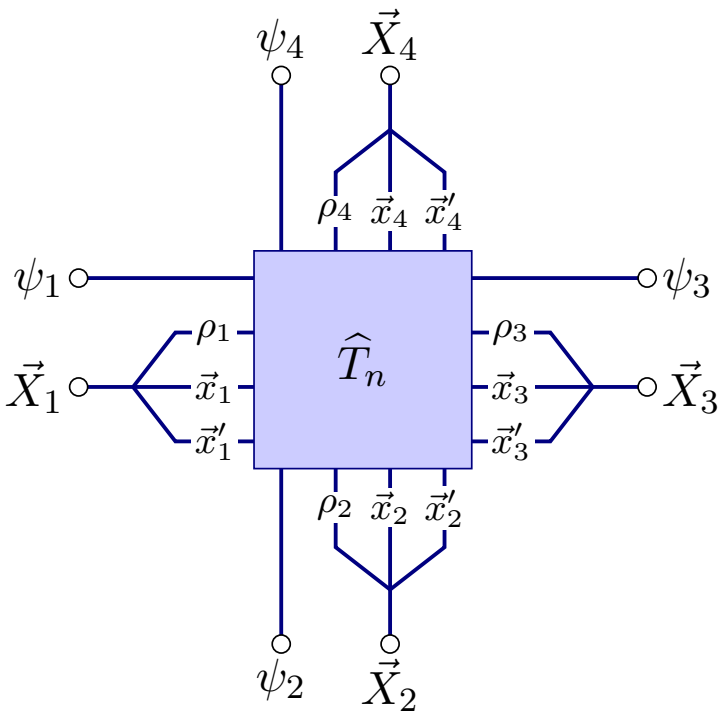
\begin{equation}
    \scalebox{0.8}{%
\begin{tikzpicture}[
    scale=0.5, baseline={([yshift=-.5ex]current bounding box.center)},
    site/.style={circle,draw=black,fill=white,inner sep=1.5pt},
    leg/.style={blue!50!black,line width=0.9pt},
    box/.style={draw=blue!50!black,fill=blue!20},
    leglab/.style={fill=white,inner sep=0.8pt,font=\footnotesize}
  ]
  \foreach \dx/\dy/\tx/\ty in {-1/0/0/1, 0/-1/-1/0, 1/0/0/1, 0/1/-1/0} {
    \draw[leg] ({1.8*\dx+1.35*\tx},{1.8*\dy+1.35*\ty}) -- ({4.7*\dx+1.35*\tx},{4.7*\dy+1.35*\ty}); 
    \foreach \o in {0.45,-0.45,-1.35}
      \draw[leg] ({1.8*\dx+\o*\tx},{1.8*\dy+\o*\ty}) -- ({3.1*\dx+\o*\tx},{3.1*\dy+\o*\ty})
                 -- ({3.8*\dx-0.45*\tx},{3.8*\dy-0.45*\ty});                                 
    \draw[leg] ({3.8*\dx-0.45*\tx},{3.8*\dy-0.45*\ty}) -- ({4.7*\dx-0.45*\tx},{4.7*\dy-0.45*\ty}); 
  }
  \draw[box] (-1.8,-1.8) rectangle (1.8,1.8);
  \node at (0,0) {$\widehat{T}_n$};
  \node[leglab] at (-2.45, 0.45) {$\rho_1$};
  \node[leglab] at (-2.45,-0.45) {$\vec{x}_1$};
  \node[leglab] at (-2.45,-1.35) {$\vec{x}_1'$};
  \node[leglab] at (-0.45,-2.45) {$\rho_2$};
  \node[leglab] at ( 0.45,-2.45) {$\vec{x}_2$};
  \node[leglab] at ( 1.35,-2.45) {$\vec{x}_2'$};
  \node[leglab] at ( 2.45, 0.45) {$\rho_3$};
  \node[leglab] at ( 2.45,-0.45) {$\vec{x}_3$};
  \node[leglab] at ( 2.45,-1.35) {$\vec{x}_3'$};
  \node[leglab] at (-0.45, 2.45) {$\rho_4$};
  \node[leglab] at ( 0.45, 2.45) {$\vec{x}_4$};
  \node[leglab] at ( 1.35, 2.45) {$\vec{x}_4'$};
  \node[site,label={[inner sep=1pt]left:$\psi_1$}]      at (-4.7, 1.35) {};  
  \node[site,label={[inner sep=1pt]left:$\vec{X}_1$}]   at (-4.7,-0.45) {};
  \node[site,label={[inner sep=1pt]below:$\psi_2$}]     at (-1.35,-4.7) {};  
  \node[site,label={[inner sep=1pt]below:$\vec{X}_2$}]  at ( 0.45,-4.7) {};
  \node[site,label={[inner sep=1pt]right:$\psi_3$}]     at ( 4.7, 1.35) {};  
  \node[site,label={[inner sep=1pt]right:$\vec{X}_3$}]  at ( 4.7,-0.45) {};
  \node[site,label={[inner sep=1pt]above:$\psi_4$}]     at (-1.35, 4.7) {};  
  \node[site,label={[inner sep=1pt]above:$\vec{X}_4$}]  at ( 0.45, 4.7) {};
\end{tikzpicture}}=   \int \left[\prod_{i}d\delta_i e^{i \zeta_i \rho_i \delta_i}\right]\scalebox{0.75}
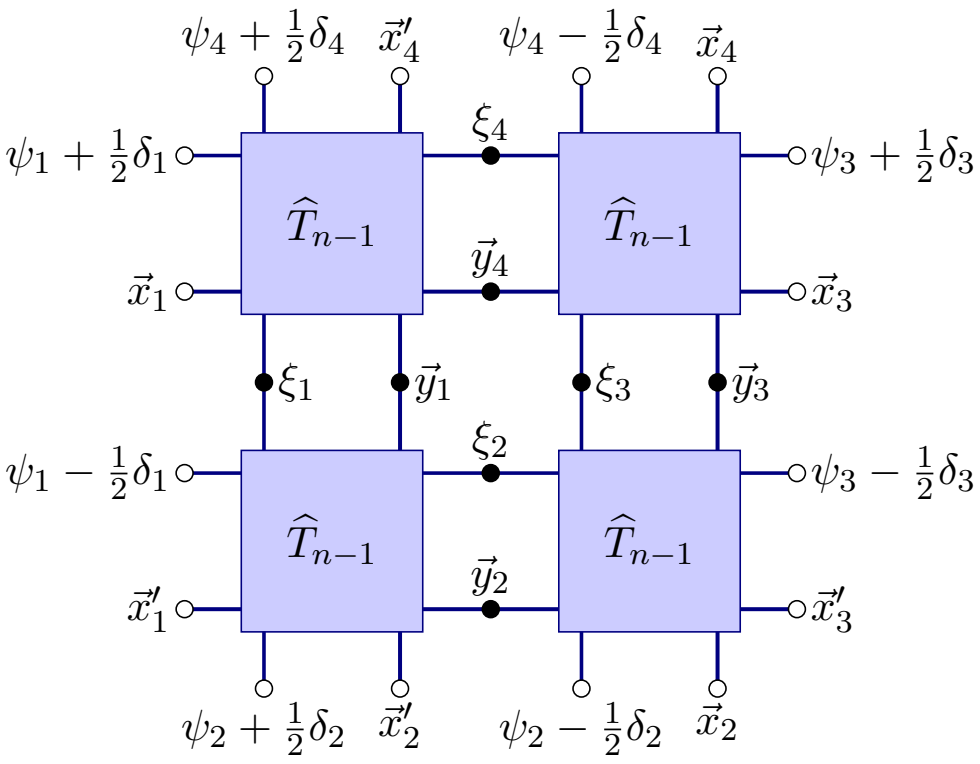
{%
\begin{tikzpicture}[
    scale=0.5, baseline={([yshift=-.5ex]current bounding box.center)},
    site/.style={circle,draw=black,fill=white,inner sep=1.5pt},
    isite/.style={circle,draw=black,fill=black,inner sep=1.5pt},
    leg/.style={blue!50!black,line width=0.9pt},
    Xleg/.style={blue!50!black,line width=1pt},
    box/.style={draw=blue!50!black,fill=blue!20}
  ]
  \foreach \y in {4.0,-1.6} \draw[leg]  (-5.4,\y) -- (5.4,\y);   
  \foreach \y in {1.6,-4.0} \draw[Xleg] (-5.4,\y) -- (5.4,\y);   
  \foreach \x in {-4.0,1.6} \draw[leg]  (\x,-5.4) -- (\x,5.4);   
  \foreach \x in {-1.6,4.0} \draw[Xleg] (\x,-5.4) -- (\x,5.4);   
  \foreach \cx/\cy in {-2.8/2.8, 2.8/2.8, -2.8/-2.8, 2.8/-2.8} {
    \draw[box] (\cx-1.6,\cy-1.6) rectangle (\cx+1.6,\cy+1.6);
    \node at (\cx,\cy) {$\widehat{T}_{n-1}$};
  }
  \node[isite,label={[inner sep=1pt]above:$\xi_4$}] at (0, 4.0) {};   
  \node[isite,label={[inner sep=1pt]above:$\vec{y}_4$}] at (0, 1.6) {};   
  \node[isite,label={[inner sep=1pt]above:$\xi_2$}] at (0,-1.6) {};   
  \node[isite,label={[inner sep=1pt]above:$\vec{y}_2$}] at (0,-4.0) {};   
  \node[isite,label={[inner sep=1pt]right:$\xi_1$}] at (-4.0,0) {};   
  \node[isite,label={[inner sep=1pt]right:$\vec{y}_1$}] at (-1.6,0) {};   
  \node[isite,label={[inner sep=1pt]right:$\xi_3$}] at ( 1.6,0) {};   
  \node[isite,label={[inner sep=1pt]right:$\vec{y}_3$}] at ( 4.0,0) {};   
  \node[site,label={[inner sep=1pt]left:$\psi_1+\tfrac{1}{2}\delta_1$}]  at (-5.4, 4.0) {};
  \node[site,label={[inner sep=1pt]left:$\vec{x}_1$}]        at (-5.4, 1.6) {};
  \node[site,label={[inner sep=1pt]left:$\psi_1-\tfrac{1}{2}\delta_1$}]  at (-5.4,-1.6) {};
  \node[site,label={[inner sep=1pt]left:$\vec{x}_1'$}]       at (-5.4,-4.0) {};
  \node[site,label={[inner sep=1pt]below:$\psi_2+\tfrac{1}{2}\delta_2$}] at (-4.0,-5.4) {};
  \node[site,label={[inner sep=1pt]below:$\vec{x}_2'$}]       at (-1.6,-5.4) {};
  \node[site,label={[inner sep=1pt]below:$\psi_2-\tfrac{1}{2}\delta_2$}] at ( 1.6,-5.4) {};
  \node[site,label={[inner sep=1pt]below:$\vec{x}_2$}]      at ( 4.0,-5.4) {};
  \node[site,label={[inner sep=1pt]right:$\psi_3+\tfrac{1}{2}\delta_3$}] at ( 5.4, 4.0) {};
  \node[site,label={[inner sep=1pt]right:$\vec{x}_3$}]       at ( 5.4, 1.6) {};
  \node[site,label={[inner sep=1pt]right:$\psi_3-\tfrac{1}{2}\delta_3$}] at ( 5.4,-1.6) {};
  \node[site,label={[inner sep=1pt]right:$\vec{x}_3'$}]      at ( 5.4,-4.0) {};
  \node[site,label={[inner sep=1pt]above:$\psi_4+\tfrac{1}{2}\delta_4$}] at (-4.0, 5.4) {};
  \node[site,label={[inner sep=1pt]above:$\vec{x}_4'$}]       at (-1.6, 5.4) {};
  \node[site,label={[inner sep=1pt]above:$\psi_4-\tfrac{1}{2}\delta_4$}] at ( 1.6, 5.4) {};
  \node[site,label={[inner sep=1pt]above:$\vec{x}_4$}]      at ( 4.0, 5.4) {};
\end{tikzpicture}}\, .
\end{equation}
The integrated variables are the $4$ half-differences $\delta_i$, the $4$ internal $\psi$-type variables $\xi_i$ and the $4$ internal $X$-type variable vectors $\vec{y}_i$. The integrand is a Gaussian whose exponent is constructed summing the actions \eqref{eq:Sthatn} for each of the four tensors $\widehat{T}_{n-1}$ and adding the Fourier weights $i\zeta_i \rho_i \delta_i$. We write the integrand as
\begin{equation}
    \exp\left(-S_{\rm RR}(\psi, \delta, \xi) -\langle x, y, \rho|\psi, \delta, \xi\rangle- S(x,y)\right)\,, 
\end{equation}
where the first term is quadratic in ($\psi, \delta, \xi$) variables, the second term contains the terms linear in ($\psi, \delta, \xi$) and ($x, y, \rho$) variables, while $S(x,y)$ collects all terms that only depend on $(x,y)$ variables. Explicitly we have (indices to be understood $\bmod\, 4$ and to avoid cluttering we set $\beta_{n-1}=\beta$, $c_{n-1}=c$ and $\vec{\mu}_{n-1}= \vec{\mu}$, $\vec{\nu}_{n-1}= \vec{\nu}$)
\begin{equation}\label{eq:SR}
\begin{split}
S_{\rm RR}(\psi, \delta, \xi)= \beta\sum_{i=1}^{4}\Bigg\{&
\left[\tfrac{1}{2}\delta_i+(-1)^{i+1}\tfrac{1}{2}\delta_{i+1}
+(-1)^{\lfloor(i-1)/2\rfloor}
(\xi_i-\psi_i-\xi_{i+1}+\psi_{i+1})\right]^2\\
&+(1+c)\left[\tfrac{1}{2}\delta_i+
(-1)^{\lfloor(i-1)/2\rfloor}
(\xi_{i+1}-\psi_{i})\right]^2\\
&+(1+c)\left[\tfrac{1}{2}\delta_i-
(-1)^{\lfloor(i-1)/2\rfloor}
(\xi_{i-1}-\psi_{i})\right]^2
\Bigg\},
\end{split}
\end{equation}
and 
\begin{equation}\label{eq:LC}
\begin{split}
     \langle x, y, \rho|\psi, \delta, \xi\rangle&= i\,
\sum_{i=1}^{2}\Big[
 \vec{\mu}\cdot(\vec{x}'_{i+1}-\vec{y}_i)
 (\tfrac{1}{2}\delta_i+\xi_{i+1}-\psi_i)
+\vec{\mu}\cdot(\vec{x}'_{i-1}-\vec{y}_i)
 (\tfrac{1}{2}\delta_i-\xi_{i-1}+\psi_i)
\\
&
-\vec{\mu}\cdot(\vec{x}_{i+1}-\vec{y}_{i+2})
 (\tfrac{1}{2}\delta_{i+2}+\xi_{i+1}-\psi_{i+2})
\\
&-\vec{\mu}\cdot(\vec{x}_{i-1}-\vec{y}_{i+2})
 (\tfrac{1}{2}\delta_{i+2}-\xi_{i-1}+\psi_{i+2})
\Big]
\\
&+
 i\vec{\nu}\cdot (\vec{x}'_1+\vec{x}'_2-\vec{y}_1-\vec{y}_2)
 (-\tfrac{1}{2}\delta_1-\tfrac{1}{2}\delta_2-\xi_1+\xi_2+\psi_1-\psi_2)
\\
&
+i\vec{\nu}\cdot(\vec{x}_2-\vec{x}'_3+\vec{y}_2-\vec{y}_3)
 (\tfrac{1}{2}\delta_2-\tfrac{1}{2}\delta_3+\xi_2-\xi_3-\psi_2+\psi_3)
\\
&
+i\vec{\nu}\cdot(\vec{x}_1-\vec{x}'_4+\vec{y}_1-\vec{y}_4)
 (\tfrac{1}{2}\delta_1-\tfrac{1}{2}\delta_4-\xi_1+\xi_4+\psi_1-\psi_4)
\\
&
+i\vec{\nu}\cdot(-\vec{x}_3-\vec{x}_4+\vec{y}_3+\vec{y}_4)
 (\tfrac{1}{2}\delta_3+\tfrac{1}{2}\delta_4-\xi_3+\xi_4+\psi_3-\psi_4)\\ & + i(\rho_1 \delta_1+\rho_2\delta_2-\rho_3\delta_3-\rho_4\delta_4)\, .
\end{split}
\end{equation}
We will not need the explicit form of $S(x,y)$. The computation can be done in various ways, here we choose one that only uses the key ingredients and shows what conditions can be relaxed. The strategy is to show that we can completely isolate the dependence on the $\psi$-type variables as if we were working with Rule R, i.e.~ignoring all the $X$-type variables, both internal and external. To do so we evaluate the integrand at $\vec{x}_i=\vec{x}_i'=\vec{y}_i=\rho_i=0$, so that only $S_{\rm RR}$ survives (as the notation suggests $e^{-S_{\rm RR}}$ is precisely the integrand we get applying Rule R), and we solve for the stationary point of \eqref{eq:SR} in the integrated variables $(\delta_i, \xi_i)$:
\begin{equation}\label{eq:Rsaddle}
\begin{split}
&\delta_1^\star=\delta_3^\star
=\frac{\psi_4-\psi_2}{2}\, , \qquad \xi_1^\star-\frac{\psi_1}{2}
=\xi_3^\star-\frac{\psi_3}{2}
=\frac{(1-c)(\psi_1+\psi_3)
+2(1+c)(\psi_2+\psi_4)}{4(3+c)}\, ,\\
&\\
&\delta_2^\star=\delta_4^\star
=\frac{\psi_1-\psi_3}{2}\, , \qquad \xi_2^\star-\frac{\psi_2}{2}
=\xi_4^\star-\frac{\psi_4}{2}
=\frac{(1-c)(\psi_2+\psi_4)
+2(1+c)(\psi_1+\psi_3)}{4(3+c)}\, .
\end{split}
\end{equation}
We now show that expanding around this saddle as $(\delta_i, \xi_i)=(\delta^\star_i + u_i, \xi^\star_i + v_i)$ all the dependence on the $\psi$ variables factors out of the integral. By construction as we expand $S_{\rm RR}$ there is no mixed term involving $\psi$ and the integrated variables $u,v$:
\begin{equation}\label{eq:Srstar}
\begin{split}
    S_{\rm RR}(\psi, \delta^\star + u, \xi^\star +v) &=\beta (1+c)\left[(\psi_1-\psi_3)^2+ (\psi_2-\psi_4)^2\right]\\ &+\beta\frac{4(1+c)}{3+c}(\psi_1-\psi_2+\psi_3-\psi_4)^2  + q(u,v)\, , 
\end{split}
\end{equation}
where $q$ is a quadratic function. Now we come to the important point, which is to show that around the saddle \eqref{eq:Rsaddle} the integrated variables $\vec{y}_i$ decouple completely from the $\psi_i$'s. By linearity we have
\begin{equation}
    \langle x,y, \rho| \psi,  \delta^\star + u, \xi^\star +v\rangle = \langle x,y, \rho| \psi,  \delta^\star, \xi^\star\rangle  + \langle x,y, \rho| 0, u, v\rangle\, ,
\end{equation}
and all the $\psi_i$ dependence is in the first term. The terms involving $\vec{y}_i$ in \eqref{eq:LC} are
\begin{equation*}
\begin{split}
     \langle x,y, \rho| \psi,  \delta^\star, \xi^\star\rangle \supset &  - i\left( \vec{y}_1\cdot \vec{\mu}\right) (\delta^\star_1 + \xi^\star_2-\xi^\star_4)+i\left( \vec{y}_1\cdot \vec{\nu}\right) (\delta^\star_1 + \tfrac{1}{2}\delta^\star_2-\tfrac{1}{2}\delta^\star_4 -\xi^\star_2+\xi^\star_4+\psi_2-\psi_4)\\ &- i\left( \vec{y}_2\cdot \vec{\mu}\right) (\delta^\star_2 + \xi^\star_3-\xi^\star_1)+ i\left( \vec{y}_2\cdot \vec{\nu}\right) (\delta^\star_2 + \tfrac{1}{2}\delta^\star_1-\tfrac{1}{2}\delta^\star_3 -\xi^\star_3+\xi^\star_1+\psi_3-\psi_1)\\ &+ i\left( \vec{y}_3\cdot \vec{\mu}\right) (\delta^\star_3 + \xi^\star_2-\xi^\star_4)+ i\left( \vec{y}_3\cdot \vec{\nu}\right) (\delta^\star_3 + \tfrac{1}{2}\delta^\star_4-\tfrac{1}{2}\delta^\star_2 -\xi^\star_2+\xi^\star_4+\psi_2-\psi_4)\\ &+ i\left( \vec{y}_4\cdot \vec{\mu}\right) (\delta^\star_4 + \xi^\star_3-\xi^\star_1)+ i\left( \vec{y}_4\cdot \vec{\nu}\right) (\delta^\star_4 + \tfrac{1}{2}\delta^\star_3-\tfrac{1}{2}\delta^\star_1 -\xi^\star_3+\xi^\star_1+\psi_3-\psi_1)\, ,
\end{split}
\end{equation*}
and evaluating them at the saddle point \eqref{eq:Rsaddle} one easily sees that all the combinations in brackets of the $\psi$ variables vanish. In other words we find that 
\begin{equation}
    \langle x,y, \rho| \psi,  \delta^\star + u, \xi^\star +v\rangle = \langle x,0, \rho| \psi,  \delta^\star, \xi^\star\rangle + \langle x,y, \rho| 0, u, v\rangle\, ,
\end{equation}
so that in the full integral the dependence on the $\psi_i$ factorizes outside of the integral over $\vec{y}_i$:
\begin{equation}
    e^{-S_{\rm RR}(\psi, \delta^{\star}, \xi^{\star})- \langle x,0, \rho| \psi,  \delta^\star, \xi^\star\rangle }\int \left[\prod_{i=1}^4d\vec{y}_idu_i dv_i e^{i \zeta_i\rho_i u_i}\right] e^{- q(u,v) - \langle x,y, \rho| 0, u, v\rangle - S(x,y)}\, .
\end{equation}
This is all we need to derive the results discussed in the main text. From \eqref{eq:Srstar} it is clear that $S_{\rm RR}(\psi, \delta^{\star}, \xi^{\star})$ gives \eqref{eq:betancn}. For \eqref{eq:munnun} one simply needs to plug the expressions \eqref{eq:Rsaddle} into \eqref{eq:LC} and extract the relevant coefficients. Let us discuss some generalizations. First note that no property of $\Sigma(X)$ (which enters in $S(x,y)$) has been used, indeed our results still hold if we replace it with a general function (assuming that it leads to convergent integrals). The main reason why the result holds is that the integrated variables $\vec{y}_i$ couple to combinations of the $\psi_i$'s (which are discretized second derivatives) that vanish on Rule R saddle point \eqref{eq:Rsaddle}. As we already mentioned in the main text the structure of these couplings follows from invariance under the reflections $\sigma_x, \sigma_y$, we do not need the full $D_4$ group. As a consequence it is possible to generalize these results to tensors that are invariant only under $\sigma_x, \sigma_y$, and to simpler $2\times 1$ and $1\times 2$ contraction structures. The formulas in this less symmetric case are more complicated since there are more independent couplings, but the result and the way to derive it are qualitatively the same. 

\section{Details for $N > 2$ }\label{app:nonAb}
In this appendix we show how to compute the renormalized couplings for the non-Abelian theory. We may assume that all angular distances, both among the fixed vectors and the ones integrated over, are in the typical region, $\theta_{ab}=O (\beta^{-1})$. So we may assume that all involved vectors $\bn_a$ live in a patch on the sphere, close to some reference point $o\in S^{N-1}$ (which can be chosen arbitrarily within the patch). To explicitly compute integrals we choose Riemann normal coordinates within this patch:
\begin{equation}
    \bn_a= \exp_o(y_a)= \cos(|y_a|) o + \frac{\sin(|y_a|)}{|y_a|}y_a\, , 
\end{equation}
where $y_a\in T_{o}S^{N-1}\simeq \mathbb{R}^{N-1}$ is a tangent vector. For the computations below we will need
\begin{equation}
    \theta_{ab}= (y_a-y_b)^2- \frac{1}{3}q_{ab}+ O(\beta^{-3})\, ,  \qquad q_{ab}:=y_a^2y_b^2-(y_a\cdot y_b)^2 \,
\end{equation}
 (note that $q_{ab}=0$ for $N=2$), and
\begin{equation}
    d\mu(\bn_a)= e^{-\frac{N-2}{6}y_a^2}d^{N-1}y_a\, .
\end{equation}
The action of the initial tensor $A$ is, in these coordinates,
\begin{equation}
    S=\beta \sum_{ij}B_{ij}(y_i-y_j)^2 - \frac{ \beta}{3}\sum_{ij}B_{ij}q_{ij}+\beta \sum_{ijkl}\lambda_{ijkl}(y_i-y_j)^2 (y_k-y_l)^2\, .
\end{equation}
Working in $y$ coordinates the $O(N-1)$ subgroup of $O(N)$ is linearly realized. Remaining rotations are nonlinearly realized and correspond to invariance relations under shifts $y\to y+\epsilon$, see below.

\subsection{CG step}
\label{app:CG}
In this section we will compute $T$ given by \eqref{eq:TCG}, and in the next one we will do the Fourier transform. 

We will use the following labeling convention for for the indices. We will use $r,s,t,u\in E$ for labeling external variables, $i,j,k,l\in I$ for internal (integrated), and $a,b,c,d\in E\cup I$ will stand for indices which can be of either type. So when we write $i$ we don't have to specify $i\in I$; this is understood. We will also use $\bn_E$ for $\bn_{r\in E}$ etc. In this notation we have:
\begin{equation}
    T(\bn_{E})= \int \prod_{i}d\mu(\bn_i) e^{-S_T(\bn_E, \bn_I)}\, , 
\end{equation}
\begin{equation}
    S_T(\bn_E, \bn_I)= \beta\sum_{a, b}B_{ab}\theta_{ab}+ \beta \sum_{abcd}\lambda_{abcd}\theta_{ab}\theta_{cd}\, .
    \label{eq:AST}
\end{equation}
We stress that in this compact notation indices $a,b,c,d$ belong to any of the tensors $A$ entering the $T$ computation, Eq.~\eqref{eq:TCG}. We are supposed to build tensors $B_{ab}$ and $\lambda_{abcd}$ in \eqref{eq:AST} by putting together tensors $B_{ab}$ and $\lambda_{abcd}$ of the individual $A$'s. Clearly these ``aggregated'' $B_{ab}$ and $\lambda_{abcd}$ are non-zero only when all four indices all belong to the legs of one of the four $A$'s. 

By $O(N)$ symmetry, we expect to get $T(\bn_E)=e^{-S_{T}(\bn_{E})}$ with, at the needed order,
\begin{equation}
	\label{eq:STexp}
    S_{T}(\bn_{E})= \beta \sum_{r, s}\widetilde B_{rs}\theta_{rs}+ \beta \sum_{rstu}\widetilde\lambda_{rstu}\theta_{rs}\theta_{tu}+O(\beta^{-2})\, ,
\end{equation}
where $\widetilde B=\widetilde B^{(0)}+\beta^{-1} \widetilde B^{(1)} $ and $\widetilde B^{(0)},\widetilde B^{(1)}, \widetilde \lambda$ some $O(1)$ (i.e.~no $\beta$ factors) functions of $B$ and $\lambda$. 

Let's proceed to the computation. In coordinates, the integral to compute is
\begin{equation}
\begin{split}
     T(y_E)=\int\prod_{i}d^{N-1}y_i \exp\bigg[&- \beta \sum_{a,b}B_{ab}\left((y_a-y_b)^2-\frac{1}{3}q_{ab}\right) \\ & -\beta\sum_{a,b,c,d}\lambda_{abcd}(y_a-y_b)^2(y_c-y_d)^2 - \frac{N-2}{6}\sum_{i}y_i^2\bigg]\, ,
\end{split}
\end{equation}
or, expanding to the order needed,
\begin{equation}\label{eq:split}
T(y_E)=\int\prod_id^{N-1}y_i\;e^{-2\beta\sum_{a,b}Q_{ab}\,y_a\cdot y_b}\big[1-X],
\end{equation}
where
\begin{equation}\label{eq:X}
    X:=\beta\sum_{a,b,c,d}\lambda_{abcd}(y_a-y_b)^2(y_c-y_d)^2\ -\ \frac\beta3\sum_{a\ne b}B_{ab}\,q_{ab}\ +\frac{N-2}6\sum_iy_i^2,
\end{equation}
\begin{equation}\label{eq:A}
   Q_{ab}:=\delta_{ab}\sum_{c}B_{ac}-B_{ab}\, .
\end{equation}
The computation thus boils down to the integral of the polynomial $1-X$ in the Gaussian measure 
\beq
d\mu(y_I) = \prod_id^{N-1}y_i e^{-2\beta\sum_{a,b}Q_{ab}\,y_a\cdot y_b}\label{eq:muG}
\eeq 
at fixed external variables $y_E$.  We define
\begin{equation}
    A_{ij}=Q_{ij}=\delta_{ij}\sum_{a}B_{ai}-B_{ij}\, \qquad M_{ir}=\sum_{j}A_{ij}^{-1}B_{jr}
\end{equation}
and extend the covariance matrix $A^{-1}$ and the matrix $M$ to external indices with 
\begin{equation}
\begin{split}
     &A^{-1}_{ab}= 0 \, \quad \text{ if $a$ or $b$ is external}\, , \qquad  M_{rs}= \delta_{rs}\, .
\end{split}
\end{equation}
The part $M_{ai}$ will not appear in formulas below, we set it to zero for definiteness. These notations allow us to write compactly the averages of expressions linear and quadratic in $y_a$ with respect to the Gaussian measure \eqref{eq:muG}, both for internal and external indices. Namely we have:
\begin{align}
	\bar y_a&:=  \langle y_a \rangle= \sum_{r}M_{ar}y_r\,,\label{eq:bary}\\
	 \langle \widehat{y}_a^{\alpha} \widehat{y}_{b}^{\beta} \rangle&= \frac{1}{4\beta}\delta^{\alpha \beta}A_{ab}^{-1}\,\quad(y_a = \bar y_a + \widehat{y}_a).\label{eq:yy}
\end{align}
More complicated expectation values are computed applying the standard Wick contractions on the $\widehat{y}_a$. With this notation we can express \eqref{eq:split} as
\begin{equation}
\begin{split}
    T(y_E) = e^{-S_{T}(y_E)}=C e^{-2 \beta\sum_{a,b}Q_{ab}\,\bar y_a\cdot \bar y_b}(1- \langle X\rangle)\,,
\end{split}
\end{equation}
where the constant $C$ will be dropped as usual, as usual.
Taking the log, we have
\begin{equation}\label{eq:Stya}
\begin{split}
     S_T(y_E)&= 2\beta\sum_{ab}Q_{ab}\bar y_a\cdot \bar y_b + \frac{N-2}{6}\sum_{i}\langle y_i^2\rangle\\ & +  \beta \sum_{a,b,c,d}\lambda_{abcd} \langle (y_a- y_b)^2(y_c- y_d)^2\rangle - \frac{\beta}{3}\sum_{a, b}B_{ab}\langle q_{ab}\rangle \, ,
\end{split}
\end{equation}
with the understanding that the result is to be reexpanded to the needed order. 

Using \eqref{eq:yy}, we obtain:
\begin{equation}
\begin{split}
\left\langle (y_a-y_b)^2 (y_c-y_d)^2 \right\rangle&
= (\bar y_a-\bar y_b)^2 (\bar y_c-\bar y_d)^2 + \frac{N-1}{4\beta}
   \left[A^{-1}_{aa}+A^{-1}_{bb}-2A^{-1}_{ab}\right]
   (\bar y_c-\bar y_d)^2 \\
&+ \frac{N-1}{4\beta}
   \left[A^{-1}_{cc}+A^{-1}_{dd}-2A^{-1}_{cd}\right]
   (\bar y_a-\bar y_b)^2 \\
&+ \frac{1}{\beta}
   \left[A^{-1}_{ac}-A^{-1}_{ad}-A^{-1}_{bc}+A^{-1}_{bd}\right]
   (\bar y_a-\bar y_b)\cdot(\bar y_c-\bar y_d)
+ O(\beta^{-2})\, , 
\end{split}
\end{equation}
and
\begin{equation}
\begin{split}
\left\langle q_{ab} \right\rangle = \bar y_a^2 \bar y_b^2 - (\bar y_a\cdot\bar y_b)^2 + \frac{N-2}{4\beta}
   \left[
     A^{-1}_{aa}\bar y_b^2
     + A^{-1}_{bb}\bar y_a^2
     - 2A^{-1}_{ab}(\bar y_a\cdot\bar y_b)
   \right]
   + O(\beta^{-2})\, .
\end{split}
\end{equation}
Using these in \eqref{eq:Stya}, we write the result as
\beq
S_{T}(y_E)= \beta P_2+\beta P_4\,,\label{STyEres}
\eeq
where $P_2$ (resp.~$P_4$) group terms of second (resp. fourth) order in $y_a$, and have the form:
\begin{equation}\label{eq:P2P4B}
\begin{split}
     P_2&= 2\sum_{ab}Q_{ab}(\bar y_a \cdot \bar y_b)  + \frac{N-2}{6\beta}\sum_{i}\bar y_i^2- \frac{N-2}{6\beta}\sum_{a, b}B_{ab}
   \left[
     A^{-1}_{aa}\bar y_b^2
     - A^{-1}_{ab}(\bar y_a\cdot\bar y_b)
   \right]\\ & + \frac{1}{\beta}\sum_{a,b,c,d}\lambda_{abcd}
\Big[
  (N-1)\bigl(A^{-1}_{cc}-A^{-1}_{cd}\bigr)
  (\bar y_a-\bar y_b)^2
  + 4 A^{-1}_{ac}
  (\bar y_a-\bar y_b)\cdot(\bar y_c-\bar y_d)
\Big]\, , \\  P_4 &=   \sum_{a,b,c,d}\lambda_{abcd}  (\bar y_a-\bar y_b)^2(\bar y_c-\bar y_d)^2 - \frac{1}{3}\sum_{a, b}B_{ab} (\bar y_a^2 \bar y_b^2 - (\bar y_a\cdot\bar y_b)^2)\, ,
\end{split}
\end{equation}
Although these expressions involve sums over all $E\cup I$ indices, via \eqref{eq:bary} they depend only on $y_E$, as it should be. In agreement with the linearly realized $O(N-1)$ invariance, we have
\begin{equation}\label{eq:resB}
	P_2 =\sum_{rs}P^{(2)}_{rs}y_r\cdot y_s,\qquad P_4 = \sum_{rstu}P^{(4)}_{rstu}(y_r\cdot y_s )(y_t\cdot y_u)\,,
\end{equation}
where the tensors $P^{(2)}_{rs}$ and $P^{(4)}_{rstu}$ can be extracted from \eqref{eq:P2P4B}.\footnote{\label{note:nb}See the {\tt Mathematica} notebook accompanying the {\tt arXiv} submission.}

It remains to match the above result with \eqref{eq:STexp}, thus extracting the couplings $\widetilde B, \widetilde \lambda$. Using $\theta_{rs}= (y_r- y_s)^2 -\tfrac{1}{3}q_{rs}$, \eqref{eq:STexp} becomes
\begin{equation}\label{eq:expectedB}
    S_{T}= \beta \sum_{r,s}\Bt_{rs}(y_r- y_s)^2 - \frac{\beta}{3}\sum_{r,s}\Bt_{rs}q_{rs}+\beta \sum_{r,s,t,u}\lt_{rstu}(y_r- y_s)^2(y_t- y_u)^2
\end{equation}
Imposing agreement with \eqref{STyEres} and matching $y_r\cdot y_s$ and $(y_r\cdot y_s )(y_t\cdot y_u)$ terms, we find
\begin{equation}
	\Bt_{rs}= -\frac{1}{2}P^{(2)}_{rs}\,\quad  (r\neq s)\,,\label{eq:Btans}
\end{equation}
and 
\begin{equation}
	\lt_{rstu}= \frac{1}{4}P^{(4)}_{rstu}- \frac{1}{12}\sum_{rs}\Bt_{rs} \left(\frac{\delta_{rt}\delta_{su}+\delta_{ru}\delta_{st}}{2}\right)\,\quad  (r\neq s, t\neq u)\, , \label{eq:ltans}
\end{equation}
while for other combinations of indices our convention is that the coupling tensors are set to zero.

We determined the couplings by matching $y_r\cdot y_s$ and $(y_r\cdot y_s )(y_t\cdot y_u)$ terms with $r\neq s, t\neq u$, but what about the remaining terms? That those also agree requires that $P^{(2)}_{rs}$ and $P^{(4)}_{rstu}$ satisfy 
\begin{equation}\label{eq:comp}
    \sum_{r}P^{(2)}_{rs}=0 \quad \text{and}\quad \sum_{r}P^{(4)}_{rstu}= \frac{1}{12}\left(2\delta_{tu}P^{(2)}_{rs}-\delta_{su}P^{(2)}_{st} - \delta_{st}P^{(2)}_{su}\right)\,.
\end{equation}
One can check from \eqref{eq:P2P4B} that these constraints do indeed hold.$^{\ref{note:nb}}$ In fact, they correspond to invariance under the nonlinearly realized shifts $y_r\mapsto y_r+\epsilon$.\footnote{To the order we are interested in, the transformation is
$
    y_r\mapsto y_r+\epsilon + \frac{1}{3}\left[(\epsilon\cdot y_r)y_r- y_r^2 \epsilon\right]+ O(\epsilon y^4)\, .
$
Using it in \eqref{eq:resB} one derives the compatibility conditions \eqref{eq:comp}}

Explicitly \eqref{eq:Btans} and \eqref{eq:ltans} give\footnote{Identity $B_{rs}+\sum_{i,j}B_{ri}A^{-1}_{ij}B_{js}=-\sum_{ab}M_{ar}Q_{ab} M_{bs}$ is useful for simplifications.}
\begin{equation}\label{eq:BtAppB}
\begin{split}
    \tilde B_{rs}=&-\sum_{ab}M_{ar}Q_{ab} M_{bs}-\frac{N-2}{12\beta}\Big[\sum_iM_{ir}M_{is}+\sum_{i,j}B_{ij}\big(A^{-1}_{ij}M_{ir}M_{js}-A^{-1}_{ii}M_{jr}M_{js}\big)\Big]\\
&-\frac1{2\beta}\sum_{a,b,c,d}\lambda_{abcd}\Big[(N-1)\big(A^{-1}_{cc}-A^{-1}_{cd}\big)(M_{ar}-M_{br})(M_{as}-M_{bs})\\&+4A^{-1}_{ac}(M_{ar}-M_{br})(M_{cs}-M_{ds})\Big]\qquad (r\neq s)\,,
\end{split}
\end{equation}
\begin{equation}\label{eq:ltAppB}
	\begin{split}
		\tilde\lambda_{rstu}={}&\frac14\sum_{a,b,c,d}\lambda_{abcd}\,(M_{ar}-M_{br})(M_{as}-M_{bs})(M_{ct}-M_{dt})(M_{cu}-M_{du})\\
		&-\frac1{12}
		\Bigg[
	\sum_{a,b}B_{ab}\Big(M_{ar}M_{as}M_{bt}M_{bu}-\tfrac12M_{ar}M_{at}M_{bs}M_{bu}-\tfrac12M_{ar}M_{au}M_{bs}M_{bt}\Big)\\
		&+
			\left(B_{rs}+\sum_{i,j}B_{ri}A^{-1}_{ij}B_{js}\right)\,\frac{\delta_{rt}\delta_{su}+\delta_{ru}\delta_{st}}2
		\Bigg]\,\qquad( r\neq s, t\neq u)\,.
	\end{split}
\end{equation}
As in our general convention, these have the symmetries of the expressions they multiply in $S_{T}$. An interesting feature of these results is the structure of the quartic couplings we get by setting the initial $\lambda_{abcd}=0$. Contracting with $(y_r-y_s)^2(y_t-y_u)^2$ (which coincides with $\theta_{rs}\theta_{tu}$ at the order we are working) we have 
\begin{equation}\label{eq:planarltilde}
\begin{split}
    \sum_{rstu}\lt_{rstu}\Big|_{\lambda=0}&(y_r-y_s)^2(y_t-y_u)^2=-\frac{1}{3}\sum_{rs}\Bt_{rs}(y_r^2y_s^2-(y_r\cdot y_s)^2)\\ &- \frac{1}{3}\sum_{a, b, r, s}B_{ab}M_{ar}M_{bs}M_{at}M_{bu} ((y_r\cdot y_t)(y_s\cdot y_u)- (y_r\cdot y_s)(y_t\cdot y_u))\, .
\end{split}
\end{equation}
Now observe the following: if all $y_r$ are collinear, then the RHS of \eqref{eq:planarltilde} vanishes. Geometrically this corresponds to all $\bn_r$ lying on the same great circle $S^1\subset S^{N-1}$. We will call these ``planar configurations.'' We conclude that quadratic couplings generate, at the order we are working, only a specific type of quartic couplings: those that vanish on planar configurations. This can be argued to be the consequence of two facts: for $N=2$ no quartic coupling is generated and, at the order we are working, in the quartic couplings there can be no explicit dependence on $N$. The lack of an explicit dependence on $N$ in the quartic couplings follows from the observation that $N$ enters explicitly only in two ways, either from the measure factors which, being quadratic, do not contribute to quartic couplings, or from Wick contractions using \eqref{eq:yy} which also do not contribute to quartic terms since all sextic terms are higher order in the typical region. A consequence of this structure is that for $N=2$ and $\lambda_{abcd}=0$ these formulas reproduce the results we derived separately for $N=2$. Notice that in $\Bt$ the $O(\beta^{-1})$ term not proportional to $\lambda$ is proportional to $N-2$.


\subsection{Fourier transform}\label{app:FT}
In this section we perform the Fourier transform in \eqref{eq:CGfourier}.
For this computation we will label the external legs of the CG tensor as $\bn_{r}= \bn_{i_{\epsilon}}$ with $i$ the side and $\epsilon=\pm 1$ the position, as follows:
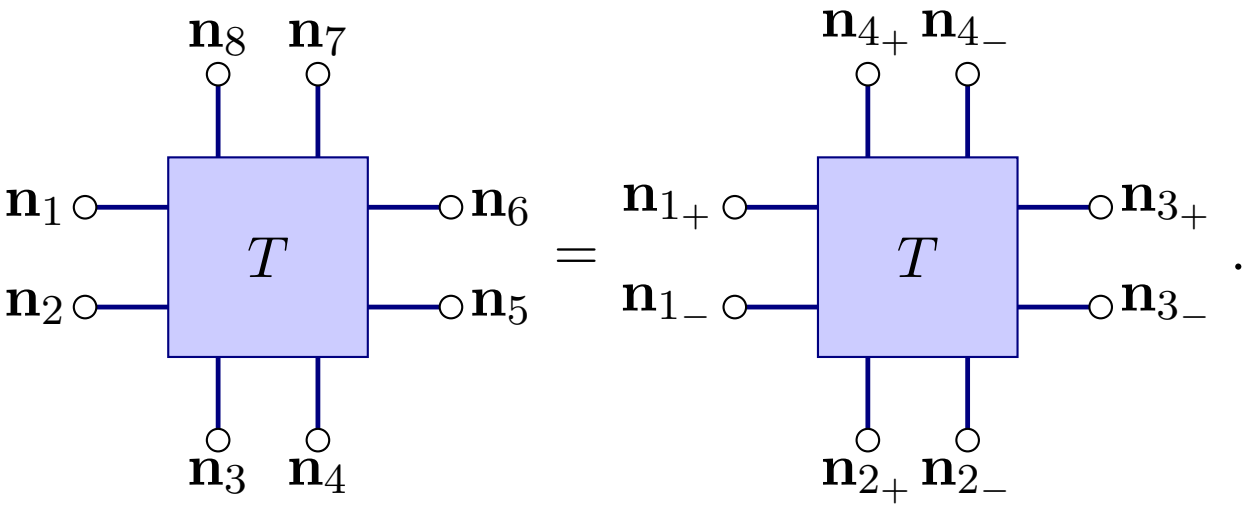
\begin{equation}
    \begin{tikzpicture}[
    scale=0.55, baseline={([yshift=-.5ex]current bounding box.center)},
    site/.style={circle,draw=black,fill=white,inner sep=1.5pt},
    leg/.style={blue!50!black,line width=0.9pt}
  ]
  \foreach \s in {-0.6,0.6} {
    \draw[leg] (1.2,\s) -- (2.2,\s);   \draw[leg] (-1.2,\s) -- (-2.2,\s);
    \draw[leg] (\s,1.2) -- (\s,2.2);   \draw[leg] (\s,-1.2) -- (\s,-2.2);
  }
  \draw[blue!50!black,fill=blue!20] (-1.2,-1.2) rectangle (1.2,1.2);
  \node at (0,0) {$T$};
  \node[site,label={[inner sep=1pt]right:$\bn_6$}]  at (2.2,0.6)   {};
  \node[site,label={[inner sep=1pt]right:$\bn_5$}] at (2.2,-0.6)  {};
  \node[site,label={[inner sep=1pt]above:$\bn_8$}]  at (-0.6,2.2)  {};
  \node[site,label={[inner sep=1pt]above:$\bn_7$}] at (0.6,2.2)   {};
  \node[site,label={[inner sep=1pt]left:$\bn_2$}]   at (-2.2,-0.6) {};
  \node[site,label={[inner sep=1pt]left:$\bn_1$}]  at (-2.2,0.6)  {};
  \node[site,label={[inner sep=1pt]below:$\bn_4$}]  at (0.6,-2.2)  {};
  \node[site,label={[inner sep=1pt]below:$\bn_3$}] at (-0.6,-2.2) {};
\end{tikzpicture}=\begin{tikzpicture}[
    scale=0.55, baseline={([yshift=-.5ex]current bounding box.center)},
    site/.style={circle,draw=black,fill=white,inner sep=1.5pt},
    leg/.style={blue!50!black,line width=0.9pt}
  ]
  \foreach \s in {-0.6,0.6} {
    \draw[leg] (1.2,\s) -- (2.2,\s);   \draw[leg] (-1.2,\s) -- (-2.2,\s);
    \draw[leg] (\s,1.2) -- (\s,2.2);   \draw[leg] (\s,-1.2) -- (\s,-2.2);
  }
  \draw[blue!50!black,fill=blue!20] (-1.2,-1.2) rectangle (1.2,1.2);
  \node at (0,0) {$T$};
  \node[site,label={[inner sep=1pt]right:$\bn_{3_{+}}$}]  at (2.2,0.6)   {};
  \node[site,label={[inner sep=1pt]right:$\bn_{3_{-}}$}] at (2.2,-0.6)  {};
  \node[site,label={[inner sep=1pt]above:$\bn_{4_{+}}$}]  at (-0.6,2.2)  {};
  \node[site,label={[inner sep=1pt]above:$\bn_{4_{-}}$}] at (0.6,2.2)   {};
  \node[site,label={[inner sep=1pt]left:$\bn_{1_{-}}$}]   at (-2.2,-0.6) {};
  \node[site,label={[inner sep=1pt]left:$\bn_{1_{+}}$}]  at (-2.2,0.6)  {};
  \node[site,label={[inner sep=1pt]below:$\bn_{2_{-}}$}]  at (0.6,-2.2)  {};
  \node[site,label={[inner sep=1pt]below:$\bn_{2_{+}}$}] at (-0.6,-2.2) {};
\end{tikzpicture}\, .
\end{equation}
In this notation the CG action becomes
\begin{equation}
\begin{split}
     S_T(\bn_R)&= \beta \sum_{\substack{i,j\\\epsilon, \sigma}}\Bt_{i_{\epsilon}j_{\sigma}}\theta_{i_{\epsilon}j_{\sigma}}+\beta \sum_{\substack{i,j,k,l\\\epsilon, \sigma, \tau,\gamma}}\lt_{i_{\epsilon}j_{\sigma}k_{\tau}l_{\gamma}}\theta_{i_{\epsilon}j_{\sigma}}\theta_{k_{\tau}l_{\gamma}}\, .
\end{split}
\end{equation}
The change of variables to $\bpsi, \bd$ is (these equations are equivalent to \eqref{eq:changevar})
\begin{equation}\label{eq:appBchang}
    \bn_{i_{\epsilon}}=\exp_{\bpsi_i}(\epsilon \tfrac{1}{2}\bd_i)=\cos(\tfrac{1}{2}|\bd_i|)\bpsi_i+ \epsilon \frac{\sin(\tfrac{1}{2}|\bd_i|)}{|\bd_i|}\bd_i\, ,
\end{equation}
We then do the Fourier transform in \eqref{eq:CGfourier}. To write down the expected form of the result $ \widehat{T}(\bpsi,\bchi)= e^{-S_{\widehat{T}}(\bpsi, \bchi)}$ let us introduce the notation $\Theta_{rs}$ with $r,s=1,\ldots 8$, where 8 is the number of the external variables $\bpsi_i, \bchi_i$. For $i,j=1,\ldots,4$ we define
\begin{equation}
    \Theta_{ij}=\theta_{ij}= \arccos(\bpsi_i\cdot \bpsi_j)^2 \,, \quad \Theta_{i+4, j}=\Theta_{j, i+4}=-2\bchi_i\cdot \bpsi_j\, , \quad \Theta_{i+4, j+4}=-2\bchi_i\cdot \bchi_j\, ,
\end{equation}
where the factors $-2$ are for later convenience. 
We will write $S_{\widehat{T}}(\bpsi, \bchi)$ as
\begin{equation}
    S_{\widehat{T}}(\bpsi, \bchi)= \beta \sum_{rs}\widehat{B}_{rs}\Theta_{rs} + \beta \sum_{rstu}\widehat{\lambda}_{rstu}\Theta_{rs}\Theta_{tu}\, .\label{eq:STheta}
\end{equation}
Note that $\Theta_{i,i}=\Theta_{i,i+4}=\Theta_{i+4,i}=0$ and the corresponding components of $\widehat{B}$ and $\widehat{\lambda}$ are unimportant; we will set them to zero. 

As in the previous section we work in a local patch near a point $o\in S^{N-1}$, in which $\bn_{i_{\epsilon}}=\exp_{o}(y_{i_\epsilon})$. We expand the CG tensor action to the needed order:
\begin{equation}\label{eq:Stildey}
    S_T(y_R)= \beta \sum_{\substack{i,j\\\epsilon, \sigma}}\Bt_{i_{\epsilon}j_{\sigma}}(y_{i_{\epsilon}}-y_{j_{\sigma}})^2-\frac{\beta}{3} \sum_{\substack{i,j\\\epsilon, \sigma}}\Bt_{i_{\epsilon}j_{\sigma}}q_{i_{\epsilon}j_{\sigma}}+\beta \sum_{\substack{i,j,k,l\\\epsilon, \sigma, \tau,\gamma}}\lt_{i_{\epsilon}j_{\sigma}k_{\tau}l_{\gamma}}(y_{i_{\epsilon}}-y_{j_{\sigma}})^2(y_{k_{\tau}}-y_{l_{\gamma}})^2\, .
\end{equation}
The $\bpsi$ variables live in the same patch and we will parametrize them by coordinates $z_i$:
\beq
\bpsi_i= \exp_o(z_i)= \cos(|z_i|)o+ \frac{\sin(|z_i|)}{|z_i|}z_i\,.
\eeq
The $\bd_i$ variables live in the tangent space at $\bpsi_i$ ($\bpsi_i\cdot \bd_i=0$) and we parametrize them with variables $u_i$:
\begin{equation}
\begin{split}
    & \bd_i= \tfrac{d}{ds}\exp_o(z_i+s u_i)\big|_{s=0}= \frac{\sin(|z_i|)}{|z_i|}\left(u_i - (z_i\cdot u_i) o\right) + \frac{|z_i|\cos(|z_i|)-\sin(|z_i|)}{|z_i|^3}(z_i\cdot u_i) z_i\, , \label{eq:ui}\\ & d^{N-1}\bd_i= \left(\frac{\sin(|z_i|)}{|z_i|}\right)^{N-2}d^{N-1}u_i=e^{-\frac{N-2}{6}z_i^2+ O(\beta^{-2})}d^{N-1}u_i
\end{split}
\end{equation}
In the introduced coordinates the change of variables \eqref{eq:appBchang} becomes 
\begin{equation}\label{eq:changevary}
    y_{i_\epsilon}= z_i + \frac{\epsilon}{2}u_i + \frac{1}{12}((z_i\cdot u_i)u_i - u_i^2 z_i)+ O(\beta^{-5/2})
\end{equation}
in the typical region. 

The coordinates $v_i$ parametrizing the external $\bchi_i$ variables are chosen as follows:
\begin{equation}
    \bchi_i= \frac{\cos(|z_i|)}{|z_i|^2}(v_i\cdot z_i) z_i - \frac{\sin(|z_i|)}{|z_i|}(v_i\cdot z_i)o + \frac{|z_i|}{\sin(|z_i|)}\left(v_i - \frac{1}{|z_i|^2}(v_i\cdot z_i)z_i\right)\, , 
\end{equation}
which gives $\bchi_i\cdot \bpsi_i=0$ and $\bd_i\cdot \bchi_i= u_i\cdot v_i$ (it's to satisfy this last equation some factors in the parametrization are chosen a bit different from those in \eqref{eq:ui}). In these coordinates the integral to compute is 
\begin{equation}
     \widehat{T}(\bpsi, \bchi)= e^{-\frac{N-2}{6}\sum_{i}z_i^2}\int \prod_{i}d^{N-1}u_i e^{-S_{T}-\frac{N-2}{12}\sum_{i}u_i^2+i\sum_{i}\zeta_iu_i\cdot v_i}\, .
\end{equation}
To keep formulas short let us introduce the notation similar to that in the previous section. We will use $y_{a}$ with $a=1,\ldots,12$, $y_{i}=u_i$, $y_{i+4}=z_i, y_{i+8}=v_i$ $(i=1,\ldots,4)$, while we use $y_{r}$ for the external variables $z_i, v_i$. Then the integrand has the simple form
\begin{equation}
    \widehat{T}(\bpsi, \bchi)=\int \prod_{i}d^{N-1}u_i e^{-\beta \sum_{ab}\Gamma_{ab}y_a\cdot y_b-\frac{N-2}{12}\sum_{i}y_i^2- \beta \sum_{abcd}\Lambda_{abcd}(y_a\cdot y_b)( y_c\cdot y_d)}\, .
\end{equation}
To write $\Gamma$ and $\Lambda$ explicitly let
\begin{equation}
    P_{i_{\epsilon},a}= \delta_{a,i+4}+ \frac{\epsilon}{2}\delta_{a,i}\, , \qquad D_{i_{\epsilon}j_{\sigma}, a}=  P_{i_{\epsilon},a}- P_{j_{\sigma},a}\, ,
\end{equation}
then
\begin{equation}
\begin{split}
    \Gamma_{ab}&= \sum_{\substack{i, j\\ \epsilon, \sigma}} \Bt_{i_{\epsilon}j_{\sigma}}D_{i_{\epsilon}j_{\sigma},a}D_{i_{\epsilon}j_{\sigma},b} + \sum_{i=1}^4\frac{N-2}{6\beta} \delta_{a,4+i}\delta_{b,4+i}-\frac{i}{2\beta}\sum_{i=1}^4\zeta_i(\delta_{a,i}\delta_{b,8+i}+ \delta_{a,8+i}\delta_{b,i})\, ,
\end{split}    
\end{equation}
and
\begin{equation}\label{eq:Lambda0}
    \begin{split}
        \Lambda^{(0)}_{abcd}
={}& \frac{1}{3}
\sum_{\substack{i,j \\ \epsilon,\sigma}}
\widetilde B_{i_\epsilon j_\sigma}\,
D_{i_\epsilon j_\sigma,d}
\Bigl(
  \delta_{a,i+4}\delta_{b,i}\delta_{c,i}
  - \delta_{a,i}\delta_{b,i}\delta_{c,i+4}
\Bigr)
\\[4pt]
&- \frac{1}{3}
\sum_{\substack{i,j \\ \epsilon,\sigma}}
\widetilde B_{i_\epsilon j_\sigma}
\Bigl(
  P_{i_\epsilon,a}P_{i_\epsilon,b}
  P_{j_\sigma,c}P_{j_\sigma,d}
  -
  P_{i_\epsilon,a}P_{j_\sigma,b}
  P_{i_\epsilon,c}P_{j_\sigma,d}
\Bigr)
\\[4pt]
&+ 
\sum_{\substack{i,j,k,l \\ \epsilon,\sigma,\tau,\gamma}}
\widetilde\lambda_{i_\epsilon j_\sigma k_\tau l_\gamma}\,
D_{i_\epsilon j_\sigma,a}D_{i_\epsilon j_\sigma,b}
D_{k_\tau l_\gamma,c}D_{k_\tau l_\gamma,d}\, .
    \end{split}
\end{equation}
In this expression for $\Lambda^{(0)}$ the first two lines come respectively from the non-linear term in the change of variables \eqref{eq:changevary} and from the term $\sum_{rs}\Bt_{rs}q_{rs}$ in \eqref{eq:Stildey}. Both vanish when all the $y_a$ are collinear, i.e.\ on planar configurations (choosing $o$ on the corresponding great circle), since $(z\cdot u)u-u^2z=0$ and $q_{rs}=0$ for collinear vectors. If $\lambda=0$ the same holds for the third line, because $\lt$ then vanishes on planar configurations (see the comment below \eqref{eq:planarltilde}). Hence, for $\lambda=0$, the quartic function $\sum_{abcd}\Lambda_{abcd}(y_a\cdot y_b)(y_c\cdot y_d)$ vanishes on planar configurations.
\begin{equation}
	\Lambda_{abcd}= \frac{1}{8}\Bigl(
	\Lambda^{(0)}_{abcd} + \Lambda^{(0)}_{bacd} + \Lambda^{(0)}_{abdc} + \Lambda^{(0)}_{badc}
	+ \Lambda^{(0)}_{cdab} + \Lambda^{(0)}_{dcab} + \Lambda^{(0)}_{cdba} + \Lambda^{(0)}_{dcba}
	\Bigr),
\end{equation}
We see that $\Gamma_{ab}=\Gamma_{ba}$ while the expression for $\Lambda_{abcd}$ has all the symmetries of $(y_a\cdot y_b)(y_c\cdot y_d)$, as it's constructed by the symmetrization from $\Lambda^{(0)}$ (which did not have those symmetries).

The integral is straightforward in this notation and can be done in close analogy with that of the CG step above. To the order needed we have
\begin{equation}
    \widehat{T}=\int \prod_{i}d^{N-1}u_i e^{-\beta \sum_{ab}\Gamma_{ab}y_a\cdot y_b}\left(1-\frac{N-2}{12}\sum_{i}y_i^2- \beta \sum_{abcd}\Lambda_{abcd}(y_a\cdot y_b)( y_c\cdot y_d)\right)\, .
\end{equation}
Introducing the matrices
\begin{equation}
\begin{split}
    &C_{ij}= \Gamma_{ij}= \frac{1}{2}\delta_{ij}\sum_{k, \epsilon, \sigma}\Bt_{i_{\epsilon}k_{\sigma}}-\frac{1}{2} \sum_{\epsilon, \sigma}\epsilon\sigma\Bt_{i_{\epsilon}j_{\sigma}}\\ &
       L_{ir}= - \sum_{j}C^{-1}_{ij} \Gamma_{jr}\, , 
\end{split}
\end{equation}
extended to all indices by $C_{ab}^{-1}=0$ if $a$ or $b$ are external and $L_{rs}= \delta_{rs}$ (the unused part $L_{ai}$ is set to zero) we have 
\begin{equation}
   e^{-S_{\widehat{T}}}=e^{-\beta\sum_{a,b,r,s}L_{ar}\Gamma_{ab}L_{bs}(y_r\cdot y_s)}\left[1-\frac{N-2}{12}\sum_{i}\langle y_i^2\rangle- \beta \sum_{abcd}\Lambda_{abcd}\langle(y_a\cdot y_b)( y_c\cdot y_d) \rangle\right]\, .
\end{equation}
Expectation values are computed shifting 
\begin{equation}
    y_a\mapsto \sum_{r}L_{ar}y_r+ \widehat{y}_a
\end{equation}
and using
\begin{equation}
    \langle \widehat{y}_a^{\alpha}\widehat{y}_{b}^{\beta}\rangle = \frac{1}{2\beta}C_{ab}^{-1}\delta^{\alpha \beta}\, .
\end{equation}
Then, taking the log, we find
\begin{equation}\label{eq:STappB}
\begin{split}
   & S_{\widehat{T}}= \sum_{rs}\Bigg[\beta \sum_{a,b}\Gamma_{ab}L_{ar}L_{bs}+\frac{N-2}{12}\sum_{i}L_{ir}L_{is}+\\ &+\sum_{a,b,c,d}\Lambda_{abcd}((N-1)C_{ab}^{-1}L_{cr}L_{ds}+2C_{ac}^{-1}L_{br}L_{ds})\Bigg](y_r\cdot y_s)\\& +\beta\sum_{\substack{a,b,c,d\\r,s,t,u}}\Lambda_{abcd}L_{ar}L_{bs}L_{ct}L_{du}(y_r\cdot y_s)(y_t\cdot y_u)\, ,
\end{split}
\end{equation}
We now have to extract the coefficients $\widehat{B}_{rs}$ and $\widehat{\lambda}_{rstu}$, we do so in close analogy to the CG computation. Notice that all the $O(N)$ invariants $\Theta_{rs}$ in \eqref{eq:STheta} are of the form
\begin{equation}
    \Theta_{rs}= \Theta_{rs}^{(2)}+ \Theta_{rs}^{(4)}\, , \qquad \Theta_{rs}^{(2)}\supset -2y_r\cdot y_s\, ,
\end{equation}
with $\Theta_{rs}^{(4)}=O(y_r^4)$ so that \eqref{eq:STheta} becomes
\begin{equation}\label{eq:SthatexpB}
    S_{\widehat{T}}(\bpsi, \bchi)= \beta \sum_{rs}\widehat{B}_{rs}\Theta^{(2)}_{rs} +\beta \sum_{rs}\widehat{B}_{rs}\Theta^{(4)}_{rs}+ \beta \sum_{rstu}\widehat{\lambda}_{rstu}\Theta^{(2)}_{rs}\Theta^{(2)}_{tu}\, .
\end{equation}
Comparing with \eqref{eq:STappB}, we extract (as in the CG calculation, a subset of terms is sufficient to fix all the couplings, while the others agree automatically due to nonlinearly realized part of the $O(N)$ symmetry):
\begin{equation}
\begin{split}
    \widehat{B}_{rs}
=& -\frac{1}{2}\sum_{a,b} L_{ar} \Gamma_{ab} L_{bs}
     -\frac{N-2}{24\beta}\sum_i L_{ir} L_{is}\\ & -\frac{1}{2\beta}\sum_{a,b,c,d} \Lambda_{abcd}
    \Bigl[
      (N-1)C^{-1}_{ab} L_{cr} L_{ds}
      + 2C^{-1}_{ac} L_{br} L_{ds}
    \Bigr]\, ,
\end{split}\label{eq:Blambda}
\end{equation}
This equation is to be used for $(r,s)\ne (i,i),(i,i+4)$, since the latter couplings do not enter in $S_{T}$ (our usual convention is to set them to zero). For the quartics we have:
\begin{equation}
\begin{split}
\widehat{\lambda}_{rstu}
={}& \frac{1}{4}\sum_{a,b,c,d}
     \Lambda_{abcd} L_{ar} L_{bs} L_{ct} L_{du} +\frac{\Pi_{rs}}{48}
    \bigl(\delta_{rt}\delta_{su} + \delta_{ru}\delta_{st}\bigr)
    \sum_{a,b} L_{ar} \Gamma_{ab} L_{bs},
\end{split}\label{eq:hatlambda}
\end{equation}
where we introduced the matrix $\Pi_{rs}=1$ when $r,s\le 4, r\ne s$, $\Pi_{rs}=0$ otherwise. The second term in \eqref{eq:hatlambda}, including this matrix, appears when one represents the contribution of the second term in \eqref{eq:SthatexpB} to the quartics. Eq.~\eqref{eq:hatlambda} is to be used for
$(r,s)\ne (i,i),(i,i+4)$, $(t,u)\ne (i,i),(i,i+4)$. Also in this case the quartic terms have an interesting structure for $\lambda=0$. We can write \eqref{eq:hatlambda} after contracting as
\begin{equation}
\sum_{rs}\widehat B_{rs}\Theta^{(4)}_{rs}+\sum_{rstu}\widehat\lambda_{rstu}\Theta^{(2)}_{rs}\Theta^{(2)}_{tu}=\sum_{\substack{a,b,c,d\\r,s,t,u}}\Lambda_{abcd}L_{ar}L_{bs}L_{ct}L_{du}(y_r\cdot y_s)(y_t\cdot y_u)\,.
\end{equation}
On a planar configuration, with the $\bpsi_i$ on a great circle through $o$ and the $\bchi_i$ tangent to it (so that all the $z_i$ and $v_i$ are collinear) the right-hand side vanishes by the comment below \eqref{eq:Lambda0}, therefore on such configurations
\begin{equation}\label{eq:quarticplB}
\sum_{rs}\widehat B_{rs}\Theta^{(4)}_{rs}+\sum_{rstu}\widehat\lambda_{rstu}\Theta^{(2)}_{rs}\Theta^{(2)}_{tu}=0\,.
\end{equation}
This means that for $\lambda=0$ the action $S_{\widehat T}(\bpsi,\bchi)$ restricted to planar configurations is exactly quadratic in the angles and in the components of $\bchi$ along the circle, but this has different consequences on the quartic couplings $\widehat\lambda_{rstu}$ that depend on the quartic corrections $\Theta^{(4)}_{rs}$. For the purely $\bpsi$ couplings this consequence is that $\widehat{\lambda}_{ijkl}$ only contains couplings that vanish on planar configurations since $\Theta^{(4)}_{ij}=-q_{ij}/3=0$ separately on those. Instead for the couplings involving $\bchi$, since the quartic correction terms $\Theta^{(4)}_{rs}$ are non zero on their own on planar configurations, we can only conclude that there are cancellations between the two terms on the lhs of \eqref{eq:quarticplB}. We will be mostly interested in the properties of $\widehat{\lambda}_{ijkl}$ since these give the renormalized quartic couplings using Rule R.

Equations \eqref{eq:Blambda},\eqref{eq:hatlambda}, which can also be found in the accompanying {\tt Mathematica} notebook, will be used in Section \ref{sec:non-abelian-theory-n-ge-3}. Setting the $\bchi$ variables to zero will be done there.

\bibliographystyle{utphys}
\small
\setlength{\bibsep}{2pt}
\bibliography{reference.bib}

\end{document}